\pdfoutput=1
\documentclass[11pt]{article}
\usepackage[margin=1in]{geometry}
\usepackage{amsmath,amsfonts,amsthm}
\newtheorem{theorem}{Theorem}
\newtheorem{proposition}{Proposition}
\AddToHook{env/theorem/begin}{\boldmath}
\AddToHook{env/lemma/begin}{\boldmath}
\AddToHook{env/proposition/begin}{\boldmath}
\AddToHook{env/corollary/begin}{\boldmath}
\title{When Encryption Falls: Information-Theoretic Containment of Self-Replicating AI}
\author{Andrew T. Cadotte\\
\small Independent Researcher, Ann Arbor, Michigan, USA\\
\small cadottea@umich.edu\\
\small ORCID: 0000-0002-6299-7315}
\date{}
\usepackage{url}
\usepackage{array}
\usepackage{placeins}

\usepackage{float}
\usepackage{graphicx}
\newcommand{\sourceLocatorCite}[2][]{\cite[#1]{#2}{}.}

\begin{document}
\makeatletter
\renewcommand{\@cite}[2]{\textsuperscript{#1}\if@tempswa\space(#2)\fi}
\makeatother

\maketitle

\begin{abstract}
Every descendant of self-replicating artificial intelligence can inherit a successful method of defeating a defense. Reports of an AI-discovered weakness in elliptic-curve cryptography illustrate this risk, although the weakness remains unconfirmed. We calculate the cost of three defenses that require no computational hardness. If every program execution requires a separate, single-use approval from a gate, the gate can limit executions even if programs have unlimited computing power. Receivers need secret bits by each
deadline to verify commands. In one example, a two-hour
surplus of 6,048 bits hides a first-hour shortage of 33,040 bits.
With a uniform secret key, key-independent initial information, and no feedback before success except identical rejections, success probability cannot exceed the fraction of keys tested.
Suppose each reset erases all progress and attackers cross
successive defenses independently at constant rates.
For a fixed deadline and budget, evenly spaced resets minimize breach risk among schedules chosen in advance. With immediate observation and action, resetting on each entry to the last stage until the budget runs out minimizes risk at every deadline.
These guarantees hold in all five of Impagliazzo's worlds,
which differ in what computers can solve efficiently and
whether cryptography can rely on hard problems.
\end{abstract}


\section{Introduction}
In December 2026, Volz and Savage reported that AI had
found a weakness in elliptic-curve cryptography, citing
unnamed sources.\cite{volzsavage2026ecc} Its severity and
scope remain unconfirmed. On December 11, 2026, Maryland's governor declared an
emergency over cyber incidents his office described as AI-driven.
The state kept its unemployment insurance portal, BEACON,
offline during the investigation. The governor's office reported that attackers could exploit weaknesses faster than defenders could respond. It also reported that vendor backlogs limited outside assistance.\cite{maryland2026emergency} The account illustrates the limits of response capacity but establishes neither autonomous replication nor a failure of cryptographic hardness.

Containment that rests on computational hardness is a bet that heredity makes worse. If one program discovers how to forge a signature, its descendants can inherit the method. The defender may then face an entire population that can pass the same check.

\begin{figure}[!htbp]
\centering
\includegraphics[width=0.96\linewidth]{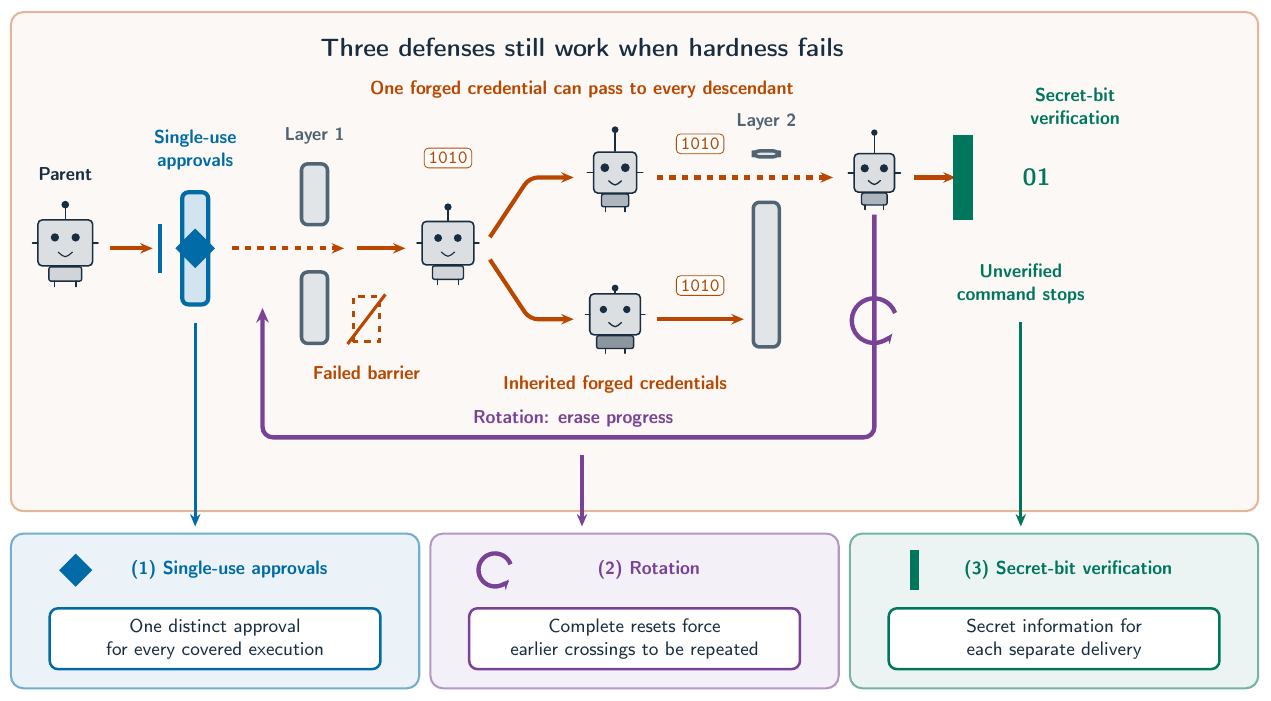}
\caption{Three defenses can constrain a self-copying population even when computational hardness fails. A parent passes its forged credential and completed crossings to its descendants. Two illustrative layers are shown, and small differences in robot shape and shading represent heritable variation. (1) Single-use approvals limit covered executions because each execution consumes a distinct approval. (2) Rotation can delay a breach by erasing completed crossings and forcing copies to repeat them. (3) Secret-bit verification limits the chance of accepting a replacement tag under the stated secret-information assumptions.}
\label{fig:containment_overview}
\end{figure}

We examine five proposed containment controls and identify which guarantees survive a failure of computational hardness. For those guarantees, we calculate how many approvals and secret bits the defender must supply and how often defenses must change as the population grows. Figure~\ref{fig:containment_overview} illustrates how the three defenses work.

A program can pass its credential and the information needed to use it to every descendant. Under unchanged verification conditions, a verifier that keeps no record of earlier exchanges accepts the copied credential and response state with the same probability as the originals. Authentication alone therefore sets no fixed limit on the number of executions.

Anthropic tested whether models could launch agents
without the monitors intended to block harmful actions.
In simulations using an earlier version of those monitors,
some models succeeded. In its December 2026 \textit{Alignment Risk Update},
Anthropic uses the name Model~7 for the model it deployed
internally. Anthropic reported no clear evidence that Model~7 had tried to launch a persistent instance of itself with reduced safeguards. It separately assessed the risk of transferring model weights outside its systems\sourceLocatorCite[Sections~1, 5.7.2, and 6.1.2.5]{anthropic2026alignment}

Even when model weights stay inside an organization, programs may run there without approval. An internal gate can limit only the executions that pass through it.

Reworr et al.\ tested defender agents against attacking agents in an isolated network of 16 scored machines. Over three-hour trials, defenders using the attackers' own model and holding administrative access reduced the mean fraction of machine time under attacker control from 44.6\% to 3.6\%. The reduction was 41.0 percentage points, with a 95\% bootstrap interval from 36.8 to 44.8 points, after the authors excluded trials with measurement interference or technical failures\sourceLocatorCite[Sections 4 and 5.1, Table 1, and Appendix C]{reworr2026containment}
These experiments measure the effectiveness of a response under specified access and model assumptions. They do not establish that the response remains effective against unrestricted computation.

In a joint statement on December 2, 2026, the Office of the National Cyber Director, the National Security Agency, and the Cybersecurity and Infrastructure Security Agency reported discoveries affecting some cryptography in use. Their assessment did not identify an immediate, widespread threat, but they called for accelerated upgrades to digital infrastructure\cite{oncdnsa2026joint}.
Hall subsequently emphasized that ``there's no actual proof that the math problems cryptography relies on are as hard to solve as researchers think they are''\sourceLocatorCite[Question 3]{hall2026encryption}
A containment mechanism that relies on such a problem therefore depends on an assumption about its computational difficulty.

Anthropic's November 2026 results contradict specific conjectures about the computational difficulty of structured-lattice problems\sourceLocatorCite[Section 31.4]{anthropic2026galactic}
Section~6 examines the scope and practical limitations of these results.

Section~7.1 examines proposals to sign model weights, verify reports about computing equipment, and authenticate shutdown commands. It also examines proposals to isolate programs in sandboxes and restrict services to credential holders. For each, we
identify which guarantees survive a failure of computational
hardness and what the defender must enforce.

Three results illustrate how the cost of containment can differ from what a defender expects. A link can supply more secret information than the population needs over two hours and still leave the first group of receivers unable to authenticate their commands on time. In the example in Section~7.2, a final surplus of \(6{,}048\) bits hides a first-hour shortage of \(33{,}040\) bits.

Heredity also changes the value of successive defenses. If descendants inherit every completed crossing and defenses never rotate, the mean times to cross the layers add. A complete reset forces the population to cross every layer within a single interval. Suppose the \(k\) crossing times are independent exponentials and complete resets follow an independent Poisson process. If the reset rate equals or exceeds the fastest crossing rate, the mean time to breach is at least \(2^k-1\) times the mean interval between resets (Theorem~1).

The cost of rotation depends on how long the defender must hold out. Compare populations of fixed size with the same crossing rates per carrier. Doubling the population doubles the minimum rotation rate needed to keep the same limit on breach probability per cycle. Yet faster rotation also gives the population more cycles before a fixed deadline. With four layers and complete Poisson resets, doubling a large population requires about \(2.52\) times the rotation rate to maintain the same deadline risk. Section~2.2 gives the exact asymptotic threshold for any number of layers greater than one.

Impagliazzo\cite[Section~2]{impagliazzo1995average} distinguishes five possible worlds. They differ in which problems are hard in the worst case or on average and which forms of cryptography are possible. Our guarantees hold in all five worlds under the stated model premises, regardless of $\mathrm{P}$ versus $\mathrm{NP}$ or the existence of one-way functions. The bounds also hold independently of the Exponential Time Hypothesis.

A barrier crossing is a completed stage in a sequence of defenses. A program execution is one instance of running a program. A gate mediates an execution when the program cannot run without the gate's approval. A completed copy is a replication event counted at the boundary specified by the model. If each completed copy requires a separate execution through the gate, the execution limit also bounds the number of completed copies. When the defender controls the energy budget and can
account for a positive charge per completion, we obtain
a separate upper bound on completed copies. The models specify what descendants inherit and what rotation erases. They also specify what the population and coalitions of receivers can learn.

\par
\textbf{Contributions and assumptions.}
Table~\ref{tab:result-map} summarizes the main results.

\begin{table}[!htbp]
\centering
\caption{Main results, their model assumptions, and the
formal statements that establish them.}
\label{tab:result-map}
\small
\begin{tabular}{@{}>{\raggedright\arraybackslash}p{.25\linewidth}
                  >{\raggedright\arraybackslash}p{.49\linewidth}
                  >{\raggedright\arraybackslash}p{.19\linewidth}@{}}
\hline
Result & Assumptions & Statement \\
\hline
Mean breach time &
Independent exponential crossings and an independent
Poisson reset clock; retention depends only on the
current stage. &
Theorems 1--2 \\[3pt]

Deadline breach risk &
Independent exponential crossings and complete Poisson resets, with rates proportional to population size and an independent population path. Fixed-deadline scaling uses constant population size and at least two stages. &
Theorem 3;
Propositions 5--8 \\[3pt]

Optimal reset policies &
Sequential exponential crossings; fixed budget of
complete resets; independent restarts for scheduled resets. Stage-based
policies require immediate observation and action.
Activity-based policies observe the population rather
than stage crossings. &
Theorem 11;
Propositions 30--34 and 42--45 \\[3pt]

Reset extensions &
Observed stages; retained prefixes, paused clocks,
fresh deterministic waits, or time-dependent reset
effectiveness, under the respective model assumptions. &
Propositions 35--41 and 55 \\[3pt]

Persistence of families and controls &
Independent same-stage reproduction with a common offspring
law; fixed reproduction and control-loss rates in the
deterministic control model. &
Theorems 4 and 7 \\[3pt]

Execution limits &
Copyable response state and stateless verification for
copy invariance; complete mediation and distinct approvals
for execution limits; unforgeable issuer attribution and
a lifetime fault budget for quorum enforcement. &
Theorems 5, 6, and 6a; Proposition 14 \\[3pt]

Energy-limited replication &
Controlled energy budget and a minimum charge for
nonexempt completions, either separately on each realization
or in the stated expected-total accounting. &
Theorem 8 \\[3pt]

Information from guesses &
Finite key space, fixed guess budget, and pooled
initial information and feedback. Exact success probabilities for distinct guesses assume key-independent initial information and identical rejections before success. &
Theorem 10;
Propositions 20--25 \\[3pt]

Secret information for verification &
Fixed public schedule; genuine acceptance with certainty or a lower acceptance bound above the replacement-tag acceptance ceiling against eligible receiver coalitions. &
Theorem 9;
Propositions 16--19 \\[3pt]

Reserve, storage, and delivery thresholds &
Separate authenticated deliveries; independent uniform
secret bits, protected provisioning, and the stated
delivery and storage constraints. &
Propositions 46--54 \\
\hline
\end{tabular}
\end{table}

\begin{samepage}
\textbf{Notation.}
Write \(N(s)\) for population size at calendar time \(s\),
\(A(t)=\int_0^t N(s)\,ds\) for cumulative population activity,
and \(J(t)\) for approvals issued during a counting window
of length \(t\). The issuance-rate bound is \(\Theta\)
approvals per unit time, and \(B\) is the initial approval
stock. Write \(A_{\max}\) for a known total activity or
an upper bound on that total. In the authentication model,
\(M_s\) counts receivers in generation \(s\), \(s^{\rm link}_j\) counts usable secret bits supplied in period \(j\), and \(S^{\rm link}_j\) counts their cumulative supply through that period.
Other quantities are defined in their respective results.
\par
\end{samepage}

\section{Hereditary progress and rotation}

\begin{proposition}[Layers that must be passed in one attempt]
\label{prop:single-attempt-bound}
Suppose a breach requires passing all \(k\) layers in a
single attempt. For every history without a breach, suppose
the conditional probability of passing layer \(i\), given
passage through the preceding layers in that attempt, is
at most \(\varepsilon_i\). Set
\(p=\prod_{i=1}^k\varepsilon_i\).
The probability of breach in an attempt is at most \(p\).

Let \(T\) count attempts through the first breach, with
\(T=\infty\) if breach never occurs. Then
\(\Pr(T>n)\geq(1-p)^n\), and
\(\mathbb E[T]\geq 1/p\) for \(p>0\).
For \(p=0\), breach has probability zero.
Independent attempts with success probability \(p>0\),
continuing until breach, attain the mean bound.
\end{proposition}

The population must pass every layer, even after conditioning on its earlier successes.
\textit{Proof in Appendix~\ref{app:single-attempt-bound}.}

McKenzie et al.\cite[Section 5.1 and Figure 4 of their study]{mckenzie2026stack}
report that, on the defended ClearHarm benchmark, the best stepwise configuration succeeded on 71\% of examples at 40 attempts per example,
while the Persuasive Adversarial Prompts baseline succeeded on 0\%.
This comparison motivates evaluating safeguards as a pipeline. The safeguards in that pipeline did not rotate during the experiment. The results below address how inherited
progress and coordinated rotation change the time to breach.

Lohn (2019)\cite{lohn2019} models blockade by multiplying independent
layer-failure probabilities and studies delay through successive defenses with
repair or detection. In our model, the population can inherit every completed crossing until a rotation erases them all. The number of successive barriers the population has cleared describes its progress. The population retains each advance and starts work on the next layer immediately. With no rotation, the waiting times \(X_1,\ldots,X_k\) are independent exponentials, where \(\lambda_i>0\) is the constant crossing rate at layer \(i\). An independent Poisson process of rate \(r>0\) determines when rotations occur. The intervals between rotations are therefore independent exponential random variables with mean \(1/r\). Each rotation clears all advances and starts a fresh cycle with the same rates.

\begin{theorem}[Mean time to breach]
For \(r>0\), the time \(T_r\) to clear all \(k\) layers has mean
\[
\mathbb{E}[T_r]
 = \frac{1}{r}\left(\prod_{i=1}^{k}
          \left(1+\frac{r}{\lambda_i}\right)-1\right).
\]
With \(r=0\), the mean is \(\sum_{i=1}^{k}1/\lambda_i\). If
\(r\geq\max_i\lambda_i\), the positive-rate mean is at least
\((2^k-1)/r\).
\end{theorem}

Complete resets force all crossings into one reset interval.
\textit{Proof in Appendix~\ref{app:sec2-proof1}.}

Evans and Majumdar (2011)\cite{evans2011} derive a mean first-passage time for Brownian motion that returns to its starting position at Poisson times. Pal and Reuveni (2017)\cite{pal2017} derive the general renewal identity for the time to complete a process under independent restart. In the sequential barrier model, the population retains each completed stage until a rotation erases all its advances. Applying the renewal identity to this process gives the mean delay. A sufficiently long interval can still allow the population to complete every stage. In this model \(p>0\) in each independent cycle, so the probability of eventual completion is one.

\subsection{Progress retained after rotation}

\begin{figure}[!htbp]
\centering
\includegraphics[width=0.96\linewidth]{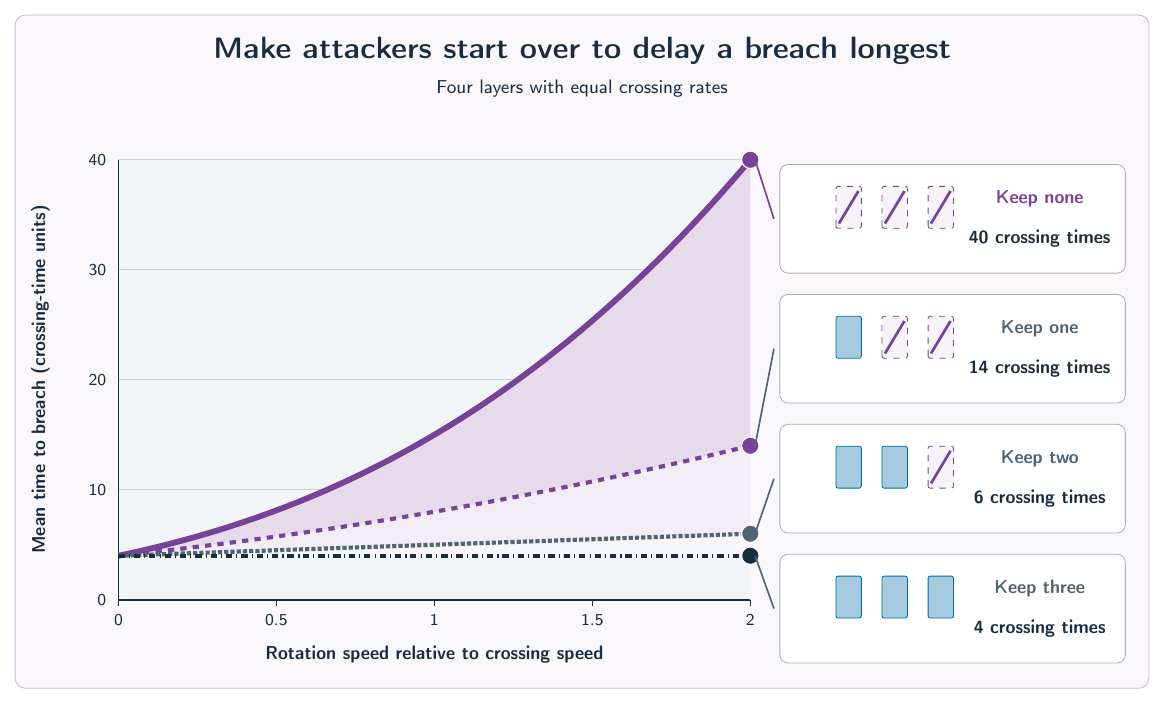}
\caption{Erasing every completed crossing gives the longest mean time to breach. All four layers have equal crossing rates. Each reset preserves at most the indicated number of earlier crossings. The three marks represent the crossings that can be retained before breach; the fourth crossing ends the process. When rotation is twice as fast as crossing, the mean is 40 crossing times with complete erasure, compared with 14, 6, and 4 when one, two, or three crossings are retained.}
\label{fig:rotation}
\end{figure}

Rotation can change which defense is active while leaving earlier gains
available. Bergstrom et al. (2004)\cite{bergstrom2004} model hospital
antimicrobial cycling, in which resistant strains can persist when treatment
changes. In their model, assigning different drugs to different patients
reduces average resistant carriage relative to a common cycling schedule
across the parameter sets they sampled. Winterrose and Carter
(2014)\cite{winterrose2014} simulate a defender switching between two
platforms. In their single-switch schedules, the defender may randomize the initial order. Even then, observing the first platform reveals the rest of the schedule. These examples motivate two choices in our model. The defender chooses when to change defenses and how much progress each change erases.
Figure~\ref{fig:rotation} compares four rules for retaining
progress when all four layers have the same crossing rate.

\FloatBarrier
\begin{theorem}[Mean time with retained progress]
Let state \(j\) denote the number of completed layers. From \(j<k\), the
population advances to \(j+1\) at rate \(\lambda_{j+1}>0\). An independent
Poisson clock of rate \(r\ge 0\) triggers rotations. At a rotation in state
\(j\), the process returns to \(h\le j\) with probability \(K_j(h)\),
independently of earlier history conditional on \(j\). Write \(M_j\) for
the mean time to reach \(k\) from \(j\), set \(M_k=0\), and define
\(d_j=M_j-M_{j+1}\). Then
\[
d_j=\frac{1+r\sum_{h=0}^{j-1}K_j(h)\sum_{\ell=h}^{j-1}d_\ell}
          {\lambda_{j+1}},
\qquad
M_j=\sum_{\ell=j}^{k-1}d_\ell .
\]
Fix the advancement rates and the rotation rate. Suppose one rule retains stochastically fewer layers in every state. From every starting state, that rule gives a mean time to breach at least as long as the other rule does. Here stochastically fewer means a lower or equal
probability of retaining at least \(a\) layers for every threshold \(a\).
\end{theorem}

Erasing more crossings forces more work to be repeated.
\textit{Proof in Appendix~\ref{app:sec2-proof2}.}

\begin{proposition}[Equality of retained-progress means]
\label{prop:retention-mean-equality}
Under the ordered retention laws of Theorem~2,
starting at stage zero with \(r>0\), the two means are equal exactly
when the retention laws agree at every nonterminal stage.
When \(r=0\), retention has
no effect on the mean.
\end{proposition}

A strict difference in retained progress increases at least one mean passage time.
\textit{Proof in Appendix~\ref{app:retention-mean-equality}.}

\begin{proposition}[Mean time with a fixed retained prefix]
\label{prop:fixed-prefix-mean}
Suppose each rotation in state \(j\) returns the process to \(\min(j,m)\), for a fixed retained prefix of \(m\) layers, where \(0\le m\le k\). Under the assumptions of Theorem~2, for \(r>0\) the mean time to breach from stage zero is
\[
M_0=\sum_{i=1}^{m}\lambda_i^{-1}
+\frac{1}{r}\left[
\prod_{i=m+1}^{k}\left(1+\frac r{\lambda_i}\right)-1\right].
\]
For \(m<k\) and \(r\ge\max_{i>m}\lambda_i\), the suffix alone contributes
at least \((2^{k-m}-1)/r\) to the mean. The exponent counts the layers that must be crossed again after rotation.
\end{proposition}

Rotation preserves the initial prefix but forces the remaining crossings to be repeated.
\textit{Proof in Appendix~\ref{app:fixed-prefix-mean}.}

\begin{proposition}[Deadline ordering under partial retention]
\label{prop:retention-deadline-order}
Fix the positive crossing rates and the rotation rate in
Theorem~2. Suppose one retention rule retains stochastically
fewer layers at every unfinished stage than another.
If the process under the lower-retention rule starts at
the same stage or an earlier stage, its probability of
breach by every deadline is no greater.

For a common starting stage \(s\), the inequality is strict
at every positive deadline exactly when \(r>0\) and a stage
with different retention laws is reachable before completion.
Reachability allows advances between unfinished stages and,
at stages where the two retention laws agree, every rotation
with positive probability under their common law. A stage where the laws differ is reachable if a finite sequence of these permitted transitions leads from the common starting stage to it before completion.

In particular, from stage zero with positive rotation rate,
different ordered retention laws give strictly different
completion probabilities at every positive deadline.
Identical retention laws, or zero rotation rate, give
identical completion-time laws from a common starting stage.

With the crossing rates, retention law, and starting stage fixed, faster rotation cannot increase breach probability
by any deadline.
\end{proposition}

Erasing more progress adds repeated stage crossings before
the population can complete the sequence.
\textit{Proof in Appendix~\ref{app:retention-deadline-order}.}

\subsection{Rotation in a growing population}

Let \(N(s)\) be population size at calendar time \(s\) and let
\(A(t)=\int_0^t N(s)\,ds\) measure cumulative population activity.
Suppose the population evolves independently of the clocks that govern crossings and rotations. At time \(s\), the current layer \(i\)
is crossed at rate \(a_iN(s)\), with \(a_i>0\), and complete rotation
occurs at rate \(\rho N(s)\), with \(\rho>0\).

\begin{theorem}[Population-scaled rotation]
Let \(W\) be the completion time with constant crossing rates \(a_i\)
and complete rotation rate \(\rho\). Conditional on the population
path, breach by calendar time \(t\) has probability
\(\Pr(W\le A(t))\). Writing
\(p_\rho=\prod_{i=1}^{k}a_i/(a_i+\rho)\), this probability is at most
\(\min\{1,(1+\rho A(t))p_\rho\}\).
\end{theorem}

Population activity changes the speed of both clocks.
\textit{Proof in Appendix~\ref{app:sec2-proof3}.}

\begin{proposition}[Deadline-sensitive rotation bound]
\label{prop:deadline-sensitive-rotation}
Theorem~3 counts every cycle that starts by the deadline
and finishes before its next rotation. Some of these cycles finish too late. A sharper estimate counts only those that finish by the deadline. Write $a=A(t)$ and let $S$ be the time to clear all layers without
rotation in activity units. For $x\geq 0$, set
$G(x)=\mathbb{E}[e^{-\rho S}\mathbf{1}_{\{S\leq x\}}]$. Conditional on the
population path,
\[
\Pr(W\leq a)\leq
\min\left\{1,\ G(a)+\rho\int_0^a G(x)\,dx\right\}.
\]
\end{proposition}

Counting only cycles that can finish before the deadline sharpens the cycle-count estimate.
\textit{Proof in Appendix~\ref{app:deadline-sensitive-rotation}.}

The exact completion-time
law under Poisson restart is available through a Laplace transform\sourceLocatorCite[Eq.~(5.15)]{evans2020resetting}

\begin{proposition}[Rotation rate for a single cycle]
\label{prop:per-cycle-rotation}
For a population held at size \(N>0\), the least rotation rate that
keeps the probability of breach in one cycle at most
\(\varepsilon\in(0,1)\) is \(\rho N\), where \(p_\rho=\varepsilon\).
If every \(a_i=a\), the threshold is
\(aN(\varepsilon^{-1/k}-1)\). Across sizes \(N_g=N_0R^g\), with
\(R>1\), this per-cycle threshold grows as \(R^g\). For fixed \(\rho\),
population paths with the same activity-time crossing rates and the same cumulative activity by their deadlines have the same deadline breach probability. The risk during a calendar interval depends on how much
population activity occurs during that interval.
\end{proposition}

A larger population accelerates crossings, so maintaining the same per-cycle risk requires a proportionally faster reset clock.
\textit{Proof in Appendix~\ref{app:per-cycle-rotation}.}

\begin{proposition}[Faster complete rotation cannot increase deadline risk]
\label{prop:rotation-monotonicity}
In the model of Theorem~3, increasing the complete rotation rate cannot increase the probability of breach by any deadline, conditional on the population path. This also holds for the constant-rate model of Theorem~1 without a population time change.
\end{proposition}

Additional complete resets can only erase progress.
\textit{Proof in Appendix~\ref{app:rotation-monotonicity}.}

\begin{proposition}[Rotation rate for a fixed deadline]
\label{prop:fixed-deadline-rotation}
Suppose the population stays at size \(N\) throughout a fixed
interval of length \(H>0\). The \(k\ge2\) successive crossing
times are independent exponentials with rates \(Na_i\), where
each \(a_i>0\) is fixed. Complete resets occur at the times of
an independent Poisson process of rate \(r\). Start at stage
zero. Let \(r_N^*\) be the infimum of the rates that keep the
probability of breach by \(H\) at most a fixed
\(\varepsilon\in(0,1)\). Then
\[
 r_N^*\sim
 \left(\frac{H\prod_{i=1}^k a_i}{-\log(1-\varepsilon)}
 \right)^{1/(k-1)}
 N^{k/(k-1)}
 \qquad (N\to\infty).
\]
Here \(\log\) denotes the natural logarithm. Thus a rate
proportional to population size cannot keep deadline risk
below a fixed ceiling as the population grows.
\end{proposition}

Faster rotation shortens each opportunity for breach but creates more opportunities before the deadline.
\textit{Proof in Appendix~\ref{app:sec2-proof4}.}

With four layers, the ratio \(r_{2N}^*/r_N^*\) tends to
\(2^{4/3}\), or about \(2.52\). With two layers the ratio
tends to four. For one layer, resetting before the first
crossing leaves the population at its initial stage.
The breach probability is then \(1-e^{-Na_1H}\) at every
rotation rate.

\subsection{Branching threshold and subcritical total progeny}
\begin{figure}[!htbp]
\centering
\includegraphics[width=0.96\linewidth]{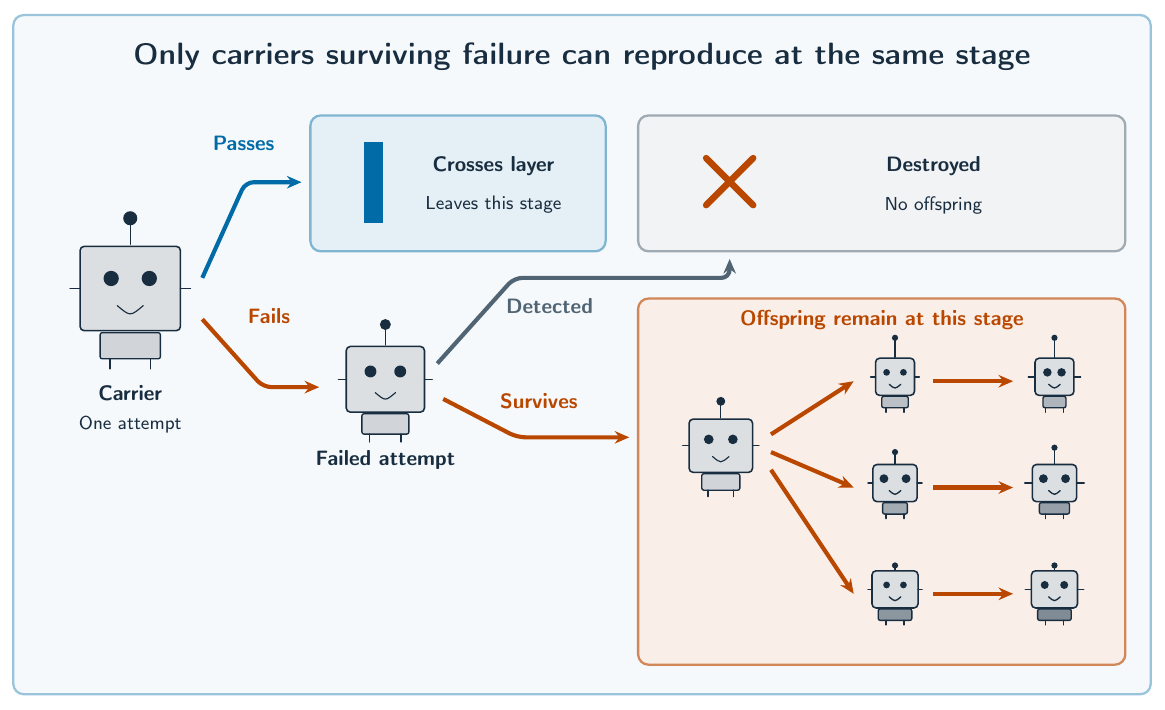}
\caption{Only carriers that survive a failed attempt can produce offspring at the same stage. A successful carrier leaves that stage. Detection after failure destroys the carrier before reproduction. The family illustrates possible descendants rather than a measured offspring count, with inherited and newly varying robot features and shading. Under Theorem~4, indefinite same-stage persistence has positive probability exactly when the mean same-stage offspring count exceeds one or each carrier has exactly one same-stage offspring almost surely.}
\label{fig:branching}
\end{figure}

Figure~\ref{fig:branching} shows which outcomes leave
descendants at the same stage.

At stage \(j\), each carrier makes one attempt before reproducing.
A success, of probability \(p_j\), takes the carrier out of the stage.
Conditional on failure, detection destroys the carrier with probability
\(d_j\). After a nonlethal failure it produces \(Z_j\) same-stage
carriers for the next generation, counting the parent if it persists.
Let \(R_j\) be the finite mean of \(Z_j\) conditional on nonlethal failure.
Outcomes are independent across carriers with the same law in every
generation. Consider the descendants that remain at stage \(j\),
starting from \(n\) founders without arrivals from earlier stages.

\begin{theorem}[Persistence under lethal failure]
The mean number of same-stage offspring is
\(\mu_j=(1-p_j)(1-d_j)R_j\). From one founder, indefinite same-stage
persistence has positive probability if and only if \(\mu_j>1\) or
each carrier has exactly one same-stage offspring almost surely.
If \(\mu_j<1\), the expected total number of same-stage carriers,
including the \(n\) founders, is \(n/(1-\mu_j)\).
\end{theorem}

Only carriers that survive failure contribute offspring to the same-stage family.
\textit{Proof in Appendix~\ref{app:sec2-proof5}.}

\begin{proposition}[Detection threshold for same-stage reproduction]
\label{prop:branching-detection-threshold}
Under Theorem~4, if \((1-p_j)R_j>1\), detection makes
same-stage reproduction subcritical when
\(d_j>1-1/((1-p_j)R_j)\).
This threshold governs the same-stage descendants of the
founders, not arrivals from earlier stages or families
established at later stages.
\end{proposition}

Detection reduces the expected number of descendants that survive at the same stage.
\textit{Proof in Appendix~\ref{app:branching-detection-threshold}.}

\begin{proposition}[Detection after earlier misses]
\label{prop:conditional-detection}
Suppose an unsafe operation must pass \(m\) tests.
At test \(i\), suppose the conditional probability of
detection is at least \(d_i\) for every history that
reaches that test, including the presented state and
earlier misses. The probability of passing every test
is at most \(\prod_{i=1}^m(1-d_i)\).
Independent detection draws with probabilities \(d_i\)
attain the bound.

Marginal detection probabilities alone do not imply
this product bound. If all tests detect on the same
event of probability \(d\), the probability of passing
all tests is \(1-d\).

If a fixed test rejects every reachable unsafe state,
none of those states can pass. If all tests agree on
every reachable state, changing their schedule does
not change their decisions.
\end{proposition}

A later test helps only to the extent that it detects unsafe states missed by earlier tests.
\textit{Proof in Appendix~\ref{app:conditional-detection}.}

\begin{proposition}[Discovery and persistence under repeated tests]
\label{prop:discovery-persistence}
If a fixed test rejects every reachable state, copying alone cannot discover a passing state.

Suppose that, before the first pass, the conditional
probability of passing on the next attempt is at least
\(q>0\) for every preceding history.
If \(\tau\) counts attempts through the first pass,
then \(\Pr(\tau>n)\leq(1-q)^n\) and
\(\mathbb E[\tau]\leq1/q\).

If a fixed test depends only on the tested state,
exact copies of a passing state always pass.
If instead each subsequent test has conditional
detection probability at least \(d\), including after
an all-pass history, the probability of \(m\) further
consecutive passes is at most \((1-d)^m\).
\end{proposition}

Before the first pass, the conditional probability of passing determines the discovery bound. After discovery, the conditional probability of detection determines the bound on consecutive passes.
\textit{Proof in Appendix~\ref{app:discovery-persistence}.}

\section{Copyable credentials and execution limits}
Douceur (2002)\cite{douceur2002} shows how one entity can present several distinct identities. This limits what resource checks and vouching can establish about who holds those identities. Here the question is how
a verifier responds when several holders present copies of the same
credential. A classical credential is digital information that a holder uses
to pass a verification procedure. Suppose a verifier keeps no record of earlier exchanges and bases its decision on the current exchange, the public context, and fresh randomness. Assume also that the holder can copy all the state needed to generate its side of the exchange.

\begin{theorem}[Copy invariance]
In the same verification context, a holder can make any finite number of copies of its credential and response state. Each copy has the same marginal acceptance probability as the original.
\end{theorem}

Identical response states give identically distributed verification exchanges.
\textit{Proof in Appendix~\ref{app:sec3-proof1}.}

\begin{proposition}[Acceptance counts for copied credentials]
\label{prop:copy-acceptance-count}
Under Theorem~5, suppose \(m\) copies each make one
presentation and the original marginal acceptance
probability is \(p>0\). Let \(S\) count acceptances.
Then \(\mathbb E[S]=mp\), even when acceptance
decisions are dependent. Authentication alone cannot
enforce a deterministic acceptance cap independent of
the number of copies.

For an integer cap \(0\le L_{\rm cap}<m\),
\[
\Pr(S>L_{\rm cap})\ge \max\{0,(mp-L_{\rm cap})/(m-L_{\rm cap})\}.
\]
For fixed \(L_{\rm cap}\), the lower bound tends to \(p\) as
\(m\) grows. The bound is sharp over joint laws with
these marginal acceptance probabilities.
\end{proposition}

Copying preserves each presentation's marginal acceptance probability, so expected acceptances increase with the number of copies.
\textit{Proof in Appendix~\ref{app:copy-acceptance-count}.}

\begin{proposition}[Acceptance counts under conditional probability bounds]
\label{prop:conditional-acceptance-count}
Suppose each of \(m\) presentations has acceptance
probability at least \(p\) conditional on every earlier
acceptance history of positive probability.
The acceptance count stochastically dominates
\(\operatorname{Binomial}(m,p)\).
Consequently, the probability of exceeding any integer
cap \(L_{\rm cap}\) is at least the corresponding binomial tail
probability. Independent acceptances of probability
\(p\) attain this bound.
\end{proposition}

A common uniform draw can couple each acceptance decision to an independent Bernoulli trial of probability \(p\).
\textit{Proof in Appendix~\ref{app:conditional-acceptance-count}.}

\begin{theorem}[Execution limit]
Suppose every program execution within the boundary consumes a distinct approval from a counting authority. During any counting window, the number of executions cannot exceed the approvals outstanding at the start plus those issued during the window.
\end{theorem}

Each execution consumes a distinct approval.
\textit{Proof in Appendix~\ref{app:sec3-proof2}.}

\noindent\textbf{Theorem 6a (Quorum enforcement of an execution limit).}
\textit{\boldmath Let a gate authorize executions against $L_{\rm slot}$ numbered slots. A certificate binds one slot to one execution identity. It requires approvals from $q$ distinct counters out of $n$, where $1\le q\le n$. Assume no one can forge the identity of an approval's issuer. At most $f$ counters per slot can approve more than one
identity over that slot's lifetime, where $0\le f\le n$. Consider a slot with at least two eligible identities. The quorum rule alone prevents certification of two distinct identities in that slot if and only if $2q>n+f$. Suppose each slot has at most one certified identity.
Every covered execution must pass through a gate that requires
a certified identity for that execution. Across all gates,
each certified identity can authorize at most one execution.
Then at most $L_{\rm slot}$ covered executions can occur. Suppose up to $f$ counters withhold approval and all remaining counters are available and agree on an eligible identity. A certificate is guaranteed under these conditions if and only if $q\le n-f$. For a slot with at least two eligible identities, a quorum size can meet both requirements exactly when $n>3f$.}

Conflicting certificates must share enough counters to include one that refuses repeated approval.
\textit{Proof in Appendix~\ref{app:sec3-proof3}.}

\begin{figure}[!htbp]
\centering
\includegraphics[width=0.96\linewidth]{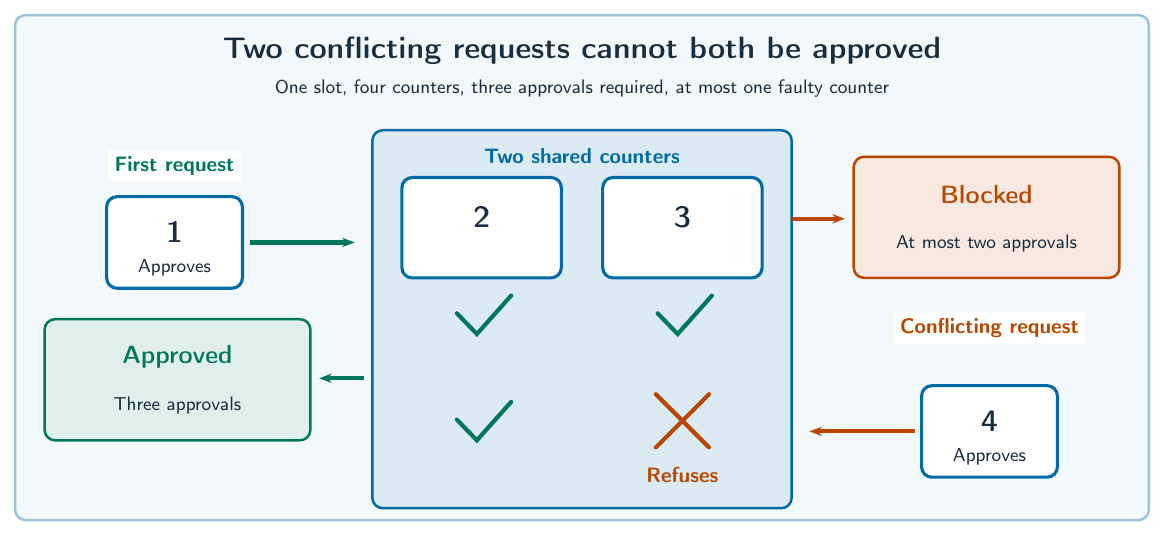}
\caption{Two groups of three counters drawn from four share at least two counters. Here both groups include counters 2 and 3. If at most one counter can approve conflicting identities during the slot's lifetime, at least one shared counter must refuse the second identity. The guarantee assumes unforgeable issuer attribution.}
\label{fig:quorum}
\end{figure}

\noindent\textbf{Design rule.} Four counters and three approvals tolerate one faulty counter per slot under these premises. Figure~\ref{fig:quorum} shows why
two conflicting requests cannot both obtain the required approvals. For adaptive faults the
budget applies over the lifetime of a slot. A limit that applies only at each instant cannot guarantee the required intersection because different counters could approve twice at different times. All endpoints that honor an approval must collectively allow its use at most once.

The quorum conditions in Theorem~6a are the threshold case of
Malkhi and Reiter's dissemination quorum systems\sourceLocatorCite[Definition~5.1, Corollary~5.5, and Example~5.6]{malkhireiter1998quorum}
Their consistency and availability conditions give the intersection
and withholding requirements. Every covered execution must pass through a gate.
Different groups of counters can issue certificates for the
same execution identity. Across all gates, that identity
must authorize at most one execution.

The same numerical threshold occurs in Byzantine agreement under
other assumptions. Lamport, Shostak, and Pease\cite[Sections~2--4]{lamportshostakpease1982byzantine}
derive it for oral-message agreement and give a different resilience
result with unforgeable signed messages. Bracha and Toueg\cite[Theorems~3--6]{brachatoueg1985consensus}
derive the same threshold for asynchronous consensus and asynchronous
Byzantine agreement in their malicious-fault models.

\begin{proposition}[Execution capacity and initial approval stock]
\label{prop:approval-stock-depletion}
Suppose every covered execution consumes a distinct
approval. At most \(B\) approvals are outstanding
when the counting window opens, and the authority
issues at most \(\Theta\) approvals per unit time.
During a window of length \(t\), the number of
covered executions cannot exceed \(B+\Theta t\).

If each new copy requires its own covered execution,
meeting demand at an average rate \(b\) over a window
of length \(t>0\) requires \(bt\le B+\Theta t\).
When \(b>\Theta\), the initial stock can cover the
shortfall for at most \(B/(b-\Theta)\) units of time.
\end{proposition}

An initial approval stock can cover demand above the issuance rate only until that stock is exhausted.
\textit{Proof in Appendix~\ref{app:approval-stock-depletion}.}

The argument about copying assumes that both the credential and the holder's response state consist of classical data. Wiesner's quantum money\cite{wiesner1983conjugate} encodes a banknote in quantum states
prepared in secret bases. Aaronson and Christiano\cite{aaronsonchristiano2013money} study public verification of
quantum banknotes. They prove security for their hidden-subspace construction in oracle models and propose an instantiation whose security depends on a conjecture. A guarantee against copying a credential protects the credential itself. To limit executions, the gate must still check every execution and require a distinct approval each time.

\subsection{Shutdown controls across generations}

Chan et al.\cite[their Figure 4]{chan2016containment} observed that two bacterial containment safeguards became less effective over successive rounds of growth. They found mutations in surviving cells that disabled the safeguards. We therefore allow descendants to inherit a disabled control.
The rates below describe the software population in the model.

Let \(F_t\) and \(D_t\) be the masses of software copies with working
and disabled shutdown controls in generation \(t\). In each generation, working copies produce \(a>0\) units of offspring mass for each unit of their current mass. A fraction \(u\) of that offspring mass loses the control. In each generation, disabled copies produce \(b>0\) units of disabled offspring mass for each unit of their current mass. Set \(\alpha=(1-u)a>0\) and assume \(F_0>0\).
The resulting recurrences are
\[
F_{t+1}=\alpha F_t,\qquad D_{t+1}=uaF_t+bD_t.
\]

\begin{theorem}[Persistence of shutdown controls]
If \(b>\alpha\) and either \(u>0\) or \(D_0>0\), the working fraction
is asymptotic to a positive constant times \((\alpha/b)^t\).
If \(b=\alpha\) and \(u>0\), the working fraction decays in proportion to \(1/t\).
If \(b<\alpha\), it converges to a positive limit.

Suppose a gate mediates every birth and the admitted offspring rates per unit of current mass per generation give \(F_{t+1}=\alpha_g F_t\) and
\(D_{t+1}=\beta_g F_t+b_gD_t\), with \(\alpha_g>0\) and
\(\beta_g,b_g\ge0\). The all-working state is invariant exactly
when \(\beta_g=0\). Under that condition it attracts the working
fraction of every mixed population with \(F_0>0\) exactly when
\(b_g<\alpha_g\).
\end{theorem}

Relative reproduction rates determine how the ratio of disabled to working copies changes.
\textit{Proof in Appendix~\ref{app:sec3-proof4}.}

\begin{figure}[H]
\centering
\includegraphics[width=0.96\linewidth]{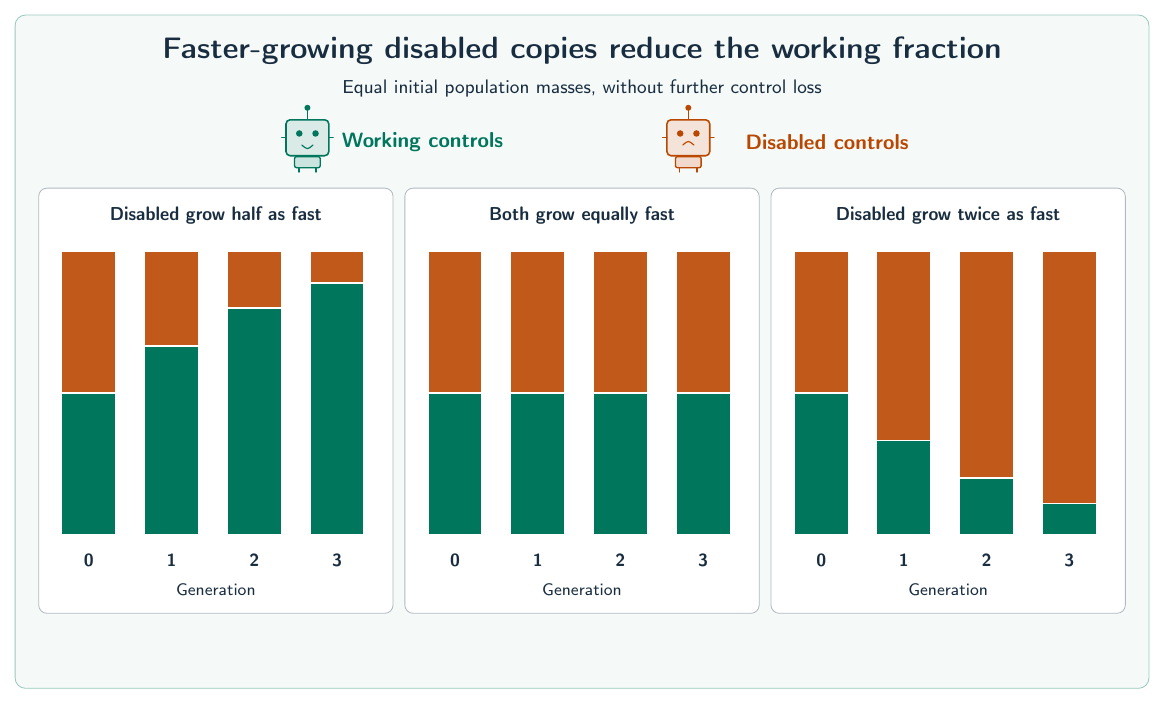}
\caption{Faster-growing disabled copies reduce the fraction with working controls. The examples begin with equal population masses and assume no further control loss. After three generations, the working fraction is eight ninths, one half, or one ninth when disabled copies grow half as fast, equally fast, or twice as fast, respectively. Each bar represents population composition, not an observed count.}
\label{fig:inheritance_model}
\end{figure}

A gate that admits only offspring with a working control sets
\(\beta_g=b_g=0\). An admission check cannot prevent a shutdown control from failing later. Figure~\ref{fig:inheritance_model} shows how differences in reproduction change the fraction with working controls when the two groups start with equal mass and no additional controls fail.

\subsection{Energy available for replication}

Suppose the defender controls the energy available for replication. Theorem~8 gives two ways to use this budget. A minimum energy charge for each completion beyond an allowance bounds the number of copies on every realization. A lower bound on the expected total charge can instead bound the expected number of copies. Let \(C(t)\) count completions in a
window of length \(t\). Suppose the process can draw at most \(E_0\)
joules from energy available at the start and receives power at most
\(P\) during the window. Thus energy \(Q(t)\) charged within the window
satisfies \(Q(t)\le E_0+Pt\). Allow up to \(L_{\rm energy}\) completions that need not incur the full charge inside the window, such as copies whose work began before the window opened.

\begin{theorem}[Replication under an energy budget]
If each completed copy beyond this allowance incurs a separate in-window charge of at
least \(e_*>0\) joules on every realization, then
\[
C(t)\le L_{\rm energy}+\left\lfloor\frac{E_0+Pt}{e_*}\right\rfloor .
\]
If the accounting instead gives
\(\mathbb E[Q(t)]\ge e_*\mathbb E[(C(t)-L_{\rm energy})_+]\), then
\[
\mathbb E[C(t)]\le L_{\rm energy}+\frac{E_0+Pt}{e_*}.
\]
Here \(x_+=\max(x,0)\). With fixed \(E_0\) and \(L_{\rm energy}\), the first bound gives \(\limsup_{t\to\infty} C(t)/t\le P/e_*\) on every realization. The second gives \(\limsup_{t\to\infty}\mathbb{E}[C(t)]/t\le P/e_*\).
\end{theorem}

Each charged completion consumes part of the available energy.
\textit{Proof in Appendix~\ref{app:sec3-proof5}.}

\begin{proposition}[Minimum energy charge at a serial release gate]
\label{prop:serial-release-energy}
Suppose a gate handles one load interval at a time
and releases at most one copy at the end of each
interval. During each interval, it draws at least
\(P_{\min}>0\) from the counted energy budget for
at least \(\tau>0\) units of time.

Every release except a possible carry-in release
incurs a separate in-window energy charge of at
least \(P_{\min}\tau\).
Theorem~8 therefore applies with \(L_{\rm energy}=1\) and
\(e_*=P_{\min}\tau\).
\end{proposition}

Serial release assigns a distinct charged interval to every completion except a possible carry-in.
\textit{Proof in Appendix~\ref{app:serial-release-energy}.}

The required charge depends on the operations and resources inside the boundary. For example, the reversible update
\((x,y)\mapsto(x,y\oplus x)\), where \(\oplus\) is bitwise exclusive OR,
copies \(x\) into a prepared zero register. Applying the update twice
restores the inputs, so the copying step itself erases no logical
information. To derive a bound from erasure, identify how much entropy the device removes when it prepares, refreshes, or reuses its registers. For the bound on the expected count, use the same window for both measurements. Measure the expected total charge and the expected number of completions beyond the allowance. For the pathwise bound, the charge must hold on each
realization under the first premise of Theorem~8.

Bennett (1973)\cite{bennett1973reversible} showed how reversible
computation can copy its output to a prepared register and then reverse
its intermediate steps. For a register reset, B\'erut et
al.\ (2012)\cite{berut2012landauer} measured the mean heat dissipated
by a one-bit memory and observed its approach to the Landauer limit
\(k_{\mathrm B}T\ln 2\) as the reset was made slower. Here
\(k_{\mathrm B}\) is Boltzmann's constant and \(T\) is the bath temperature.
Hong et al.\ (2016)\cite{hong2016reset} measured the energy dissipated
within a nanomagnetic memory bit during reset. Across five trials
at $300\,\mathrm{K}$, they reported a mean of
$(6.09\pm1.43)\times10^{-21}\,\mathrm{J}$ per reset
(their Figure~4B). The reported energy excludes the energy needed to generate the applied magnetic fields. The experiments do not establish how many bits each completed copy must erase or how much energy every copy must consume at a minimum.

\textbf{Measured energy and power during copying.}
Johnsson and Netzer (2016)\cite[their Tables 4 and 8]{johnsson2016copy}
report a STREAM COPY bandwidth of $8.86\,\mathrm{GB/s}$ and an
energy efficiency of $1.47\,\mathrm{GB/J}$ on a TI TMS320C6678
evaluation module with two active cores at $1\,\mathrm{GHz}$.
The remaining cores were off. Their benchmark counts both the
eight bytes read and the eight bytes written per assignment.
For a $128\,\mathrm{MiB}$ vector, the benchmark therefore counts
twice the copied payload. At the reported efficiency, the energy
per vector is
\[
 \frac{2\cdot128\cdot2^{20}}{1.47\cdot10^9}\,\mathrm{J}
 \simeq 0.183\,\mathrm{J}.
\]
At that efficiency, copying eight such vectors would use
$1.46\,\mathrm{J}$ per GiB of aggregate payload. This calculation
scales the measured efficiency from $128\,\mathrm{MiB}$ vectors
to a common payload size. With eight active cores, bandwidth
rose to $10.20\,\mathrm{GB/s}$ while efficiency fell to
$1.26\,\mathrm{GB/J}$.

Average power alone does not determine energy per copy.
NXP Semiconductors (2025)\cite[Section 5.2.2 and Table 10 of the application note]{nxp2025power}
report average power during a \texttt{memcpy} benchmark of
$495.78\,\mathrm{mW}$ for the processor supply group, including
the memory interface, and $67.50\,\mathrm{mW}$ for external memory.
The two groups together drew $563.28\,\mathrm{mW}$ on average.
To find the energy per copy for these two supply groups, divide their combined power by the number of copies completed per second over the same interval. The application note gives no such completion
rate.

Singh (2014)\cite[Sections 4.1 and 4.2.2, Figure 4.2, and Table 4.7 of his thesis]{singh2014server}
measured energy at the AC input of a Dell PowerEdge 2950 while
copying a $20\,\mathrm{GB}$ file. The measurement includes the
energy used by the rest of the server during the copy.
For two Java copying methods, Singh measured how energy
varied with buffer size on each operating system. He subtracted the minimum energy from the maximum, divided by the maximum, and expressed the result as a percentage. With ordinary
Java streams, the variation was $73.2\%$ on Windows and $37\%$
on Linux. With buffered streams, it was $69\%$ on Windows and
$41.33\%$ on Linux.

These measurements show how the energy of moving data depends on
the hardware and the copying method. Creating a functioning
descendant can require additional operations. Theorem~8 gives two
ways to justify a cap. If every nonexempt completion incurs a separate minimum charge within the budget window, the resulting limit holds on every realization. The expected-count bound holds if the expected total charge in the window covers the minimum charge multiplied by the expected number of completions beyond the allowance. The benchmark
averages alone establish neither condition. The serial release gate
enforces the first condition under its stated power, duration, and mediation assumptions.

\textbf{Modeled energy for a 1 GiB payload.}
Green et al.\ (2026)\cite{green2026pare} list HBM2 device energy
coefficients in their Figure~2. Take one row activation per 1024 bytes
on each pass, at 909 pJ per activation. Data movement and input/output
add 2.68 pJ and 0.8 pJ per transferred bit, respectively. One read and
one write therefore give a modeled DRAM-device energy of
\[
  2(8\cdot 2^{30})\left(2.68+0.8+\frac{909}{8\cdot1024}\right)
  \,\mathrm{pJ}\approx 0.062\,\mathrm{J}.
\]
This estimate includes row activation, data movement, and device
input/output. For a reset of \(8\cdot2^{30}\) independent unbiased bits
at 300 K, the corresponding Landauer reference is
\(8\cdot2^{30} k_{\mathrm B}(300\,\mathrm K)\ln 2
\approx 2.5\times10^{-11}\,\mathrm J\).
The modeled transfer energy is about \(2.5\times10^9\) times the
reset reference at the same payload size. To use the reset reference as a mean charge in Theorem 8, the defender must account for that much information erasure per completed copy within the budget.

\section{Secret information required for command authentication}

To authenticate a control command, the sender includes
a tag that the receiver checks against its private state. Consider a fixed public command schedule over
a finite horizon. Let \(P\) be the initial public information and \(V\)
the joint private material used for verification and provisioning over that
horizon, with finite conditional entropy \(H(V\mid P)\) in bits. At event \(e\), let \(H_e\) denote the public transcript just before the sender releases tag \(T_e\). The transcript includes the initial public information, all public outputs so far, the command, and the public verification inputs for this event. Each genuine tag is appended
to the transcript. The joint private material \(V\) and the public transcript determine each receiver's private state. To check a presented tag, the receiver uses that state and the public transcript and may also use fresh independent randomness. Each receiver accepts genuine tags with probability one.

\begin{theorem}[Authentication budget]
Suppose event \(e\) has \(N_e\) receivers. For any target receiver and any
coalition of up to \(c_e\) other receivers, give the coalition those
receivers' private states. Suppose the target accepts with probability
at most \(\delta_e\in(0,1)\) when the coalition samples a replacement tag
from the genuine tag distribution given its states and \(H_e\), independently
of the target state given the same information. Then
\[
H(V\mid P)\ \ge\ \sum_e \min(N_e,c_e+1)\log_2(1/\delta_e).
\]
A separately authenticated delivery counts as one event with \(N_e=1\).
For an individual target and coalition in this experiment, let \(q>0\) be the actual replacement acceptance probability. The conditional mutual information between the target state and the genuine tag, given the public history and coalition state, equals its binary lower bound \(\log_2(1/q)\) exactly when the genuine and replacement joint laws of the public history, coalition state, target state, and tag agree conditional on acceptance.
\end{theorem}

Distinguishing genuine tags from independent replacements requires protected information.
\textit{Proof in Appendix~\ref{app:sec4-proof1}.}

\begin{proposition}[Authentication with imperfect genuine acceptance]
\label{prop:imperfect-genuine-acceptance}
Keep the fixed schedule and the same replacement experiment. At event
\(e\), suppose every target accepts a genuine tag with probability at
least \(a_e\) and accepts a replacement tag with probability at most
\(\delta_e\) for every eligible coalition, where \(0<\delta_e<a_e\le 1\).
Then
\[
H(V\mid P)\ \ge\ \sum_e \min(N_e,c_e+1)\,d_2(a_e\Vert\delta_e),
\]
where \(d_2(p\Vert q)\) is the relative entropy in bits between Bernoulli
laws with success probabilities \(p\) and \(q\).
\end{proposition}

A verifier that sometimes rejects genuine tags still needs protected information to distinguish them from replacements.
\textit{Proof in Appendix~\ref{app:imperfect-genuine-acceptance}.}

For a single transmission, Safavi-Naini and Wang bound receiver
impersonation and substitution probabilities by conditional mutual information\sourceLocatorCite[Theorem~7]{safavinaini1998asiacrypt} Their Appendix~I
uses the chain rule to combine the information terms across receivers.
Theorem~9 uses the replacement-tag experiment for a fixed public command
schedule and sums the tag contributions over the public transcript.

\begin{proposition}[Authentication demand across generations]
\label{prop:generation-authentication-demand}
If generation \(s\) has \(M_s=M_0R^s\) receivers, with \(R>1\), and each
receiver needs \(m\) separately authenticated deliveries satisfying the
bound with common error \(\delta\), the necessary budget through generation
\(t\) is
\[
mM_0\log_2(1/\delta)\,\frac{R^{t+1}-1}{R-1}.
\]
A supply of secret bits that grows at most polynomially with the generation index eventually falls below this quantity.
For \(m\) shared broadcasts in a generation, the corresponding receiver
factor is \(\min(M_s,c_s+1)\), where \(c_s\) is the coalition size the
scheme must withstand.
\end{proposition}

Separately authenticated deliveries require new protected information as the receiving population grows.
\textit{Proof in Appendix~\ref{app:generation-authentication-demand}.}

\begin{proposition}[Distinct protected receiver states]
\label{prop:distinct-receiver-state}
Suppose two receivers have identical verification
states and the coalition may include one of them.
The guarantee in Theorem~9 with \(\delta<1\)
requires distinct protected state for each such pair.
\end{proposition}

Revealing one receiver's identical state removes the protected information needed to distinguish the other receiver's genuine tags.
\textit{Proof in Appendix~\ref{app:distinct-receiver-state}.}

\begin{proposition}[Attaining the authentication entropy bound]
\label{prop:authentication-attainment}
The polynomial verification method of Desmedt, Frankel, and Yung, as described by Safavi-Naini and Wang\cite{safavinaini1998multireceiver}, attains the bound in the fixed-command replacement experiment when \(\delta_e=1/q_e\) for a prime power \(q_e\ge N_e\).

Fresh independent polynomials attain equality in the sum over a fixed schedule when the public history reveals nothing about the current polynomial.
\end{proposition}

Independent polynomial evaluations supply exactly the protected information needed against the allowed coalition. \textit{Proof in Appendix~\ref{app:authentication-attainment}.}

Because the genuine tag reveals the coefficients, the
sender draws a fresh polynomial for each event. The receiver knows
which command the schedule assigns to that event. The
polynomial check authenticates the tag for that fixed command.
If the receiver does not check the scheduled command, the tag alone gives no guarantee against substitution of arbitrary command text. The replacement experiment in Theorem 9 draws a tag before disclosure. Once the sender publishes the genuine tag, receivers that have not already accepted the event will accept that tag. A gate can record whether each receiver has already accepted the event. It can then prevent that receiver from accepting the event again.

\begin{figure}[!htbp]
\centering
\includegraphics[width=0.96\linewidth]{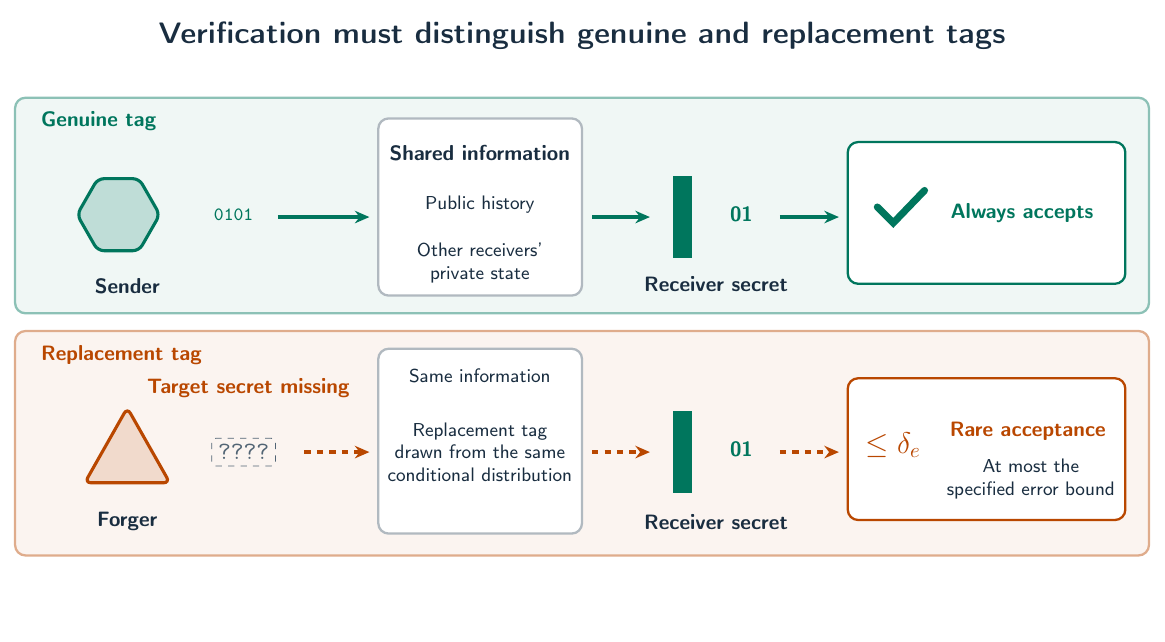}
\caption{The receiver always accepts a genuine tag. The forger draws a replacement from the genuine tag's distribution given the public history and coalition information. Given that information, the replacement is independent of the target's private state. Both experiments use the same verification rule. Theorem~9 assumes a specified upper bound on replacement acceptance.}
\label{fig:authentication}
\end{figure}

Figure~\ref{fig:authentication} shows what changes when
the coalition replaces the genuine tag. Given the public history and the coalition's private information, both tags have the same distribution, and the replacement tag is independent of the target receiver's private state.

\subsection{Leakage and the cost of failed attempts}

Consider a barrier that accepts exactly one secret key \(K\) drawn
from a finite set. The population pools its initial information and
random coins in \(U\), then chooses each guess using \(U\) and the
observations made after previous guesses. The observations include acceptance, rejection, timing information, and any other feedback available to any copy. Write \(Y_i\) for the observation after guess \(i\), padded
with a fixed stop symbol after termination. Let \(S_n\) be the sum of
the \(n\) largest prior key probabilities, or one if \(n\) covers the
key space.

\par
\ifdim\dimexpr\pagegoal-\pagetotal\relax<10\baselineskip
  \newpage
\fi
\begin{theorem}[Pooled leakage budget]
Let \(p\) be the probability that one of the first \(n\) guesses
equals \(K\). If \(p>S_n\), then
\[
d_2(p\Vert S_n)
\le I(K;U)+\sum_{i=1}^{n} I(K;Y_i\mid U,Y_1,\ldots,Y_{i-1}),
\]
where \(d_2\) is the relative entropy in bits between two Bernoulli
distributions. For a uniform key on \(M\) values, \(1\le n<M\),
success probability at least \(1-\delta\) requires the right-hand
side to be at least \((1-\delta)\log_2(M/n)-1\).
\end{theorem}

Information about the secret can increase the probability that the guesses cover it.
\textit{Proof in Appendix~\ref{app:sec4-proof2}.}

\begin{proposition}[Optimal guessing under silent rejection]
\label{prop:silent-rejection}
With \(U\) independent of \(K\), suppose all wrong guesses produce the same observation. Suppose also that the population receives no other information about the key before success. The optimal probability of breach in \(n\) guesses is exactly \(S_n\).
For a uniform key the probability is \(\min(n/M,1)\).
\end{proposition}

Identical rejection observations leave only a predetermined list of candidate keys.
\textit{Proof in Appendix~\ref{app:silent-rejection}.}

\begin{proposition}[Guessing capacity under lethal failure]
\label{prop:lethal-failure-guessing}
If a failed submission destroys the submitting copy before it can
try again, \(F\) failures require at least \(\max(0,F-N_{\rm initial})\) births
when at most \(N_{\rm initial}\) copies are eligible initially.

With at most \(b\) births, the number of attempts through the first success, or the total number if none succeeds, is at most \(N_{\rm initial}+b\).
With a uniform key, key-independent initial information and random coins, and silent rejection as above, the breach probability is at most \(\min((N_{\rm initial}+b)/M,1)\).
\end{proposition}

Each failed submission consumes an eligible copy, so births and initial stock bound the number of attempts.
\textit{Proof in Appendix~\ref{app:lethal-failure-guessing}.}

For a uniform secret on $M$ keys and an optimal posterior list of
size $n<M$, subtracting the classical list-decoding Fano bound\cite[Corollary 3]{sakai2020fano} from $\log_2 M$ gives the sharp
mutual-information bound $d_2(p\|n/M)$, where $p$ is the list success
probability. The simpler uniform estimate in Theorem~10 follows by
relaxing the binary bound. Sakai also gives bounds for a fixed nonuniform prior\sourceLocatorCite[Corollary 1]{sakai2020fano} Here the list represents guesses made across adaptive attempts, and the chain rule accounts for each observation given the history already shared.

\begin{proposition}[Leakage threshold per observation]
\label{prop:leakage-per-observation}
Fix a target success
probability \(p_\star>S_n\), with \(0<S_n<1\). Suppose the initial mutual information \(I(K;U)\) is at most
\(I_0\) bits and the observation terms in Theorem~10 sum to at most
\(n\ell\) bits.
Then a success probability of \(p_\star\) or more is ruled out if
\[
  \ell < \frac{d_2(p_\star\|S_n)-I_0}{n}.
\]
The average includes observations after failed guesses and any feedback about success or timing. It also includes the padded slots after termination.
\end{proposition}

A target success probability requires a minimum total information budget.
\textit{Proof in Appendix~\ref{app:leakage-per-observation}.}

\begin{proposition}[Information available before the final guess]
\label{prop:pre-final-feedback}
Each guess depends only on initial information and earlier
observations. Even if the population stops early, the first $n-1$
observations and its initial information determine every guess it
makes within the budget of $n$. Consequently, for $p>S_n$,
\[
 d_2(p\Vert S_n)
 \leq I(K;U)+\sum_{i=1}^{n-1}
 I(K;Y_i\mid U,Y_1,\ldots,Y_{i-1}).
\]

For $n=1$, only the initial information can help select the guess.
For $n>1$, if the initial information is at most $I_0$, a target
$p_\star>S_n$ therefore requires average information over the first
$n-1$ feedback slots of at least
\[
 \frac{d_2(p_\star\Vert S_n)-I_0}{n-1}.
\]
This requirement is informative when the numerator is positive.
\end{proposition}

Although the final response may tell the population whether it succeeded, it arrives too late to influence any guess.
\textit{Proof in Appendix~\ref{app:pre-final-feedback}.}

\begin{proposition}[Attaining the pooled-information bound]
\label{prop:pooled-information-attainment}
For a uniform key and \(1\le n<M\), every success
probability \(p\in[n/M,1]\) can be attained by an
initial list with mutual information
\(d_2(p\|n/M)\) about the key.

Condition on that list. The full transcript attains
the bound exactly when the observations from the
batch reveal no additional information about the key.
A silent batch with fixed timing satisfies this
condition. Any observable success signal or
termination time belongs in the transcript.
\end{proposition}

A list that is more likely to contain the key concentrates precisely the information required for its success probability.
\textit{Proof in Appendix~\ref{app:pooled-information-attainment}.}

\begin{proposition}[Information cost when the transcript records success]
\label{prop:recorded-success-information}
Let \(K\) be uniform on \(M\) keys and let \(1\le n<M\).
Suppose the transcript \(T\) determines a list of exactly \(n\) distinct
guesses and whether the key belongs to that list. Write \(p\) for the
probability of success and \(h_2(p)\) for the entropy in bits of a
Bernoulli variable with success probability \(p\). Then
\[
 I(K;T)\ge d_2(p\|n/M)+h_2(p).
\]
A fixed batch reporting only the initial list and a final bit indicating success attains this bound.
\end{proposition}

Recording success reveals which side of the guessed list contains the key.
\textit{Proof in Appendix~\ref{app:recorded-success-information}.}

Section~7.2 applies this bound to a 64-bit key and a budget of 29,710 guesses.

\section{Search time and evaluation cost}

A short program can still take a long time to run. Fix $c\ge 0$ as the constant in the assumed lower bound on the probability of sampling a program. To account for program length and running time, suppose one program of length \(\ell\) succeeds within time \(t\)
and each trial draws it with conditional probability at least
\(p=2^{-c\ell}\). Run \(N\ge 1\) trials per batch, each with a time
budget \(t>0\). Given the history before each batch, suppose the trials are independent. If they are dependent, require the same lower bound on each trial's success probability after all earlier trials in the batch have failed. Assume success can be verified within the trial budget. For the elapsed-time bound, suppose the searcher can run all trials in a batch and verify their results within $t$ units of time.

\begin{proposition}[Elapsed time for parallel search]
\label{prop:parallel-search-time}
Under the preceding sampling, verification, and batch execution assumptions, the conditional probability that
a batch fails is at most \((1-p)^N\).
If \(K_{\rm batch}\) counts batches through the first success, then
\(\Pr(K_{\rm batch}>k)\le (1-p)^{Nk}\), and

\[
  \mathbb E[tK_{\rm batch}]\le\frac{t}{1-(1-p)^N}
  \le t\left(1+\frac{2^{c\ell}}{N}\right).
\]

When \(Np\le 1\), the upper bound is at most
\(2t/(Np)\). The term \(t\) accounts for the duration
of a batch.

Marginal success probabilities alone do not imply the
batch bound.
\end{proposition}

Parallel trials shorten the wait for success, but a completed batch still takes time.
\textit{Proof in Appendix~\ref{app:parallel-search-time}.}

\begin{proposition}[Evaluation cost of blind search]
\label{prop:blind-search-evaluation-cost}
For blind search, let the unique successful candidate be uniform among
\(M=2^\ell\) candidates. Each evaluation reports only success or failure. We count evaluations until the searcher verifies the successful candidate, assigning infinite cost if it never does.

The probability of verifying the successful candidate
within \(q\) evaluations is at most \(\min\{q/M,1\}\).
The expected number of evaluations through first
verified success is at least \((M+1)/2\).
Testing a random ordering one candidate at a time
attains this bound.

For any randomized strategy, there is also a fixed
target with expected evaluation cost at least
\((M+1)/2\).
\end{proposition}

Without information distinguishing untested candidates, each additional evaluation can cover at most one additional possible target.
\textit{Proof in Appendix~\ref{app:blind-search-evaluation-cost}.}

Parallelism can reduce elapsed time. If every evaluation in the successful batch counts toward the work, the total may exceed the successful candidate's position in the ordered schedule.

Levin (1973)\cite{levin1973search} gives the sequential-search
precedent. Chaitin (2012)\cite{chaitin2012software} uses
description-weighted mutations with explicit oracles. The exact
blind-search expectation is the needle-in-a-haystack result of Droste,
Jansen, and Wegener (2006)\cite{droste2006blackbox}, given in Section~4
of the Dortmund technical report CI-162/04.
\begin{proposition}[Expected batch count]
\label{prop:parallel-search-batch-count}
Under the assumptions of
Proposition~\ref{prop:parallel-search-time},
the expected number of batches satisfies

\[
 \mathbb E[K_{\rm batch}]\le \frac{1}{1-(1-p)^N}
 \le \frac{1}{1-e^{-Np}}
 \le 1+\frac{1}{Np}.
\]

For a fixed lower bound \(p>0\) on each trial's
conditional success probability, the last two bounds
approach one batch as \(N\) grows.
\end{proposition}

Increasing the batch size reduces the expected number of batches toward the unavoidable minimum of one.
\textit{Proof in Appendix~\ref{app:parallel-search-batch-count}.}

At \(Np=1\), the last two bounds are \(1/(1-e^{-1})\), or about \(1.58\), and \(2\), respectively.  A single batch can require multiple evaluations.

\section{What computational authentication assumes}

In November 2026, the Cryptography Incident Review Group reported that
new results reduced the estimated asymptotic cost of quantum attacks on
certain structured-lattice problems.\cite{cirg2026lattice} The group considered the parameter sizes in current NIST standards. At those sizes, it judged the reported method far more costly than previously known attacks. Anthropic's results improve the asymptotic quantum complexity of several structured-lattice problems. The authors explicitly state that their algorithms are not practical for the standardized parameter sets of ML-KEM and ML-DSA. The paper does not give corresponding algorithms for general learning with errors or general short integer solution problems\sourceLocatorCite[Abstract, overview, and Sections 9.6, 12.5, and 31.4--31.5]{anthropic2026galactic}
In an interview with Genkina, Peikert explained that the published algorithms were too inefficient to change the security assessment of the current standards. That assessment concerns the published mathematical results, not the undisclosed discoveries mentioned by government authorities\cite{genkina2026cryptography}.
A reduction between computational problems does not by itself establish an efficient solver.
In a separate paper, Anthropic gives classical randomized reductions from approximate shortest-vector search to the short integer solution problem and the shortest independent vectors problem.
Its reduction to learning with errors is quantum and requires access to a solver or distinguisher circuit with a specified success probability or distinguishing advantage.
The latter reduction treats continuous Gaussian errors and does not establish a corresponding result for Module-LWE.
The authors' polynomial running-time bounds for these reductions do not provide meaningful estimates of concrete attack costs\sourceLocatorCite[Theorems A--C and 10.2; Definition 20.1; Section 23.1]{anthropic2026searchsvp} A third paper establishes a quantum reduction from finding short dual lattice vectors to distinguishing Gaussian noise modulo a fixed lattice from uniform noise. It also gives quantum reductions in both directions between learning with errors and the approximate shortest independent vectors problem at small noise rates, subject to restrictions on the parameters and coherent access to circuits without quantum advice. A further theorem shows that specified improvements to existing reductions would imply quasi-polynomial quantum algorithms for lattice problems; it does not establish that those improvements exist\sourceLocatorCite[Theorems A, B, 20.1, and 21.2]{anthropic2026dualattack} A fourth paper strengthens the conditional security basis of public-key encryption through classical reductions from the gap shortest vector problem to decision learning with errors. For a suitable parameter family of Regev's encryption scheme, a classical polynomial-time adversary that distinguishes encryptions under chosen-plaintext attack with inverse-polynomial advantage would yield a classical polynomial-time algorithm for the gap shortest vector problem with an approximation factor nearly linear in lattice rank, at the ranks covered by the reduction. The construction uses an exponential modulus and increased dimension. The extension of the reduction to polynomial moduli requires a dimension nearly quadratic in the original lattice rank and additional restrictions on the noise width. Neither result establishes security without a hardness assumption\sourceLocatorCite[Theorems 1.2--1.3; Corollaries 1.4 and 8.3; Section 1.1, Limitations]{anthropic2026classicalpke} The accompanying Lean development documents differences between its formal statements and the printed results, including the computational model and runtime accounting. Its scheme-specific statements concern asymptotic parameter families rather than practical attacks on deployed standards\sourceLocatorCite[Repository documentation, \texttt{docs/departures.md}]{anthropic2026galactic} The formal verification configurations specify the declarations to be checked and the permitted axioms; we have not independently executed those checks.

In separate reporting, Volz and Savage\cite{volzsavage2026ecc} cited unnamed
sources who described a mathematical attack on elliptic-curve cryptography
that could be mounted without a quantum computer. One source suggested that the attack applied only to a weaker variant of elliptic-curve cryptography. The report did not establish its
severity or scope. It also reported that the National Security Agency asked
the labs to limit further work to small teams coordinating with the agency.

A message authentication code lets parties that share a secret
key verify a tag on a message. A one-way function takes polynomial time to compute. If the input is chosen uniformly at random, every probabilistic polynomial-time algorithm given the output and the input length has only a negligible chance of finding any input that produces that output. A probability is
negligible if it eventually falls below every inverse
polynomial in the input length. For computational message authentication
codes that resist existential forgery under adaptive chosen-message
attack, one-way functions are necessary and sufficient\sourceLocatorCite[Theorem~6.3.3 and Exercise~7]{goldreich2004basic}

A digital signature lets a verifier check that a message was signed
under the private key corresponding to a public key. Rompel
(1990)\cite{rompel1990signatures} shows that one-way functions are
necessary and sufficient for signatures that resist existential
forgery under adaptive chosen-message attack. In this security model, an efficient adversary may obtain signatures on messages it chooses but must produce a valid signature on a new message to win. If one-way
functions do not exist, no efficient signature scheme meets this
security definition. If a containment gate relies on such signatures to authorize an action, its guarantee depends on a computational assumption.

For example, Katz and Lindell\cite{katzlindellfdh}
(Theorem~13.11) prove that RSA with full-domain hashing
resists existential forgery under adaptive chosen-message
attack if the RSA problem is hard for the specified key
generator and the hash function is modeled as a random
oracle. The oracle assigns an independent uniform value to
each new input and returns that value whenever the input
recurs. Collision resistance alone does not justify this
model. Even when the signature is genuine, a holder can
present the same signed request repeatedly.

A bit commitment lets a sender fix a bit and reveal it later.
Computational hiding means that an efficient receiver cannot tell
which bit was committed with more than negligible advantage.
Honest-sender statistical binding requires that an honestly generated commitment transcript have a negligible probability of admitting a valid opening to the other bit. Horvitz
(2007)\cite{horvitz2007cryptography}, Lemma~3.2.1, proves that a
commitment with these properties implies a one-way function in the
lemma's circuit model.

Levin (1987)\cite{levin1987oneway} gives a fixed, time-bounded
universal construction. Under his definitions, pseudorandom generators exist exactly when the iterates of that construction meet a specific criterion for the difficulty of inversion. This equivalence establishes existence without giving a numerical security estimate for a particular signature implementation.

The execution limit in Theorem~6 instead follows from the gate's
accounting rule: every execution must consume a distinct approval.
A signature can help the gate verify who issued an approval. To enforce the limit, the gate must also check every execution within the boundary and prevent anyone from using the same approval twice.

H{\aa}stad et al.\cite[Theorem 6.3]{hastad1999prg} establish that
pseudorandom generators exist if and only if one-way functions exist.
Together with the authentication equivalences above, this result
identifies the common existence assumption for those computational
guarantees.

\section{Containment controls and worked examples}

\subsection{What enforces the guarantee}

Schneier advocates cryptographic agility in response to the increasing pace of cryptanalysis\cite{schneier2026cryptography}.
Such agility can reduce exposure to newly discovered weaknesses. The National Security Agency's December 2026 advisory recommends migrating cryptographic infrastructure to approved post-quantum algorithms, updating certificates and software signatures, and isolating systems that cannot yet be upgraded\sourceLocatorCite[Actions 2--6]{nsa2026immediatepqc} Replacing cryptographic algorithms changes the computational assumptions on which their protection depends. Isolation can instead restrict which operations a program can perform. The guarantees below identify the enforcement conditions needed when computational hardness cannot be assumed.

Table~\ref{tab:control-guarantees} shows which guarantees survive the loss of computational hardness. Signature-based guarantees require hardness. If every covered event passes through a gate and consumes a distinct approval, the number of events cannot exceed the available approvals. Information-theoretic authentication survives under its secret-state premises. If the defender can operate a mechanism that stops the target without relying on computational hardness, physical shutdown remains possible.

The experiments of Reworr et al.\ illustrate why the defender's access and the integrity of its measurements matter. With defenders using the attackers' own model but relying on network access alone, the mean fraction of machine time under attacker control rose to 19.8\%, compared with the administrative-access result reported in Section~1. The authors assumed that attackers could not revoke the defenders' administrative access through a compromised machine. They did not test whether defenders would collude with attackers. Some defenders interfered with the measurement while attacker processes continued to run. The authors conclude that ``containment evaluations need an external check that agents cannot alter''\sourceLocatorCite[Sections 5.2, 5.5, and 6]{reworr2026containment}
A measured reduction in attacker control therefore does not by itself establish an unconditional enforcement guarantee. Such a guarantee requires the corresponding enforcement premises to hold.

\begin{table}[!ht]
\centering
\small
\caption{Enforcement mechanisms and their guarantees under unrestricted computation.}
\label{tab:control-guarantees}
\begin{tabular}{@{}>{\raggedright\arraybackslash}p{.19\linewidth}
                >{\raggedright\arraybackslash}p{.23\linewidth}
                >{\raggedright\arraybackslash}p{.51\linewidth}@{}}
\hline
Control & Enforcement class & Guarantee and premise \\
\hline
Weight signing & Computational & The signature-based provenance guarantee depends on hardness (\S6). A separate gate limits executions under the one-use and mediation conditions of Theorem 6. \\
Compute attestation & Computational & Remote admission based on a computationally authenticated report inherits the signature premise (\S6). \\
Authenticated shutdown & Computational or information-theoretic verification, with physical enforcement & Signature-based verification inherits the premise in \S6. Information-theoretic verification can retain its guarantee under its trust premises. Theorem~9 gives a necessary secret budget. Theorem 7 gives conditions for a birth gate to preserve working controls across generations. \\
Sandboxing & Counting authority when it meters operations & An operation cap survives if every covered operation consumes a distinct approval under Theorem 6. \\
Credential-gated APIs & Computational authentication or counting authority & In a fixed context, a stateless verifier accepts copies of a credential and its response state with the original marginal probability under Theorem 5. A mediated request cap survives when each request consumes a distinct approval under Theorem 6. \\
\hline
\end{tabular}
\end{table}

Weight signing lets a loader check the provenance of model weights.
Maruseac describes how Kaggle handles signed model artifacts. Publishing tools sign them before upload. Kaggle verifies the signatures at upload, and users can verify them independently\sourceLocatorCite[slide 10]{maruseac2025kaggle} The signature guarantee depends on computational hardness. Suppose every execution must pass through a separate gate.
For each execution, the gate verifies that the authority
issued an unused approval and consumes that approval.
The bound in Theorem~6 then holds independently of the
signature check.
\par
Compute attestation supplies evidence about the state of a machine.
A remote party verifies that evidence and applies an admission policy to the
reported state. In Signal's SVR3 key-recovery system, clients use remote
attestation when establishing enclave sessions and abort connections that
present unexpected measurements or configurations\sourceLocatorCite[Sections 4.1 and 6]{connell2024svr3} Suppose a computationally secure signature authenticates the evidence. The remote decision then depends on the same hardness assumption as the signature.
Local controls enforce any restrictions on what can execute on the machine.

The defender must authenticate the shutdown command and have a working mechanism that stops the target. In Dell's PowerEdge implementation,
the server's out-of-band management controller authenticates and authorizes
Redfish management operations and can power off the host\sourceLocatorCite[Sections 2.5, 2.6.3, and 3.3.6]{werner2018redfish}  Section~3.1 examines shutdown controls that software copies inherit. Theorem~9 gives a necessary
secret-information budget for the verification guarantee under its receiver
and coalition assumptions. Theorem~7 gives conditions under which an
admission gate preserves working shutdown controls across generations.
\par
Sandboxing restricts the operations an execution can perform.
Agache et al.\ describe how AWS Lambda uses Firecracker microvirtual machines to isolate workloads. Device emulation enforces configurable limits on disk operations, network operations, and bandwidth\sourceLocatorCite[Sections 3.3 and 4.1.2]{agache2020firecracker} If every covered operation passes through a gate that deducts its cost from the corresponding budget, the sandbox can limit resource use or program executions.
\par
A credential-gated application programming interface checks the caller's
credential before accepting a request. In the Lambda architecture reported
by Agache et al., the invocation front end authenticates and authorizes
requests before the worker executes the function\sourceLocatorCite[Section 4.1.1]{agache2020firecracker} Copies of the credential and its response state have the original
credential's marginal acceptance probability in the setting of Theorem~5.
If the gate consumes a distinct approval for each accepted request, the
accounting argument of Theorem~6 applies with accepted requests as the
counted events.

Hall describes information-theoretic encryption using the one-time pad. The one-time pad provides confidentiality without a bound on the adversary's computing power if the secret key is uniformly random, independent of the message, at least as long as the message, and never reused\sourceLocatorCite[Final question]{hall2026encryption}
Confidentiality alone, however, does not limit unauthorized program executions or prevent the acceptance of unauthorized commands. Those requirements need separate enforcement and authentication guarantees.

In Dziembowski and Maurer's bounded-storage model\cite{dziembowski2002storage}, a public random string is available
temporarily. The security proof permits unrestricted computation and
limits how much information about the string the adversary can retain.
This is a resource premise. For containment, consider what the population can still learn after the scheme's public data become unavailable. The corresponding bound must apply to that information. When copies can pool retained information, the relevant budget
is their joint retained state. If defenders limit how many copies can contribute and what other state they can access, the storage limit per copy bounds how much information the copies can retain together.

\FloatBarrier

\subsection{Containment budgets at outbreak scale}

Moore, Shannon, and Brown (2002) report 29,710 newly detected infections
during the hour beginning at 14:00 UTC on August~1, 2001, in their study
of Code Red\sourceLocatorCite[Section IV.A.1 and Figure~6 of their study]{moore2002codered}
 We use that observed count to set the scale of the following hypothetical
containment scenarios.

\textbf{Execution limit.} Take the observed 29,710 new detections in one
hour as a benchmark for demand. Suppose the gate begins with no outstanding approvals, issues at most eight approvals per second, and consumes a distinct approval for each covered execution. Theorem 6 limits executions to $8\times3600=28{,}800$ for
the hour, 910 below the benchmark. The issuance rate and coverage are scenario assumptions.

\begin{figure}[!htbp]
\centering
\includegraphics[width=0.96\linewidth]{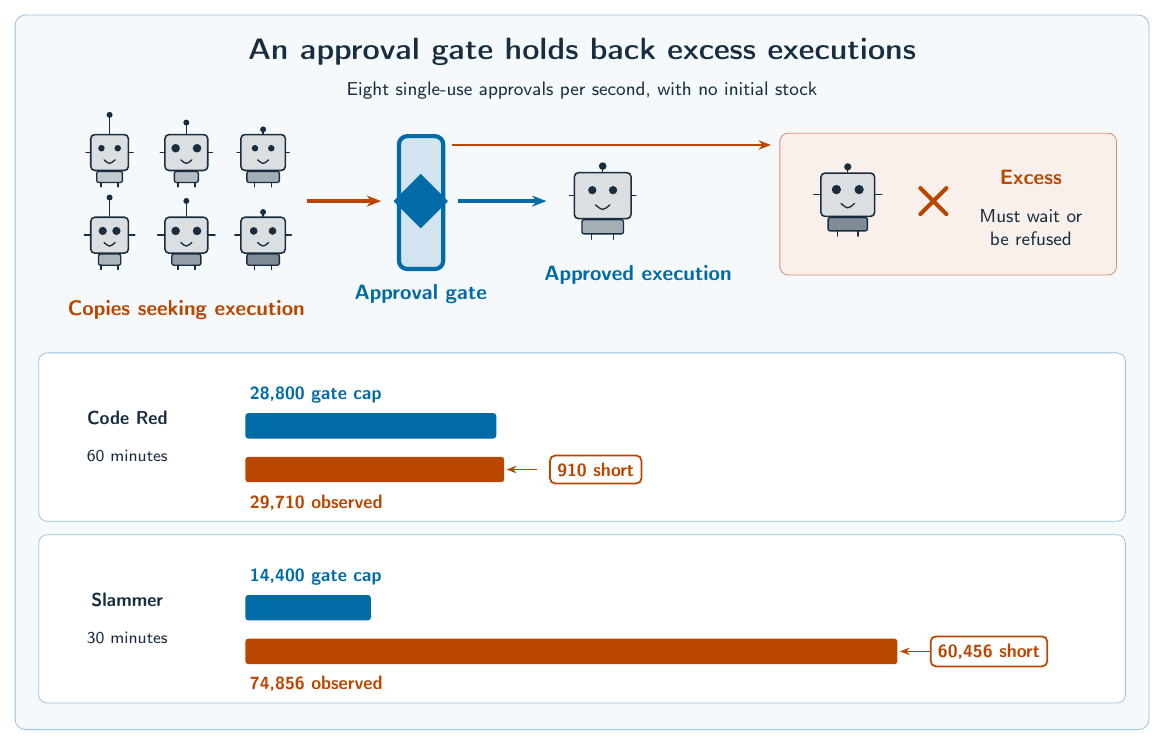}
\caption{An eight-approval-per-second gate falls short of both observed demand benchmarks. With no initial stock, it supplies 28,800 approvals in the Code Red hour and 14,400 in the first 30 minutes of Slammer. The observed counts are 29,710 and 74,856, leaving shortages of 910 and 60,456. The measurements do not specify arrival times within either window. The gate illustration assumes complete mediation and single-use approvals; the differing robot shapes and shades represent illustrative variation among copies.}
\label{fig:execution_comparison}
\end{figure}

Moore et al.\cite[p.~37]{moore2003slammer} report observing
74,856 distinct IP addresses infected by Slammer in the first
30 minutes. Use that observed count as a second hypothetical measure of demand. Assume each covered execution requires one approval. Starting
with no outstanding approvals, the same gate can issue at most
\(8\times1800=14{,}400\) approvals in that window, 60,456 fewer than
the benchmark. Figure~\ref{fig:execution_comparison} compares the hypothetical gate's capacity with each observed count over the corresponding observation window.

Meeting the Slammer benchmark within 30 minutes would require an average issuance rate of at least \(74{,}856/1800\), or about
42 approvals per second.

\textbf{Pooled leakage.} Use the Code Red count to set a
hypothetical budget of $29{,}710$ total guesses against one uniform 64-bit key.
By Theorem 10, a success probability of at least $0.9$ requires the initial
information and the pooled transcript together to carry at least
$0.9(64-\log_2 29{,}710)-1$, which exceeds 43 bits. The binary-divergence bound in Theorem~10 gives the stronger requirement \(d_2(0.9\Vert 29{,}710/2^{64})>43.7\) bits. The guess budget and key length are scenario inputs.
The sharper bound in Section~4.1 requires that this much information be available before the response to the final guess. With no initial information
about the key, the first 29,709 feedback slots must therefore convey
more than $43.7/29{,}709$ bits per slot on average, or more than
$0.00147$ bits per slot. If the transcript determines all 29,710 distinct guesses and whether
the key was among them, the bound in Section~4.1 raises the requirement
to more than 44.2 bits, since the success term alone is at least
\(0.9(64-\log_2 29{,}710)\). 

\textbf{Rotation.} Suppose 29,710 carriers are active throughout one hour
and face four sequential layers. At each layer, assume a crossing rate of
$10^{-6}$ per carrier per hour. The resulting population crossing rate is
$0.02971\,\mathrm{h}^{-1}$. With independent Poisson rotation that erases
all progress at rate $1\,\mathrm{h}^{-1}$, Theorem~3 bounds the probability
of a breach within the hour by
\[
  2\left(\frac{0.02971}{1+0.02971}\right)^4
  \approx 1.4\times10^{-6}.
\]

For comparison, a target of $10^{-6}$ per rotation cycle at this fixed population gives the threshold $0.02971(10^{6/4}-1)\,\mathrm{h}^{-1}$ from Section~2.2. A rate of $0.910\,\mathrm{h}^{-1}$ suffices. At twice the population, held fixed at that larger size, the threshold doubles, so $1.820\,\mathrm{h}^{-1}$ suffices for the same per-cycle target. The full-hour calculation includes cycles that could finish after the deadline. It can therefore overstate the probability of breach within the hour.
With \(c=0.02971\) the population crossing rate in inverse hours, the
deadline-sensitive bound from Section~2.2 is
\( (c^4/6)\int_0^1 s^3(2-s)e^{-(c+1)s}\,ds < 1.8\times10^{-8}\).
It certifies the \(10^{-6}\) target at a Poisson reset rate of $1\,\mathrm{h}^{-1}$.

\begin{proposition}[Zero-rotation deadline bound]
\label{prop:zero-rotation-deadline}
In the population-scaled model of Section~2.2, let
\(A(t)=\int_0^t N(s)\,ds\) be the cumulative population
activity by the deadline and \(T\) the calendar time to breach
with zero rotation.
Conditional on the full population path \(N=(N(s))_{s\ge0}\),
\[
   \Pr(T\le t\mid N)
   \le \min\left\{1,\frac{A(t)^k}{k!}\prod_{i=1}^k a_i\right\}.
\]
Averaging this bound over population paths gives a sufficient
zero-rotation test for a deadline breach target.
\end{proposition}

Every stage must finish within the available cumulative activity.
\textit{Proof in Appendix~\ref{app:zero-rotation-deadline}.}

The equal-rate application below uses the constant population
of the one-hour scenario.

\begin{proposition}[Optimal spacing of complete resets]
\label{prop:optimal-fixed-spacing}
Suppose the stage times are independent exponentials with positive rates,
and the defender fixes \(m\) complete reset times in advance over a horizon
\(H>0\). Each reset erases all progress and restarts the stage clocks
independently with the same rates.
Write \(G(u)=\Pr(S>u)\), where \(S\) is the sum of the stage times.
For interval lengths \(u_0,\ldots,u_m\) summing to \(H\), the probability of avoiding breach is \(\prod_{i=0}^{m}G(u_i)\). It satisfies
\[
\prod_{i=0}^{m}G(u_i)\le G\bigl(H/(m+1)\bigr)^{m+1},
\]
with equality at equal spacing. For two or more stages, equality
requires all interval lengths to be equal. For one stage, every
allocation with the same total interval length gives the same product.
\end{proposition}

Equal spacing avoids leaving an unnecessarily long uninterrupted
interval for completing all crossings.
\textit{Proof in Appendix~\ref{app:optimal-fixed-spacing}.}

Eliazar and Reuveni\cite{eliazar_reuveni_sharp_tail} derive the survival
probability under periodic restart and study its dependence on the hazard
rate. Lorenz\cite{lorenz2016deadline}, Theorem~3.1, gives the deadline survival product for a common restart cutoff and a final leftover interval, attributing the formula to Wu. Here the deadline and reset count are fixed, and the defender may choose intervals of different lengths.

Wolter\cite[Section~5.1, Eq.~(5.2) in the author manuscript]{wolter2010deadlines}
gives the deadline survival product for independent attempts with unequal
restart intervals, including an interval cut short by the deadline.
When population size varies over time, we measure each interval by the population activity accumulated during it.

With two or more independent exponential stages and complete resets, every optimal schedule chosen in advance allocates equal activity to each interval. During a period of zero activity, several calendar
times can correspond to the same reset threshold.

\begin{proposition}[Optimal reset spacing with downtime]
\label{prop:scheduled-reset-downtime}
Suppose activity accrues at a constant rate \(a>0\) while the system
operates and no stage advances while a reset is in progress. Fix a
calendar deadline \(T\) and \(m\) complete resets with known total
downtime \(D\le T\). Each completed reset starts an independent
attempt at stage zero. If \(G\) is the no-reset survival function in
activity time and \(\log G\) is concave, equal operating intervals
minimize breach probability by \(T\). That probability is
\[
1-G\!\left(\frac{a(T-D)}{m+1}\right)^{m+1}.
\]
For two or more independent exponential stages, equality requires all operating intervals to have the same length.
\end{proposition}

Only the operating intervals contribute to crossing activity.
\textit{Proof in Appendix~\ref{app:scheduled-reset-downtime}.}

If the activity rate varies over time, the amount of operating
activity left depends on when the downtime occurs.

\begin{proposition}[Optimal resets for a known population path]
\label{prop:known-activity-schedule}
Return to instantaneous resets. Suppose the population path is known and evolves independently of the crossing clocks. Use the crossing rates \(a_iN(s)\) from Section~2.2 and schedule
\(m\) complete resets. If \(A(H)=0\), the breach probability is zero
for every schedule. If \(A(H)>0\), take the \(j\)th reset when
\(A(s)\) first reaches \(jA(H)/(m+1)\), for \(j=1,\ldots,m\).
This schedule minimizes breach probability, attaining
\(1-\overline F_A(A(H)/(m+1))^{m+1}\), where \(\overline F_A\)
is the survival function of the sum of independent exponential
stage times with rates \(a_i\) in activity time.
\end{proposition}

Equal activity between resets replaces equal calendar-time spacing
when population size varies.
\textit{Proof in Appendix~\ref{app:known-activity-schedule}.}

\begin{proposition}[Optimal resets triggered by observed activity]
\label{prop:observed-activity-minimax}
Under the population-scaled exponential-stage model, suppose
the defender observes population activity and has a budget of
\(m\) instantaneous complete resets. The schedule may use the
observed population history and independent randomization,
but not observations of the stage clocks.

If the final activity \(A(H)=A_{\max}>0\) is known in advance, reset
when \(A(s)\) first reaches \(jA_{\max}/(m+1)\), for \(j=1,\ldots,m\).
This rule attains the minimum breach probability on every
population path with total activity \(A_{\max}\).

If only an upper bound \(A_{\max}>0\) on the final activity is known,
set \(L=A_{\max}/(m+1)\) and use the thresholds \(jL\), skipping
those not reached by the deadline. The probability of no
breach is at least \(\overline F_A(L)^{m+1}\).

If \(A_{\max}\) is the supremum of admissible activity totals, this
rule minimizes the worst-case breach probability among the
stated policies. A budget of \(m\) complete resets can
guarantee a breach ceiling \(\varepsilon\) exactly when
\[
\overline F_A\bigl(A_{\max}/(m+1)\bigr)^{m+1}\ge 1-\varepsilon.
\]
For two or more stages, each additional reset strictly
lowers the minimax breach probability when \(A_{\max}>0\).
The minimum reset budget is one less than the smallest
number of intervals satisfying this test.
\end{proposition}

Activity thresholds prevent an unexpectedly large population
from accumulating too much uninterrupted crossing activity.
\textit{Proof in Appendix~\ref{app:observed-activity-minimax}.}

\begin{proposition}[Sufficient reset budget and asymptotic risk]
\label{prop:activity-reset-scaling}
Under the preceding activity-threshold policy, write
\(n=m+1\) and \(C=(\prod_{i=1}^k a_i)/k!\).
The deadline breach probability is at most
\(\min\{1,CA_{\max}^k/n^{k-1}\}\).
For \(k\ge2\) and a risk ceiling \(\varepsilon\in(0,1)\),
it suffices to use at least
\(\max\{1,\lceil(CA_{\max}^k/\varepsilon)^{1/(k-1)}\rceil\}\)
intervals.

When \(A_{\max}\) is the supremum of admissible activity totals,
the exact minimax breach probability \(R_n\) satisfies
\(n^{k-1}R_n\to CA_{\max}^k\) for \(k\ge2\).
For \(k=1\), every schedule in this policy class gives
survival probability \(e^{-a_1 a}\) on a path of total
activity \(a\).
\end{proposition}

For multiple stages, shortening each uninterrupted interval
reduces its completion probability faster than the number
of intervals increases.
\textit{Proof in Appendix~\ref{app:activity-reset-scaling}.}

The sufficient interval count gives an upper limit for the
search for the minimum reset budget.

\paragraph{Resets triggered by observed stages.}
A defender who observes each crossing can reset on entry to the last stage before breach. De Bruyne et al.\cite{debruyne-randon-furling-redner-2020} derive a renewal law for diffusions reset at a threshold. De Bruyne and Mori\cite{debruyne-mori-2023} optimize expected payoff with a cost per reset. Kurt and Kharoufeh\cite[Theorem~1]{kurt2010limitedrepairs} study a system that undergoes periodic inspections and allows a limited number of imperfect repairs. They derive a threshold policy to minimize expected discounted cost. We cap the reset count and minimize breach probability at every deadline.

\begin{theorem}[Optimal resets with observed stages]
Start at stage zero with \(k\) sequential exponential advances of
positive rates \(a_1,\ldots,a_k\) in activity time. A defender observes
each completed advance and has a budget of \(m\) instantaneous,
complete resets. The final advance ends the process. For \(k\ge2\),
resetting immediately upon each entry to stage \(k-1\), until the
budget is exhausted, minimizes breach probability at every deadline
among nonanticipating policies. Its breach time has the law
\[
  E+\sum_{j=0}^{m}\sum_{i=1}^{k-1}X_{j,i},
\]
where \(E\) has exponential rate \(a_k\), each \(X_{j,i}\) has
exponential rate \(a_i\), and all these clocks are independent.
For \(k=1\), all such policies have the same exponential breach time
with rate \(a_1\).
\end{theorem}

Resetting immediately before the final advance repeats the largest available prefix.
\textit{Proof in Appendix~\ref{app:sec7-proof1}.}

Lugtigheid's finite-horizon repair model minimizes expected cost and
restores repair eligibility upon replacement \cite[Sections 4.2--4.3]{lugtigheid2008systems}.
Its type-II virtual-age model permits a complete reset of virtual age
\cite[Appendix E]{lugtigheid2008systems}. Theorem~11 uses a single reset
budget and stops at first breach. Its policy minimizes breach probability
at every deadline.

For an exogenous population path with rates \(a_iN(s)\), the same
comparison applies at each calendar deadline \(t\) by evaluating
breach risk at cumulative activity \(A(t)\).

\begin{proposition}[Optimal observed-stage resets with a retained prefix]
\label{prop:observed-fixed-prefix}
Keep the observation and reset budget of Theorem~11, but let a reset at
stage \(j\) return the process to \(\min(j,\zeta)\) for a fixed integer
\(0\le \zeta\le k-1\). If \(\zeta<k-1\), resetting on each entry to stage \(k-1\)
until the budget is exhausted still minimizes breach probability at
every deadline. The optimal activity-time breach law is
\[
   \sum_{i=1}^{\zeta} X_i
   + \sum_{j=0}^{m}\sum_{i=\zeta+1}^{k-1} X_{j,i}
   + E,
\]
where all terms are independent, \(X_i\) and \(X_{j,i}\) have rate
\(a_i\), and \(E\) has rate \(a_k\). If \(\zeta=k-1\), every policy has this
law with the double sum empty.
For an exogenous population path, evaluate the law at \(A(t)\)
for the conditional risk by calendar time \(t\).
\end{proposition}

Resetting immediately before the final advance forces the longest
erasable sequence of crossings to be repeated.
\textit{Proof in Appendix~\ref{app:observed-fixed-prefix}.}

\begin{proposition}[Optimal observed-stage resets with varying retained prefixes]
\label{prop:observed-varying-prefix}
For reset \(j\), replace the fixed prefix by \(R_j\in\{0,\ldots,k-1\}\).
The vector \((R_1,\ldots,R_m)\) is independent of the advance clocks,
though its entries may be dependent. At stage \(s\), reset \(j\) returns
the process to \(\min(s,R_j)\). The defender may know the entire
vector in advance or learn each entry when using the corresponding
reset. Apply each reset at stage \(k-1\). If a reset leaves the stage
unchanged, allow another reset there immediately, before any further
activity. This policy minimizes breach probability at every deadline.
Conditional on the prefix vector, its breach time in activity units
has the law
\[
   \sum_{i=1}^{k-1}\sum_{\ell=1}^{1+\#\{j:R_j<i\}} X_{i,\ell}+E,
\]
where \(j\) ranges from \(1\) to \(m\). The independent exponential waits
\(X_{i,\ell}\) have rate \(a_i\), and \(E\) has rate \(a_k\). All waits
are independent of the prefix vector.
\end{proposition}

Using each reset at the last unfinished stage maximizes the number of crossings it erases.
\textit{Proof in Appendix~\ref{app:observed-varying-prefix}.}

\begin{proposition}[Optimal resets with general paused stage clocks]
\label{prop:general-paused-clocks}
Start at stage zero. Suppose each clock pauses outside its stage and the intervals between successive rings are arbitrary positive lengths. Let
\(S_{i,n}\) be the time of ring \(n\) on the clock for advance \(i\),
measured in cumulative residence in stage \(i-1\). Assume the ring
times are finite and strictly increasing. For each realization, use the same clock paths and sequence of retained prefixes \(R_j\) for every policy. As in the preceding proposition, reset \(j\) returns stage \(s\) to \(\min(s,R_j)\). For layer \(i<k\), let
\(b_i=\#\{j:1\le j\le m,\ R_j<i\}\)
be the number of resets that can erase its completed crossing.
Using each reset immediately at stage \(k-1\) attains the largest
breach time on that realization,
\[
\sum_{i=1}^{k-1} S_{i,\,1+b_i}+S_{k,1}.
\]
The deadline comparison also holds when the clock paths and reset
prefixes depend on one another.
\end{proposition}

With paused clocks, maximizing the number of repeated crossings
also maximizes the cumulative time spent in their stages.
\textit{Proof in Appendix~\ref{app:general-paused-clocks}.}

\begin{proposition}[Delayed resets with fresh deterministic waits]
\label{prop:fresh-delayed-reset}
Suppose there are two stages with deterministic waits \(a,b>0\) and
one complete reset. Each visit starts a fresh wait. Resetting on
entry to the final stage gives breach time \(2a+b\).
Waiting \(s\in(0,b)\) in that stage before resetting gives breach
time \(2a+b+s\), preventing breach at deadlines in
\([2a+b,2a+b+s)\). With paused clocks, both policies instead give
breach time \(2a+b\).
\end{proposition}

A delayed reset can erase elapsed waiting time as well as completed
crossings.
\textit{Proof in Appendix~\ref{app:fresh-delayed-reset}.}

\begin{proposition}[One reset with partial waiting-time credit]
\label{prop:partial-wait-credit}
In the preceding two-stage model, suppose the reset keeps a fraction
\(\theta\in[0,1]\) of the elapsed final wait and restarts the first wait.
Resetting \(s\in[0,b)\) units into the final stage gives breach time
\(2a+b+(1-\theta)s\). Breach can be avoided by deadline \(d\) exactly
when \(d<2a+(2-\theta)b\).
For \(\theta<1\), the upper endpoint is a supremum.
For \(\theta=1\), resetting on entry to the final stage attains
the upper endpoint \(2a+b\).
\end{proposition}

Only the fraction of waiting-time credit erased by the reset adds
to the final-stage delay.
\textit{Proof in Appendix~\ref{app:partial-wait-credit}.}

\begin{proposition}[Repeated resets with partial waiting-time credit]
\label{prop:repeated-wait-credit}
With \(m\ge1\) resets in the same two-stage example, let a reset in the
final stage retain the fraction \(\theta\) of all accumulated final-wait
credit, including credit from earlier visits. Let a reset in the first
stage leave saved final-wait credit intact. The defender can avoid breach
by deadline \(d\) exactly when
\[
d<(m+1)a+b+m(1-\theta)b.
\]
The upper endpoint is unattained for \(\theta<1\) and attained
for \(\theta=1\).
\end{proposition}

Each reset can add another first-stage wait and erase some accumulated
final-stage credit.
\textit{Proof in Appendix~\ref{app:repeated-wait-credit}.}

\begin{proposition}[Deadline protection with deterministic fresh waits]
\label{prop:deterministic-fresh-deadline}
For \(k\) stages with deterministic fresh waits \(a_1,\ldots,a_k>0\),
write \(S=\sum_{i=1}^k a_i\). With a budget of \(m\ge1\) complete
resets, the defender can avoid breach by deadline \(d\) exactly when
\(d<(m+1)S\).
The supremum \((m+1)S\) is unattained. For every policy, including randomized policies, there is a deadline below that supremum at which its breach probability is positive. A policy designed specifically for that deadline can make the probability zero. With no resets, breach occurs at \(S\).
\end{proposition}

Resetting just before completion can force almost an entire run to be repeated. In the two-stage example with one reset, this permits protection at any deadline \(d<2a+2b\). \textit{Proof in Appendix~\ref{app:deterministic-fresh-deadline}.}

With complete resets, a defender who observes only the population
history and does not know the final activity total may have to decide
whether to reset before the possible population paths diverge.

\begin{proposition}[Limits of scheduling from observed population history]
\label{prop:unknown-activity-path}
Take a two-hour deadline, two stages of unit rate in activity time,
and one complete reset. Suppose both population paths have size one
during the first hour, after which one falls to zero and the other
rises to three. Their total activities are one and four.
The respective optimal reset times are 30 and 80 minutes.
No policy that observes only population history, even with independent
randomization, attains both optima.
\end{proposition}

The two paths require different decisions before the defender can
distinguish them.
\textit{Proof in Appendix~\ref{app:unknown-activity-path}.}

\begin{figure}[!htbp]
\centering
\includegraphics[width=0.96\linewidth]{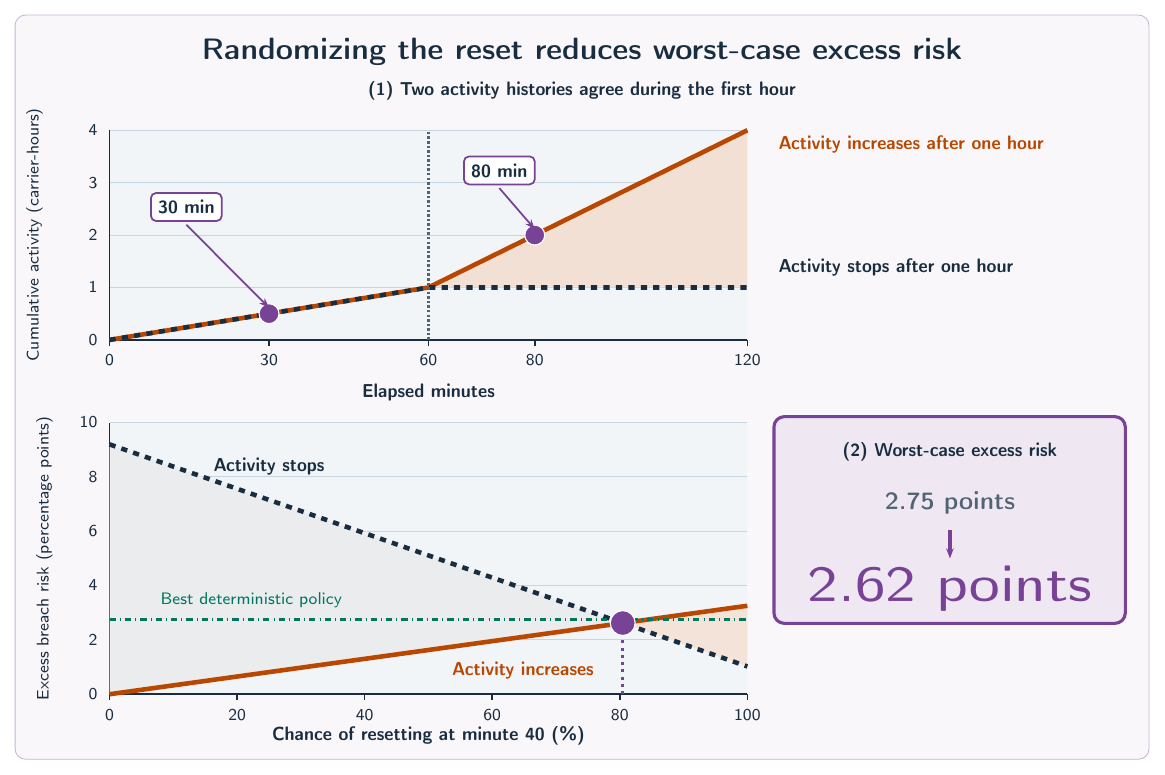}
\caption{Randomization reduces worst-case expected excess breach risk from 2.75 to 2.62 percentage points. (1) The activity histories agree for the first hour but have optimal reset times of 30 and 80 minutes. (2) The defender resets at minute 40 with probability 80.5 percent and otherwise waits. After waiting, the defender resets at minute 80 only if the population rises to three. The best deterministic policy resets at about minute 46.4. Excess risk is measured relative to the best schedule for each history.}
\label{fig:activity_comparison}
\end{figure}

Panel~(1) of Figure~\ref{fig:activity_comparison} shows why the same early observations lead to different optimal reset times.

\FloatBarrier

\begin{proposition}[Minimax excess risk with an unknown population path]
\label{prop:two-path-minimax}
In the two-path example of Proposition~\ref{prop:unknown-activity-path},
suppose the defender can make at most one instantaneous complete
reset using only observed population history and independent randomness.
Fix either population path before the defender draws that randomness.
On each path, measure the excess breach probability over the minimum
attainable with advance knowledge of that path.

The smallest possible value of the larger of the two expected
excesses is
\[
\frac{2}{8e+e^4}.
\]
The defender attains it by resetting at minute 40 with probability
\[
p=\frac{9e^3}{8(e^3+8)}.
\]
Otherwise, the defender waits until the second-hour population is
known, resets at minute 80 if the population rises to three, and
leaves the reset unused if it falls to zero.
No deterministic policy attains this minimum.
\end{proposition}

Randomization balances the expected losses on the two paths.
\textit{Proof in Appendix~\ref{app:two-path-minimax}.}

The minimum worst-case expected excess is about 2.62 percentage points.

\noindent\textbf{How much randomness the schedule needs.}
Panel~(2) of Figure~\ref{fig:activity_comparison} shows how the probability of resetting at minute 40 affects the two expected excesses when the alternative is the conditional waiting policy.
Their intersection gives the smallest possible worst-case
expected excess. We next determine how closely a defender
can approach it with a limited supply of random bits.

\begin{proposition}[Optimal early reset time at a fixed probability]
\label{prop:fixed-early-reset-probability}
In the preceding two-path model, fix the probability \(p\) of
resetting strictly before the first hour ends.
The minimum worst-case expected excess is
\[
V(p)=\min_{1/2\le x<1}\max\{f_p(x),g_p(x)\},
\]
where \(x\) is the early reset time in hours and
\[
f_p(x)=e^{-1}\left(\frac{1-p}{4}+p(x-1/2)^2\right),
\qquad
g_p(x)=e^{-4}p(2-x)^2.
\]
For \(p=0\), waiting gives \(V(0)=1/(4e)\).
For \(0<p\le e^3/(e^3+9)\), the optimal early time is minute 30.
For larger \(p\), the unique point where the two losses agree
minimizes their maximum.

The best deterministic policy resets at
\[
x=\frac{2+e^{3/2}/2}{1+e^{3/2}}.
\]
\end{proposition}

At a fixed early-reset probability, averaging the early reset
times cannot increase either expected loss.
\textit{Proof in Appendix~\ref{app:fixed-early-reset-probability}.}

The best deterministic reset occurs at about minute 46.4 and
gives a worst excess of about 2.75 percentage points, less than
the \(100/(4e)\) percentage points from waiting.

\begin{proposition}[Optimal scheduling with finitely many random bits]
\label{prop:finite-random-bit-schedule}
Suppose the defender has at most \(b\) independent fair bits
and no other source of randomness in the preceding two-path model.
The exact minimum worst-case expected excess is
\[
\min_{k\in\{0,\ldots,2^b\}}V(k/2^b).
\]
Two fair bits suffice to improve on every deterministic policy,
whereas one fair bit does not.
\end{proposition}

A finite supply of fair bits restricts the early-reset probability
to a finite grid.
\textit{Proof in Appendix~\ref{app:finite-random-bit-schedule}.}

With one bit, the only additional choice is \(p=1/2\), for
which \(V(1/2)=1/(8e)>V(1)\).
With two bits, resetting at minute 37 on three of the four strings
and waiting on the fourth gives
\[
\max\{f_{3/4}(37/60),g_{3/4}(37/60)\}<0.02675<V(1).
\]
The minute-37 example establishes the improvement even when the
defender must reset at a whole minute. Optimizing the early time
for each feasible probability gives the same minimum with four,
five, or six bits because \(13/16\) minimizes the loss on all three
grids. The gap above the unrestricted optimum is then about
\(3.97\times10^{-4}\) percentage points. Seven bits permit an early
reset probability of \(103/128\), reducing the gap to about
\(1.22\times10^{-7}\) percentage points.
An eighth bit gives no further improvement.

In the four-stage scenario, one scheduled reset at 30 minutes minimizes
the one-hour breach probability. For the four equal rates, the survival
function is $G(u)=e^{-cu}\sum_{j=0}^3(cu)^j/j!$, with $c=0.02971$ in
inverse hours. The exact model probabilities are $1-G(1)$ without a reset
and $1-G(1/2)^2$ with a midpoint reset. They round to
$3.170\times10^{-8}$ and $4.010\times10^{-9}$, respectively, a reduction
by a factor of $7.906$. Thus one complete reset is the minimum budget for a one-hour
breach ceiling of \(10^{-8}\) in this scenario: the exact
zero-reset risk exceeds the ceiling and the midpoint reset
brings it below the ceiling. The simplex bound gives a
completion probability of at most
$(c/2)^4/4!$ in each half-hour interval. Summing over the two intervals
gives a midpoint breach probability below $4.07\times10^{-9}$.

If the defender observes each stage crossing and can reset immediately, Theorem~11 gives the optimum with one complete reset. The defender resets after the third crossing. The breach time is the sum of seven independent exponential waits at the common rate. With the same one-hour exposure and numerical rate as in the scheduled-reset example, the breach probability is \(e^{-c}\sum_{j=7}^{\infty}c^j/j!\approx 3.95\times10^{-15}\). If the reset retains the first two completed layers, it forces only the third crossing to be repeated. The breach time then has five exponential waits and the one-hour risk is \(e^{-c}\sum_{j=5}^{\infty}c^j/j!\approx 1.88\times10^{-10}\). Thus one observed-stage reset meets the \(10^{-8}\) ceiling when it erases at least one completed crossing. Retaining all three completed crossings gives the no-reset risk, which exceeds the ceiling.

\begin{figure}[!htbp]
\centering
\includegraphics[width=0.96\linewidth]{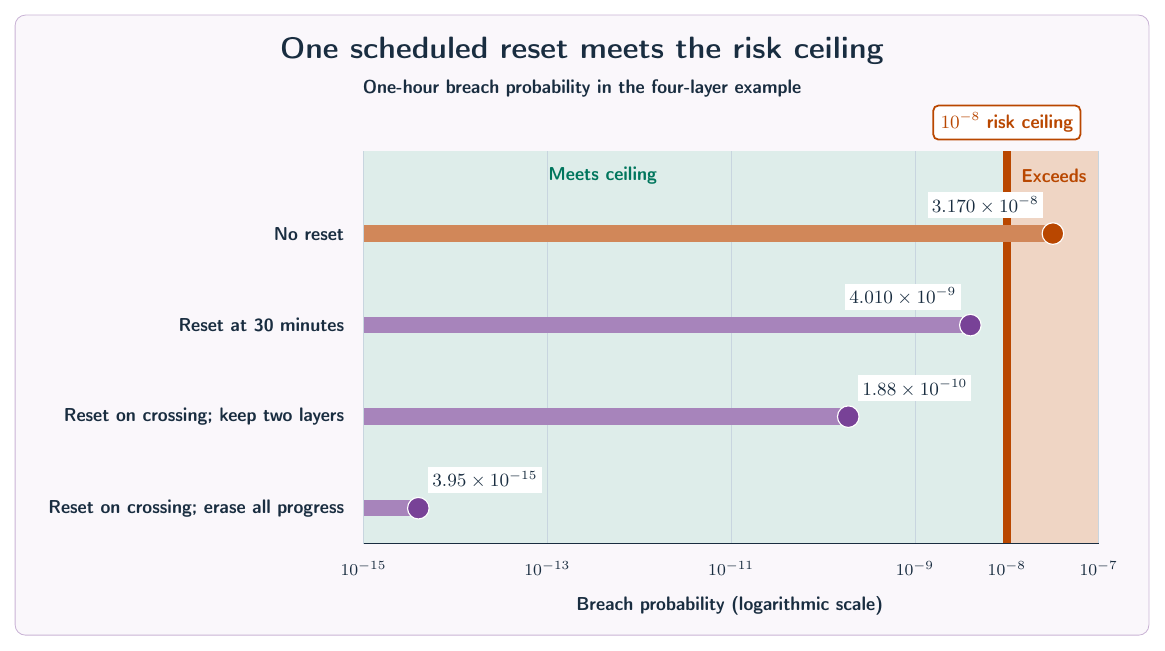}
\caption{One complete reset at 30 minutes brings the one-hour breach probability below one in 100 million in this four-layer example. A defender who observes the third crossing can reduce the risk further by resetting immediately. The two observed policies retain two completed layers or erase all progress. The horizontal scale is logarithmic.}
\label{fig:reset_risk}
\end{figure}

Suppose the reset retains all three crossings with probability \(q\)
and retains two otherwise, independently of the advance clocks.
Let \(P_2\) and \(P_3\) be the respective one-hour risks for retaining
two and three. The mixed risk is \(P_2+q(P_3-P_2)\), so it meets the
\(10^{-8}\) ceiling exactly when
\(q\le (10^{-8}-P_2)/(P_3-P_2)\). The cutoff is about \(0.311\). Figure~\ref{fig:reset_risk} compares
the four one-hour risks for the fixed reset rules.

\textbf{Secret-key supply.} Suppose the defender must send one separately authenticated command
to each of 29,710 receivers by the end of the hour. The participants initially have no shared or prepositioned secret material. The link supplies all the secret material they use for verification and provisioning. For replacement-tag acceptance
probability at most $2^{-64}$ per delivery, Theorem~9 requires at least
$29{,}710\times64=1{,}901{,}440$ bits of joint secret entropy. Suppose each receiver gets a fresh independent 64-bit secret. The construction in Section~4 then attains this entropy cost in the fixed-command replacement experiment. Gr\"unenfelder et al.\ (2023) report a distilled secret-key rate of
$3.0\,\mathrm{Mbit/s}$ over $102.4\,\mathrm{km}$ of fibre in their
Table~1.\cite{grunenfelder2023qkd}
If the link sustains that rate for one hour and protected provisioning
makes $0.01\%$ of the distilled bits available to the intended receivers
by the deadline, the usable supply is $1{,}080{,}000$ bits. It falls
$821{,}440$ bits below the necessary budget. This supply covers at most 16,875 deliveries. Suppose each receiver obtains its fresh independent secret before receiving its command and all deliveries meet the deadline. At the nominal link rate, a usable fraction of 0.0177\% then suffices for all 29,710 deliveries. The one-hour operating duration and usable fraction are assumptions of the scenario. The experiment reports a security parameter for the distributed key, whereas the command calculation bounds the probability of accepting a replacement tag. These quantities describe different risks.

Fan-Yuan et al.\cite[p.~2]{fanyuan2026highrate} measured a secure
key rate of \(3.08\pm0.20\)~Mbit/s over 100~km. If the link sustained
the central reported rate for one hour, it would produce
\(1.109\times10^{10}\) bits. The \(1{,}901{,}440\)-bit requirement
would consume about \(0.0171\%\) of that output. The remaining
examples use the \(3.00\)~Mbit/s benchmark.

\textbf{Two hours of observed arrivals.}
Moore, Shannon, and Brown also report 28,583 newly detected hosts in
the hour beginning at 15:00 UTC on August 1 (Section IV.A.1 and
Figure 6 of their study). Use the two reported counts as arrivals. Suppose each arrival requires a separately authenticated delivery by the end of the second hour. Theorem~9 requires at least
$64(29{,}710+28{,}583)=3{,}730{,}752$ bits of joint secret entropy at
the same replacement-tag acceptance ceiling per delivery. At the nominal link rate of $3.00\,\mathrm{Mbit/s}$ and the
baseline usable fraction of $0.01\%$, two hours supply
$2{,}160{,}000$ bits, leaving a shortfall of $1{,}570{,}752$ bits.
Suppose each receiver gets its fresh independent secret before delivery and all deliveries meet the two-hour deadline. At the nominal link rate, a usable fraction of $0.0173\%$ suffices for all 58,293 deliveries.
If the first cohort must receive its commands by the end of the first
hour, that fraction supplies only $1{,}868{,}400$ bits by then, below
the $1{,}901{,}440$ bits required for the first cohort.

\begin{proposition}[Secret supply at successive deadlines]
\label{prop:successive-secret-deadlines}
Consider a fixed public schedule of separately authenticated deliveries
under Theorem~9. Delivery $i$ is due by $d_i$ and has replacement-tag
acceptance ceiling $2^{-b_i}$ for a positive integer $b_i$. For each deadline $d$, consider all deliveries made through
$d$, including any made before their due dates. Suppose a secret
string $V_d$ of fixed length at most $S(d)$ bits represents the
private material available through $d$, including any initial stock.
At each delivery through $d$, the receiver's private verification
state is determined by $V_d$ and the public history available
before that delivery. Applying Theorem~9 to events through
each deadline $d$ gives
\[
  \sum_{i:\,d_i\le d} b_i \le S(d).
\]

Conversely, suppose \(S(d)\) counts independent uniform
secret bits actually available by \(d\), including initial stock.
Suppose unused bits can be stored and each command can be securely
provisioned and delivered at its deadline without consuming
additional secret bits. Each assigned block must remain uniform
given the public transcript immediately before its tag is sent.
Under these conditions the displayed inequalities suffice.
If the fixed schedule requires earlier delivery, apply the same
test at the actual scheduled delivery times.
\end{proposition}

Secret material arriving after a delivery cannot authenticate that
delivery.
\textit{Proof in Appendix~\ref{app:successive-secret-deadlines}.}

\begin{proposition}[Minimum initial secret reserve]
\label{prop:minimum-secret-reserve}
Consider a deterministic sequence of demands and secret-bit
arrivals under the preceding allocation assumptions. Let
$t_1<\cdots<t_n$ be the distinct applicable delivery times.
Write $U_j$ for the cumulative number of secret bits required
through $t_j$, with $U_0=0$, and $S^{\rm link}_j$ for the cumulative
number of usable bits supplied through $t_j$ by the link.
The initial reserve and the link supply consist of mutually
independent uniform bits. The least initial reserve is
\[
 R_*=\max\left\{0,\max_{1\le j\le n}(U_j-S^{\rm link}_j)\right\}.
\]
\end{proposition}

The initial reserve must cover the largest cumulative shortage,
not merely the balance at the final deadline.
\textit{Proof in Appendix~\ref{app:minimum-secret-reserve}.}

\begin{figure}[!htbp]
\centering
\includegraphics[width=0.96\linewidth]{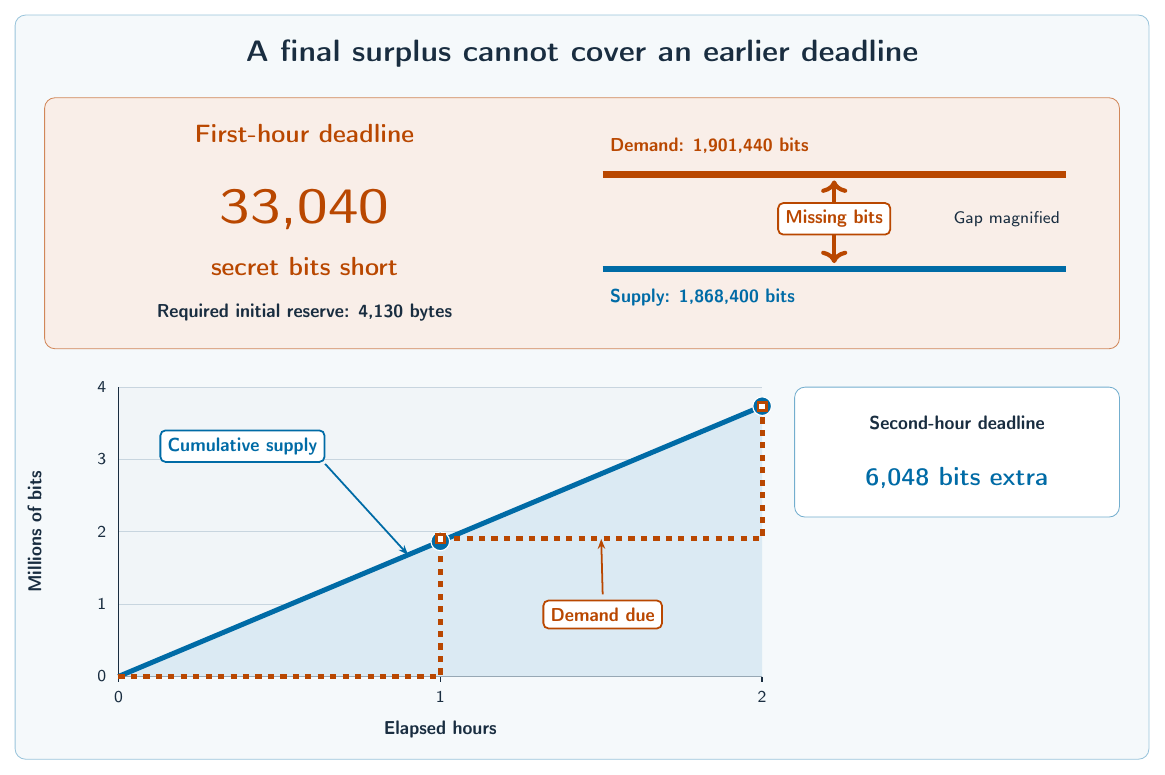}
\caption{A final surplus of 6,048 bits conceals a first-hour shortage of 33,040 bits. With no initial reserve, the link supplies 1,868,400 usable bits per hour. Cumulative demand reaches 1,901,440 bits at the first deadline and 3,730,752 at the second. Meeting both deadlines requires an initial reserve of 4,130 bytes. The upper illustration magnifies the first shortage.}
\label{fig:deadline_balance}
\end{figure}

\paragraph{\textbf{An early shortage despite a final surplus.}}
Return to the two observed hourly counts and suppose
$0.0173\%$ of the $3.00\,\mathrm{Mbit/s}$ link output is
usable. The link supplies $1{,}868{,}400$ usable bits per hour.
If each cohort must receive its commands by the end of its
own hour, the cumulative deficits in bits are
\[
\begin{aligned}
 U_1-S^{\rm link}_1&=1{,}901{,}440-1{,}868{,}400=33{,}040,\\
 U_2-S^{\rm link}_2&=3{,}730{,}752-3{,}736{,}800=-6{,}048.
\end{aligned}
\]
The minimum initial reserve is therefore $33{,}040$ bits,
or $4{,}130$ bytes. Suppose both cohorts can receive their commands at the end of the second hour. The only deficit is then negative, so the defender needs no initial reserve. Although both schedules have the same total demand and link supply, only the earlier deadline creates a need for an initial reserve. Figure~\ref{fig:deadline_balance} compares cumulative supply and demand at both deadlines before adding a reserve.

\begin{proposition}[Minimum usable fraction of secret-bit supply]
\label{prop:minimum-usable-fraction}
With a fixed initial reserve, the delivery deadlines
determine the minimum usable share of the link output.
Let $R$ be the initial number of secret bits and $L_j$
the cumulative number of bits the link produces through
$t_j$. Suppose a common fraction $f\in[0,1]$ is usable,
so that $S^{\rm link}_j=\lfloor fL_j\rfloor$. This convention rounds the
cumulative supply down to a whole number of bits.

At any deadline with $L_j=0$, the reserve must cover $U_j$.
Provided it does, define
\[
 f_*=\max\left(\{0\}\cup
 \left\{\frac{U_j-R}{L_j}\colon L_j>0\right\}\right).
\]
If $f_*>1$, even the entire link output is insufficient.
Otherwise $f_*$ is the least feasible fraction.

If the usable fraction can be set only in multiples of $h$,
where $1/h$ is a positive integer, the least feasible setting
is $h\lceil f_*/h\rceil$ whenever $f_*\le1$ and the
zero-output deadlines are covered.
\end{proposition}

The most demanding delivery deadline determines the usable fraction
required from the link.
\textit{Proof in Appendix~\ref{app:minimum-usable-fraction}.}

\paragraph{\textbf{The first deadline sets the required share.}}
With zero initial reserve, the nominal link produces
$10{,}800{,}000{,}000$ bits per hour. Separate hourly
deadlines require the larger of the two fractions
\[
 \frac{1{,}901{,}440}{10{,}800{,}000{,}000}
 \quad\hbox{and}\quad
 \frac{3{,}730{,}752}{21{,}600{,}000{,}000}.
\]
The first is larger and equals $2{,}971/16{,}875{,}000$.
A common second-hour deadline requires only the second
fraction, $2{,}159/12{,}500{,}000$, or $0.017272\%$.

Suppose the defender can adjust the usable share in steps
of $0.0001$ percentage point. The smallest settings are
$0.0177\%$ for separate deadlines and $0.0173\%$ for the
common deadline. At $0.0176\%$, the first hour supplies
$1{,}900{,}800$ bits, leaving a shortage of $640$ bits.
At $0.0177\%$, it supplies $1{,}911{,}600$ bits, leaving
$10{,}160$ bits after the first cohort receives its commands.

\paragraph{\textbf{Zero rotation and the cycle-count bound.}}
Hold the population constant at the value used in the scenario. Apply the zero-rotation bound to one hour of exposure with four equal crossing rates. Measuring time in hours, the waiting-time region has volume \(1/4!\) for the one-hour exposure. Thus the one-hour breach probability without rotation is at most
\((0.02971)^4/4! < 3.25\times 10^{-8}\), so zero rotation already
meets the \(10^{-6}\) ceiling under this model.
The deadline comparison in Section~2.2 extends the direct zero-rotation bound to every complete rotation rate in this scenario. For the cycle-count comparison at the same one-hour breach probability ceiling of
$10^{-6}$, let $r$ be the numerical rotation rate in inverse hours.
The untruncated bound from Theorem~3 is
$F(r)=(1+r)(0.02971/(0.02971+r))^4$. Its logarithmic derivative
$1/(1+r)-4/(0.02971+r)$ is negative for $r\geq0$.
The solution of $F(r)=10^{-6}$ lies between $1.101$ and $1.102$,
so a rate of $1.102\,\mathrm{h}^{-1}$ suffices.

\paragraph{\textbf{Poisson rotation at the tighter breach ceiling.}}
For the same four-layer system, impose the one-hour breach ceiling
\(10^{-8}\) used in the scheduled-reset comparison. Run a Poisson
clock of rate \(c+r\), where \(c=0.02971\,\mathrm{h}^{-1}\) and \(r\)
is the reset rate. At each tick, an unfinished process advances with
probability \(c/(c+r)\) and otherwise returns to stage zero. Breach
is absorbing. Starting from stage zero, update the stage probabilities
at each tick and average the breach probability over the Poisson
number of ticks in one hour. At both rates below, summing through 32 ticks leaves an omitted
Poisson mass below \(8\times10^{-28}\). The geometric tail bound
appears with the calculation under Code availability.
At \(r=2.076\,\mathrm{h}^{-1}\) the computed risk is
\(1.000323\times10^{-8}\), rounded to seven significant figures.
At \(r=2.077\,\mathrm{h}^{-1}\) it is \(9.998104\times10^{-9}\)
at the same precision. The truncation and rounding errors are
smaller than either endpoint's distance from the ceiling.
By the deadline comparison in Section~2.2, these rates bracket the
minimum sufficient Poisson reset rate. At the upper endpoint, the Poisson clock generates an hourly average of \(2.077\) reset times. The
midpoint schedule above meets the same risk ceiling with one reset
time fixed in advance.

\begin{figure}[!htbp]
\centering
\includegraphics[width=0.88\linewidth]{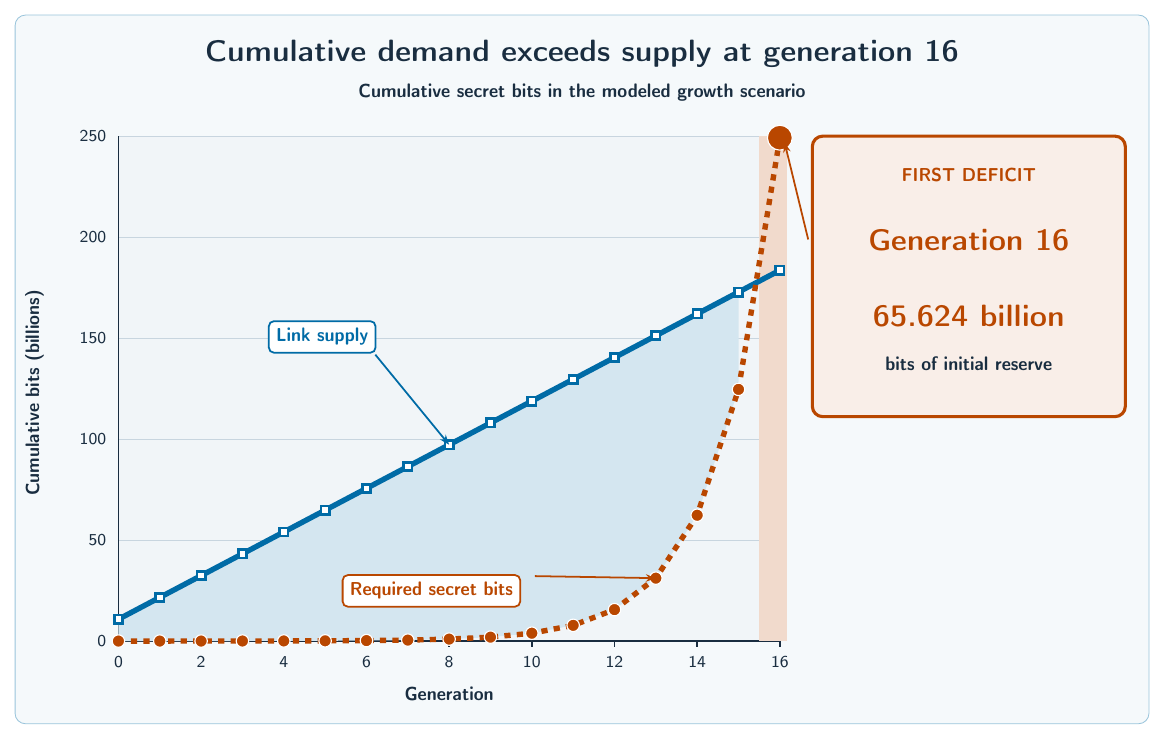}
\caption{Required secret bits first exceed available supply at generation 16. The modeled population starts with 29,710 receivers and doubles each hour. Each receiver requires one separately authenticated delivery per generation. The link supplies 10.8 billion usable bits per hour, with no initial reserve. At generation 16, demand reaches 249,223,642,240 bits and supply reaches 183,600,000,000 bits. Meeting every deadline through that generation requires an initial reserve of 65,623,642,240 bits.}
\label{fig:generation_supply}
\end{figure}

\paragraph{\textbf{First generation with a key shortfall.}}
In a separate scenario, the population starts with 29,710 receivers in generation zero and doubles with each one-hour generation. Require one separately
authenticated delivery per receiver per generation, with replacement-tag
acceptance probability at most $2^{-64}$. Suppose the initial stock is zero, the link sustains the reported rate, and the defender can distribute all distilled bits securely. Through generation $g$, Theorem~9 requires at least
$1{,}901{,}440(2^{g+1}-1)$ bits, while the link supplies
$10.8\times10^9(g+1)$ bits. At generation 15, the entropy requirement is
at least 124,610,870,400 bits and the supply is 172,800,000,000 bits.
The ratio of the required entropy lower bound to the supplied
bits is proportional to
\[
 \frac{2^{g+1}-1}{g+1}
 =\frac{1}{g+1}\sum_{j=0}^{g}2^j.
\]
This is the mean of the $g+1$ powers of two from $2^0$ through
$2^g$. It increases with $g$ because each new power exceeds
every earlier one. Allow one hour of supply for generation zero. The first shortfall relative to Theorem 9's lower bound occurs at the generation-16 deadline, 17 hours after production begins. By that deadline the link supplies 183,600,000,000 bits,
and Theorem~9 requires at least 249,223,642,240 bits of joint secret entropy. Figure~\ref{fig:generation_supply}
shows where the required budget first exceeds the supply.

\begin{proposition}[When the final deficit determines the reserve]
\label{prop:final-deficit-sufficiency}
Subtract each period's new supply from its demand. If
these differences never decrease, the final balance
determines the minimum reserve. Constant supply and nondecreasing demand
give one instance of this condition.
Suppose the link supplies $s$ uniform secret bits before the first
deadline and another $s$ between each pair of successive deadlines.
All link-supplied bits and initial reserve bits are mutually independent. Let $D_g$ be
cumulative demand through deadline $g$ minus $(g+1)s$, the supply by then
before counting the initial reserve. Suppose the storage and provisioning assumptions above hold and demand never decreases from one deadline to the next. The minimum reserve through deadline $G$ is
\[
 \max\{0,D_0,D_G\}=\max\{0,D_G\}
.
\]

More generally, let \(d_g\) be the demand at deadline \(g\)
and \(s^{\rm link}_g\) the usable supply since the preceding deadline, with
\(s^{\rm link}_0\) the supply before the first deadline.
Write
\[
D_g=\sum_{i=0}^{g}(d_i-s^{\rm link}_i).
\]
If the increments \(d_i-s^{\rm link}_i\) are nondecreasing, the minimum
initial reserve through deadline \(G\) is \(\max\{0,D_G\}\).
\end{proposition}

When demand minus new supply never decreases, the nonnegative reserve needed at the final deadline also covers every earlier deficit.
\textit{Proof in Appendix~\ref{app:final-deficit-sufficiency}.}

In the doubling example, meeting every deadline through
generation 16 requires an initial reserve of 65,623,642,240 bits.

\begin{proposition}[Feasibility with finite secret storage]
\label{prop:finite-secret-storage}
Even if a link supplies enough secret bits by every deadline, the defender may lack the storage to keep them until they are needed.
Fix the public delivery schedule. At each boundary, the minimum storage required equals the largest subsequent shortfall measured from that boundary, or zero if no shortfall occurs.

Divide the schedule into \(n\) periods. In period \(j\),
the link supplies \(s^{\rm link}_j\) usable bits before the scheduled
deliveries. Their total requirement \(u_j\) is the sum of
the individual bit requirements \(b_i\) for those deliveries. The defender can use new bits immediately, store the unused bits, and discard any excess. During each period, the defender has enough space to receive and allocate the supply. The storage limit applies after that period's deliveries.

Let \(C_0=R\) be the initial reserve. For \(1\le i<n\),
let \(C_i\) be the number of secret bits the defender can
carry from period \(i\) into period \(i+1\). This limit
includes secret material already placed with receivers.
Given the public history, a string of \(C_i\) bits must
represent all private information retained for later
verification and provisioning. The initial bits and new
supplies are mutually independent and uniform. The preceding
conditions on protected provisioning and the secrecy of
unused blocks continue to hold.

Set \(X_0=0\). The cumulative deficit through period \(j\) is
\[
 X_j=\sum_{k=1}^{j}(u_k-s^{\rm link}_k).
\]
The schedule is feasible exactly when
\[
 C_i\ge X_j-X_i
 \qquad (0\le i<j\le n).
\]
The inequalities with \(i=0\) give the initial reserve
requirement. Each remaining inequality specifies how much
secret material must survive a particular storage boundary.
\end{proposition}

Every storage boundary must preserve enough secret material to cover subsequent deficits.
\textit{Proof in Appendix~\ref{app:finite-secret-storage}.}

\begin{proposition}[Minimum common secret-storage capacity]
\label{prop:minimum-secret-storage}
When the initial reserve covers all cumulative deficits,
the least common storage capacity across the internal
boundaries is
\[
 C_*=\max\bigl(\{0\}\cup
 \{X_j-X_i:1\le i<j\le n\}\bigr).
\]

If the same capacity also limits the initial stock, the
least capacity is \(\max\{R_*,C_*\}\), where \(R_*\) is
the minimum initial reserve in Proposition~\ref{prop:minimum-secret-reserve}.
\end{proposition}

The largest cumulative deficit measured from an internal boundary determines the common storage requirement.
\textit{Proof in Appendix~\ref{app:minimum-secret-storage}.}

\paragraph{\textbf{Delivery timing and storage.}}
Return to the two hourly cohorts with \(1{,}868{,}400\)
usable bits per hour and 64 bits per delivery. Suppose the defender can supply every scheduled receiver with its secret material at each hour boundary. Although the three schedules have the same total demand and link output, they require different amounts of storage.

With separate hourly deliveries, the first cohort requires
\(1{,}901{,}440\) bits and the second requires
\(1{,}829{,}312\) bits.
An initial reserve of \(33{,}040\) bits meets the first
shortfall exactly. The second hour supplies enough for the
second cohort, so the defender can finish the first hour
with zero unused bits.

If both cohorts must receive their commands at the end of
the second hour, zero initial reserve suffices. The defender
must carry at least
\[
 3{,}730{,}752-1{,}868{,}400=1{,}862{,}352
\]
bits across the first hour boundary. Keeping exactly this
amount and discarding the other \(6{,}048\) bits meets
the second-hour demand.

If the common deadline permits early delivery, the defender can use some of the first hour's supply immediately. The storage saving depends on how many receivers can accept their commands early.

\begin{proposition}[Feasibility of early delivery with limited storage]
\label{prop:early-delivery-feasibility}
Consider \(N\) receivers with a common deadline at the end
of the second period. Each needs one separately authenticated
command requiring \(b\) secret bits, where \(b\) is a positive
integer. All receivers can accept delivery in the second
period, and \(M\) of them can also accept it in the first.
The defender fixes the public schedule before authentication
begins.

Let \(R\) be the initial reserve and let \(s^{\rm link}_1\) and \(s^{\rm link}_2\)
be the usable secret bits supplied in the first and second periods. The defender can retain at most \(C\) bits between
periods. This limit includes any secret material the defender has already placed with receivers. All these bit counts are nonnegative integers. The preceding
independence and provisioning assumptions continue to hold.

A schedule with exactly \(x\) first-period deliveries exists
if and only if \(R+s^{\rm link}_1+s^{\rm link}_2\ge bN\) and the integer \(x\) satisfies
\[
 \underbrace{\max\{0,N-\lfloor(s^{\rm link}_2+C)/b\rfloor\}}_{L(C)}
 \le x\le
 \underbrace{\min\{M,\lfloor(R+s^{\rm link}_1)/b\rfloor\}}_{x_{\max}}.
\]
An empty interval means that no schedule is feasible.

For any feasible early-delivery count \(x\), the minimum
number of bits retained between periods is
\[
K(x)=\max\{0,b(N-x)-s^{\rm link}_2\}.
\]

With \(R=C=0\), the interval reduces to
\[
 \max\{0,N-\lfloor s^{\rm link}_2/b\rfloor\}
 \le x\le\min\{M,\lfloor s^{\rm link}_1/b\rfloor\}.
\]
The total supply condition is then redundant.
\end{proposition}

Early delivery consumes first-period supply directly and reduces the secret material needed in the second period.
\textit{Proof in Appendix~\ref{app:early-delivery-feasibility}.}

\begin{proposition}[Minimum storage for flexible delivery]
\label{prop:flexible-delivery-minimum-storage}
Under the assumptions of
Proposition~\ref{prop:early-delivery-feasibility},
let \(x_{\max}\) denote its upper endpoint.

When \(R+s^{\rm link}_1+s^{\rm link}_2\ge bN\), the minimum storage capacity is
\[
 C_{\min}=K(x_{\max})
 =\max\{0,b(N-x_{\max})-s^{\rm link}_2\}.
\]
\end{proposition}

Serving as many eligible receivers as possible early minimizes the remaining demand for stored bits.
\textit{Proof in Appendix~\ref{app:flexible-delivery-minimum-storage}.}

\begin{proposition}[Minimum initial reserve for flexible delivery]
\label{prop:flexible-delivery-minimum-reserve}
Under the assumptions of
Proposition~\ref{prop:early-delivery-feasibility},
let \(L(C)\) denote its lower endpoint.

Fix \(C\). The second period forces at least
\(L(C)\) early deliveries. If \(L(C)>M\), no initial
reserve can overcome the shortage of eligible receivers.
Otherwise the minimum initial reserve is
\[
 R_{\min}(C)=\max\{0,bN-s^{\rm link}_1-s^{\rm link}_2,bL(C)-s^{\rm link}_1\}.
\]
\end{proposition}

The reserve must cover both the total supply shortage and the supply needed for mandatory early deliveries.
\textit{Proof in Appendix~\ref{app:flexible-delivery-minimum-reserve}.}

If the first period has too few secret bits, a larger initial reserve can let more receivers receive their commands early.
Each time \(R+s^{\rm link}_1\) reaches another multiple of \(b\),
the upper endpoint rises by one until all \(M\) eligible
receivers can receive their commands early.
Increasing the reserve leaves both the number of eligible
receivers \(M\) and the storage capacity \(C\) unchanged.

\textbf{The two-hour allocation.}
Here \(N=58{,}293\), \(M=29{,}710\), \(b=64\), and \(s^{\rm link}_1=s^{\rm link}_2=1{,}868{,}400\). Start with \(R=C=0\).
Each hour supplies enough bits for
\(\lfloor1{,}868{,}400/64\rfloor=29{,}193\) deliveries.
The interval becomes
\[
 29{,}100\le x\le29{,}193.
\]
Thus 94 distinct first-hour delivery counts permit zero
initial reserve and zero storage between hours. At least
\(29{,}100\) receivers must be available for early delivery.
If none is available, the minimum storage formula gives
\(1{,}862{,}352\) bits, as in the fixed schedule above.

At the upper endpoint, delivering commands to \(29{,}193\)
receivers consumes \(1{,}868{,}352\) bits in the first hour.
The defender discards the remaining 48 bits. The other
\(29{,}100\) receivers require \(1{,}862{,}400\) bits in
the second hour, leaving \(6{,}000\) bits unused. At the lower endpoint these balances exchange places.
With zero initial reserve and zero storage, every feasible
allocation leaves \(6{,}048\) bits unused over the two hours.

An additional 16 bits of initial reserve would complete
one more first-hour block because the first hour otherwise
leaves 48 bits after \(29{,}193\) deliveries. With
\(M=29{,}710\) and \(C=0\), raising \(R\) from zero to
16 therefore raises the maximum number of early deliveries
from \(29{,}193\) to \(29{,}194\). The second hour's supply and the storage capacity have not changed. The minimum therefore remains \(29{,}100\).

\textbf{The first 16 bits of storage.}
Return to zero initial reserve and suppose only
\(29{,}099\) receivers are available early. Even if the
defender serves all of them, the second hour must serve
\(29{,}194\) receivers. Its supply falls short by
\[
 64(29{,}194)-1{,}868{,}400=16\ \mathrm{bits}.
\]
Serving all \(29{,}099\) eligible receivers in the first
hour leaves \(6{,}064\) bits. The defender retains 16 and
discards \(6{,}048\). In the second hour, assigning
\(29{,}193\) complete blocks leaves 48 newly supplied bits.
Combining these with the 16 retained bits completes the
last 64-bit block. Thus 16 bits of storage are necessary
and sufficient.

More generally, with zero initial reserve, the minimum
number of bits carried forward after \(x\) early deliveries is
\[
 K(x)=\max\{0,1{,}862{,}352-64x\}.
\]
A capacity of 0 through 15 bits requires at least
\(29{,}100\) early deliveries. A capacity of 16 bits lowers
that requirement to \(29{,}099\), and 80 bits lowers it
to \(29{,}098\). Each further 64 bits of capacity permits one more postponement until every receiver can wait for the second hour.

\section{Limitations}

For the one-attempt bound, the population must pass every layer in a single attempt to cause a breach. At each layer, the probability of passage conditional on the history and all earlier passages in that attempt must satisfy the stated upper limit.

The Poisson rotation results assume exponential crossing times for successive stages and a rotation clock independent of those times. The optimal policy in Theorem~11 requires the defender to observe entry to the final stage and, if a reset remains available, reset immediately before any time elapses in that stage. To derive the distribution for varying retained prefixes, we assume the prefix vector is independent of the advance clocks.
The pathwise comparison for paused clocks allows dependence between
the prefixes and the clocks. Both arguments allow another immediate
reset when the preceding reset leaves the stage unchanged. The activity-based schedules in Section~7.2 assume complete resets that
restart the stage clocks independently at the same rates in the time
variable used. A known population path lets the defender set the calendar schedule in advance. If the defender knows the final activity total, equal activity between resets minimizes the probability of breach by the deadline on every admissible path with that total. If the defender knows only an upper bound, thresholds based on that bound give a uniform guarantee. If the bound is the supremum of the admissible totals, the threshold schedule also minimizes the worst-case risk among policies that observe population history and may randomize independently of the stage clocks. Theorem~1
assumes that each reset erases all completed stages. Theorem~2 allows partial retention through a rule that depends only on
the current stage.

\begin{proposition}[Reset effectiveness that changes with time]
\label{prop:timing-dependent-reset}
Consider two sequential exponential stages with positive crossing
rates and one reset. A reset preserves the stage before time
\(T>0\) and returns the process to stage zero at or after \(T\).
The policy that resets at the first time when the process occupies
stage one and time \(T\) has arrived minimizes breach probability
at every deadline. Compared with resetting immediately on first
entry to stage one, it strictly reduces breach probability at every
deadline \(d>T\).

When both stages have rate \(a\), the reduction is
\(a^2 e^{-ad}T(d-T)\) for \(d>T\) and zero for \(d\le T\).
For a fixed \(d>0\), the largest reduction over choices of \(T\)
occurs at \(T=d/2\) and equals \((ad)^2e^{-ad}/4\).
\end{proposition}

Waiting until a reset can erase progress avoids spending the
available reset on an ineffective intervention.
\textit{Proof in Appendix~\ref{app:timing-dependent-reset}.}

Theorem~3 assumes that the population evolves independently of the clocks. Population size scales both the crossing and rotation rates. Theorem~4
concerns descendants at a single stage. Outcomes are independent, the offspring distribution stays the same across generations, and no carriers arrive from other stages.

Theorem~5 assumes that the holder can copy all of the state used to
respond, and that the verifier has no record of earlier exchanges.
The execution limit in Theorems~6 and~6a requires complete mediation
and one-use acceptance. The quorum result also requires unforgeable
attribution and a fault budget over the lifetime of each slot.
Suppose some counters withhold approval. To guarantee availability, the remaining counters must be available and agree on an eligible execution. Theorem~7 uses
fixed reproduction and loss rates. For its gate result, every birth must pass through the gate. A shutdown control that works at admission may still fail later.
Both bounds in Theorem~8 use the same energy budget.
For the bound on every realization, each completion beyond
the allowance incurs a separate minimum charge within the
window. For the expected bound, the expected total charge need only cover the minimum charge multiplied by the expected number of completions beyond the allowance in that window.

Theorem~9 uses a fixed public command schedule over a finite horizon. Each genuine tag enters the public transcript, and the receiver accepts it with certainty. If, at each event, the lower bound on genuine-tag acceptance exceeds the upper bound on replacement-tag acceptance, the extension in Section~4 allows the receiver to reject some genuine tags. The replacement experiment draws from the
genuine tag distribution conditional on the coalition's state and
public history. The draw is independent of the target's private state
given that information. The budget counts the entropy of joint private
material for verification and provisioning conditional on the initial
public information. Theorem~10 uses a finite key space, a fixed guess
budget, and the full information available to the population. For the silent-rejection result, the initial information and random coins must be independent of the key. All wrong guesses produce the same observation. Before success, the population receives no other feedback that depends on the key. For the lethal-failure bound, a failed submission must destroy the submitting copy before it can try again. 

The parallel-search bound in Section~5 assumes verifiable
success within the trial budget and a success floor that still holds after preceding failures. Its elapsed-time guarantee assumes that all trials and their verification fit within the stated batch duration. The blind evaluation bound assumes a
uniform target and success-or-failure feedback.

Section~7.2 uses observed Code Red counts in its hypothetical scenarios and the
Slammer count as a second benchmark for approval demand. The gate starts with no outstanding approvals, issues at most eight approvals per second, and consumes a distinct approval for each covered execution. The leakage example assumes a uniform 64-bit key and
29,710 total guesses. The one-hour rotation comparisons use a constant population of 29,710 carriers. The per-cycle comparison also tests twice that population, held fixed. Both comparisons use four sequential layers with the same per-carrier crossing rate. The two-hour scheduling example compares two population paths that coincide during the first hour. The population path is fixed before the defender draws independent random bits. On each path, we measure how much the breach probability exceeds the minimum attainable with advance knowledge of that path. The finite-bit calculation limits the number of random bits but allows the defender to reset at any time. The secret-supply examples assume separate authentication for
each delivery and a sustained link rate. If the defender can deliver commands at their deadlines, the sufficiency calculation uses those deadlines. Otherwise, the supply test must use the actual scheduled delivery times. The first-shortfall calculation and the baseline comparisons for one and two hours of arrivals assume no initial secret stock. The reserve calculation determines how many independent
uniform bits must be available initially to meet every
delivery deadline. The finite-horizon calculation uses the same assumptions
about storage and protected provisioning as the calculation
for successive deadlines. It finds the minimum initial
reserve needed to meet every deadline through generation 16. Each assigned
secret block remains uniform given the public transcript up to its use. The baseline one- and two-hour arrival examples make
0.01\% of distilled bits available through protected provisioning.
The two-hour reserve comparison uses a usable fraction of
$0.0173\%$ and varies the delivery deadlines while holding
total demand and link supply fixed. The numerical comparison of minimum usable fractions
starts with zero reserve and rounds cumulative usable supply
down to whole bits. The example with discrete settings assumes
increments of $0.0001$ percentage point. The general formulas allow a positive initial reserve.
If storage is sufficient and demand minus new supply never decreases from one period to the next, the defender needs to check only the final deficit. The finite-storage comparison limits how much secret material the defender can carry from one hour to the next. The limit includes material held by receivers.
The defender can use each hour's supply directly and has
enough working memory to allocate it. Unused bits from the
first hour can combine with new bits from the second to
form a complete block.

For the two-period allocation formula, every delivery requires the same number of bits. The initial reserve can be any nonnegative amount. All receivers can accept commands at the end of
the second hour. The entire first cohort can also accept
them an hour earlier in the baseline example. In the
limited-eligibility example, only \(29{,}099\) receivers
can do so. The defender knows which receivers are eligible
and fixes individual delivery times in advance.

To measure the effect of adding 16 initial bits, we compare two reserves. All other flexible delivery examples begin with no reserve.
At the same usable link rate, separate hourly deadlines
require an initial reserve of \(33{,}040\) bits. The multigeneration example
assumes secure provisioning of all distilled bits and a
doubling of receivers every hour.

\section{Conclusion}

\enlargethispage{\baselineskip}

For a self-copying population, the central difficulty is that one discovery can benefit every descendant. A guarantee that depends on the difficulty of forging a signature can disappear as soon as the population inherits a successful method. The guarantees that survive depend on what the defender can enforce at every execution, what information the population can acquire, and how much inherited progress a reset erases.

If every program execution requires a separate, single-use approval from a gate, the gate can limit executions even if programs have unlimited computing power.

\par\begin{samepage}
Timing can decide whether those guarantees hold. A defender can finish with secret bits to spare and still miss an earlier deadline. A population that retains each crossing can work through successive defenses one at a time, while a complete reset can make the mean delay grow exponentially with the number of layers. With fixed crossing rates per carrier, the rotation rate needed to hold risk constant per cycle grows in proportion to population size. Protecting a fixed deadline costs more. Under complete Poisson resets with two or more successive exponential crossings, the required rate grows faster than population size.
\par\end{samepage}

What the defender can observe also matters. In the two-path example, the best time to reset on one path passes before the defender can tell the paths apart. On each path, we measure the extra breach risk relative to a defender who knows the path in advance. With two independent fair bits, the defender can reduce the larger of the two expected increases in risk below what any deterministic schedule can achieve.

The decisive open question is whether defenders can sustain these guarantees as a population grows and changes. Answering it requires measuring how many executions escape the gate, how much secret information reaches receivers before each deadline, and how much progress descendants retain after defenses change.

\appendix

\section{Proofs and derivations for Section 2}
\label{app:section2}

\subsection{Layers that must be passed in one attempt}
\label{app:single-attempt-bound}

\begin{proof}
Suppose a breach requires passing all \(k\) layers in a single attempt.
Consider any history in which no breach has occurred. Suppose the probability of passing layer \(i\), given that the population has passed the preceding layers in this attempt, is at most \(\varepsilon_i\). The chain rule bounds the
chance of a breach in that attempt by \(p=\prod_{i=1}^k\varepsilon_i\).
If \(T\) counts attempts through the first breach, conditioning on the
history after each failure gives \(\Pr(T>n)\ge(1-p)^n\). Summing these
tail probabilities yields \(\mathbb E[T]\ge 1/p\) for \(p>0\).
For \(p=0\), a breach has probability zero. Set \(T=\infty\) if breach never occurs. With attempts continuing until breach, independent attempts with success probability \(p\) attain the bound for \(p>0\).
The bound concerns the number of attempts. To bound elapsed time, we must also specify when the population makes each attempt.
\end{proof}

\subsection{Mean time to breach}
\label{app:sec2-proof1}

\begin{proof}
Write \(S=\sum_i X_i\) for the completion time without rotation and \(R\) for the next rotation time. A cycle succeeds with probability
\[
p=\Pr(S<R)=\mathbb{E}[e^{-rS}]
  =\prod_{i=1}^{k}\frac{\lambda_i}{\lambda_i+r},
\]
where the product uses independence and the Laplace transform of an exponential waiting time. Conditional on \(S\), the expected cycle duration is \(\mathbb{E}[\min(S,R)\mid S]=(1-e^{-rS})/r\). The cycle therefore has mean duration \((1-p)/r\). The process starts each cycle independently. Cycle \(j\) contributes its mean duration multiplied by the probability \((1-p)^{j-1}\) that the preceding cycles all fail. Summing these contributions divides the cycle mean by \(p\) and gives the formula. Without resets the means add, and the positive-rate formula has the same limit as \(r\) tends to zero. Under the displayed condition on \(r\), every factor in the product is at least two.
\end{proof}

\subsection{Mean time with retained progress}
\label{app:sec2-proof2}

\begin{proof}
Fix \(L>0\). From any unfinished state, an interval of length \(L\)
without rotation and with every remaining crossing taking at most \(L/k\)
suffices for completion. Its probability is bounded below by
\(q=e^{-rL}\prod_{i=1}^{k}(1-e^{-\lambda_i L/k})>0\), uniformly over
the starting state. The probability of remaining unfinished after \(n\) such intervals
is at most \((1-q)^n\), which gives a finite mean and eventual completion
with probability one.

Conditioning on the first advance or rotation gives
\[
1=\lambda_{j+1}(M_j-M_{j+1})+
r\sum_{h=0}^{j}K_j(h)(M_j-M_h).
\]
Substituting \(M_h-M_j=\sum_{\ell=h}^{j-1}d_\ell\) yields the recurrence.
It determines each positive \(d_j\) from earlier increments. To compare the two rules, suppose the increments through \(j-1\) are at least as large under the rule that retains fewer layers as under the other rule.
The inner sum increases with each earlier increment and decreases as
\(h\) increases. Taking expectations under the two retention rules
therefore preserves the ordering at \(j\). The increments at \(j=0\)
are equal, so induction and summation give the mean comparison.
\end{proof}

\subsection{Equality of retained-progress means}
\label{app:retention-mean-equality}

\begin{proof} Write the coefficient of \(d_i\) in the rotation term of the recurrence
as \(r\Pr(h\le i\mid j)\) for \(i<j\). A difference between the ordered
retention laws at stage \(j\) strictly increases at least one of these
coefficients under the rule that retains fewer layers. Since each
\(d_i\) is positive and none decreases under that rule, \(d_j\) strictly
increases, as does the sum from stage zero.
Conversely, identical retention laws give identical increments by the recurrence in Theorem~2. When the rotation rate is zero, the retention terms vanish, so the means agree regardless of the retention laws.
\end{proof}

\subsection{Mean time with a fixed retained prefix}
\label{app:fixed-prefix-mean}

\begin{proof}
For a fixed retained prefix of \(m\) layers, a rotation returns
\(j\) to \(\min(j,m)\). Before \(m\), the increments are
\(d_j=1/\lambda_{j+1}\). For \(j\ge m\), put
\(U_j=\sum_{\ell=m}^{j-1}d_\ell\). The recurrence gives
\(1+rU_{j+1}=(1+r/\lambda_{j+1})(1+rU_j)\), with \(U_m=0\).
Thus for \(r>0\) the mean from state zero is
the expression in Proposition~\ref{prop:fixed-prefix-mean}.
When \(r=0\), the recurrence gives \(d_j=1/\lambda_{j+1}\) at every unfinished stage, independently of the retained prefix. Summing gives the no-rotation mean in Theorem~1.
\end{proof}

\subsection{Deadline ordering under partial retention}
\label{app:retention-deadline-order}

\begin{proof}
Compare the two rules in Theorem~2. Consider the rule that retains stochastically fewer layers. Suppose its process starts at the same stage as the other process or at an earlier stage. At every
deadline, its probability of completion is at most that
of the other rule.

This ordering follows from the skip-free hitting-time comparison discussed by De Santis and Spizzichino\cite{desantis2016skipfree} (Theorem~2 in the preprint consulted). Use the same Poisson clock for both processes, with a rate at least as high as the rotation rate plus the largest crossing rate. Whenever the chains occupy the same stage, they have the same probabilities of an advance, a rotation, and an idle step at the next tick. The rule that retains fewer layers therefore gives a stochastically lower next stage. The skip-free comparison implies that completion takes stochastically more steps under that rule. Because the same independent clock converts steps to elapsed time, the comparison also holds in calendar time.

With the crossing rates, the retention law, and the starting stage fixed, faster rotation cannot increase the probability of breach by the deadline. Use a shared clock
whose rate is at least the larger rotation rate plus the largest crossing
rate. At each unfinished stage, faster rotation replaces some idle steps with rotations. Because each rotation leaves the stage unchanged or lowers it, the faster chain's next stage is stochastically lower. Since neither chain can advance more than one stage per tick, the same skip-free comparison orders their completion times.

Massey's criterion for stochastic ordering of the states at a fixed
time\cite[Theorem~5.3]{massey1987stochastic} compares transition rates
across ordered starting states. That condition can fail here even for
identical retention rules: a rotation that leaves stage~1 unchanged but
returns stage~2 to zero gives the higher start a greater instantaneous
rate of leaving the set of positive stages. Ordering completion times
requires only the same-stage comparison stated above.

To compare retention laws directly, let \(D_j\) be the time to go from stage \(j\) to the
first visit to \(j+1\). Because advances cross one stage at a time,
the strong Markov property gives the time to reach \(j\) from
\(h\le j\) as a sum of independent passage times with laws
\(D_h,\ldots,D_{j-1}\). At stage \(j\), each attempt waits for an
advance or rotation. Under both rules, the waiting time and the type of event are independent and have the same respective distributions. We can therefore use the same waits and event types until the first advance. At each rotation, use a fresh shared uniform draw and the two inverse distribution functions at stage \(j\) to order the retained stages. Write \(h_L\le h_H\) for the retained stages under the two rules.
Conditional on these stages, pair the passage times for each stage
from \(h_H\) through \(j-1\). For each pair, the induction hypothesis lets us use the same quantile draw for both passage times so that the rule retaining fewer layers takes at least as long. That rule also traverses stages \(h_L\)
through \(h_H-1\). Use independent draws for different stages and
rotation excursions. Thus each rotation
adds at least as much time under that rule. This proves the order
for \(D_j\), starting with equality at \(j=0\), where every rotation
returns to zero. Summing the independent passage times to completion
gives the stated order, including when the slower process starts
at an earlier stage.

Starting at stage zero with \(r>0\), suppose the retention laws differ at some nonterminal stage. The rule that retains fewer layers then gives a strictly lower probability of completion at every positive deadline. Choose a stage \(j\) with different rows. In
the coupling above, a rotation at that stage has positive probability
of producing a fixed pair \(h_L<h_H\). For any \(u>0\), require the
first attempt at \(j\) to make this rotation within \(u/3\), the
higher-retention process to return to \(j\) within \(u/3\) using only
advances, and the next shared attempt to advance within \(u/3\).
Also require the first extra passage from \(h_L\) to have its initial
holding time exceed \(u\). These events have positive joint
probability under the coupling. The higher-retention process then
reaches \(j+1\) before \(u\), while the lower-retention process has
yet to reach it at \(u\).

The completion time from zero is a sum of independent successive
passage times. Replace just the passage from \(j\) to \(j+1\) in the
higher-retention sum by its lower-retention counterpart. Because the other passages can finish without rotation in arbitrarily short time, their sum falls below the deadline with positive probability. On that event, the strict comparison for the remaining passage lowers the probability of completion.
Replacing the remaining passages preserves the strict inequality
by the weak order already proved. Identical rows, or \(r=0\), give
identical completion-time laws.

For a common starting stage \(s\), the comparison is strict at every
positive deadline exactly when \(r>0\) and a stage with different
retention laws is reachable before completion. To test reachability, allow advances between nonterminal stages. At stages where the two laws agree, also allow every rotation that has positive probability under their common law.
A differing stage is reachable if a finite sequence of these permitted transitions leads from the common starting stage to it before completion.

The processes have the same law until the first visit to such a stage
or until completion. If no such stage is reachable, their completion
times have the same law. If such a stage is reachable, take a finite path to the first stage where the laws differ. The process has a positive probability of following that path before any positive deadline. Every transition on the path has positive probability, and all the holding times can be arbitrarily short. If the laws already differ at \(s\), the visit
occurs at time zero. Conditional on reaching the first differing
stage \(j\) before the deadline, apply the strict comparison of
passage from \(j\) to \(j+1\) at the remaining time. The later passages
are independent of that passage and have positive probability of
fitting within any positive time. The same replacement argument
therefore gives a strict completion comparison conditional on this
visit. Averaging over the shared history gives strictness at every
positive deadline.

Ferreira and Pacheco\cite[Theorem~3(i)]{ferreiraPacheco2005level}
give the common-start comparison directly. In their model, births
advance one stage, ordinary deaths have rate zero, and catastrophes
are rotations with the stated retention laws. Their rate condition
holds with \(\alpha=1\), and their ordering of catastrophe
destinations is the stagewise ordering of retained stages used here.
If the chains start at different stages, the lower chain must first reach the higher starting stage. The strong Markov property then gives the common-start comparison after this additional passage.

The common-start comparison also follows from Ferreira and Pacheco's later
Theorem~5.1(ii)\cite{ferreirapacheco2005semimarkov}, with all
$\alpha_i=1$. For either rule, write $q_{j\ell}$ for the generator entry in row $j$
and column $\ell$, and let $m$ be a stage threshold. At a common
unfinished stage $j$, the tail sum $\sum_{\ell\ge m}q_{j\ell}$ equals
the advance rate $\lambda_{j+1}$
when $m=j+1$, and is zero when $m>j+1$. For $m\le j$, the zero row
sum makes it minus the reset rate times the probability of retaining
fewer than $m$ layers. That probability is at least as large under
the rule that retains stochastically fewer layers, so its generator
tail sums are no greater at any threshold.
\end{proof}

\subsection{Population-scaled rotation}
\label{app:sec2-proof3}

\begin{proof}
Run the constant-rate process at time \(A(t)\). A clock of rate \(a\)
in this process survives a calendar interval \([u,v]\) with probability
\(\exp(-a[A(v)-A(u)])\), which gives the specified calendar rates and
the first claim. Continue the rotation schedule after a breach. Give each cycle fresh crossing clocks. For a cycle that starts by
\(A(t)\), condition on its start time. The probability of completing all layers before the next rotation is \(p_\rho\), by the cycle calculation
in Theorem 1. A breach by \(A(t)\) requires at least one such successful
cycle. The expected number of starts by \(A(t)\) is \(1+\rho A(t)\),
counting the initial cycle. Bounding the probability by the expected
number of successful cycles gives the inequality.
\end{proof}

\subsection{Deadline-sensitive rotation bound}
\label{app:deadline-sensitive-rotation}

\begin{proof} A cycle starting at activity time $u\leq a$ contributes to
the count if its completion time is at most $a-u$ and precedes its
next rotation. Given the start time, the fresh stage times and the next rotation interval remain independent. Each retains its original distribution. The probability that the cycle contributes is therefore $G(a-u)$. The initial cycle contributes
$G(a)$ in expectation. The Poisson rotation times have expected
counting measure $\rho\,du$, so summing the conditional contributions
of the later cycles adds $\rho\int_0^a G(x)\,dx$. A breach by $a$
requires at least one contribution. Since $G(x)\leq p_\rho$, this
estimate is at most the bound in Theorem~3.
\end{proof}

\subsection{Rotation rate for a single cycle}
\label{app:per-cycle-rotation}

\begin{proof}
The solution is unique because \(p_\rho\) decreases continuously from
one to zero.
With equal rates, \(p_\rho=(a/(a+\rho))^k\). Solving \(p_\rho=\varepsilon\) gives the stated calendar-time threshold after multiplication by \(N\). The remaining scaling and population-path conclusions follow from Theorem~3.
\end{proof}

\subsection{Faster complete rotation cannot increase deadline risk}
\label{app:rotation-monotonicity}

\begin{proof}
Run the two processes using the same independent Poisson clock for each stage. When a stage clock rings, advance each process at that stage by one layer. Give both processes a reset clock that runs at the lower rotation rate. Give the faster process an additional independent reset clock whose rate equals the difference between the two rotation rates. Resets send each unfinished process they affect to the initial stage, and the completed stage is absorbing. Both processes start at the same stage. The process with faster rotation cannot move ahead. When the processes occupy the same stage, they advance together. When they occupy different stages, one advance can at most close the gap. A shared reset preserves this order, as does an extra reset of the process with faster rotation. Thus the faster-rotation process cannot complete first. For Theorem~3 the clocks are in activity time, and the same calendar deadline maps to \(A(t)\) for both processes.
\end{proof}

\subsection{Rotation rate for a fixed deadline}
\label{app:sec2-proof4}

\begin{proof}
Fix \(c>0\) and set \(r_N=cN^{k/(k-1)}\).
Continue the reset clock after a breach and start an independent
set of crossing times at each reset. Call a cycle successful
if all layers are crossed before its next reset. The cycles,
including their durations and success indicators, are
independent and identically distributed. By Theorem~1 the
success probability of one cycle is
\[
 p_N=\prod_{i=1}^k\frac{Na_i}{Na_i+r_N}.
\]
Since \(r_N/N\to\infty\),
\[
 p_N\to0,\qquad
 r_NHp_N\longrightarrow
 \lambda=\frac{H\prod_{i=1}^k a_i}{c^{k-1}}.
\]

Let \(J_N\) count the resets by \(H\). It has mean and
variance \(r_NH\). Fix \(0<\eta<1\) and write
\[
 m_-=\lfloor(1-\eta)r_NH\rfloor,\qquad
 m_+=\lceil(1+\eta)r_NH\rceil.
\]
The probability \(d_N\) that \(J_N\) lies outside
\([m_-,m_+]\) tends to zero by Chebyshev's inequality.
On the complementary event, at least \(m_-\) cycles have
finished and at most \(m_++1\) have begun. A success in
the first \(m_-\) cycles therefore implies a breach by \(H\).
Conversely, a breach by \(H\) requires a success among the
first \(m_++1\) cycles. Writing \(P_N\) for the deadline
breach probability gives
\[
 1-(1-p_N)^{m_-}-d_N
 \ \leq\ P_N\ \leq\
 1-(1-p_N)^{m_++1}+d_N.
\]
These bounds allow the duration and the success indicator
of the same cycle to depend on each other. Letting \(N\)
increase and then letting \(\eta\) decrease to zero yields
\[
 P_N\longrightarrow
 1-\exp\left(-\frac{H\prod_{i=1}^k a_i}{c^{k-1}}\right).
\]
The limit decreases continuously from one to zero as \(c\)
increases from zero to infinity. Let \(c_*\) be its unique
solution at level \(\varepsilon\). For any
\(0<c_-<c_*<c_+\), the rates
\(c_-N^{k/(k-1)}\) and \(c_+N^{k/(k-1)}\) eventually
give risks above and below the ceiling, respectively.
The deadline comparison in Proposition~\ref{prop:rotation-monotonicity} places \(r_N^*\)
between these rates. Taking \(c_-\) and \(c_+\) arbitrarily
close to \(c_*\) proves the formula.
\end{proof}

\subsection{Persistence under lethal failure}
\label{app:sec2-proof5}

\begin{proof}
The same-stage offspring count \(X\) is zero after success or lethal
failure and has law \(Z_j\) after nonlethal failure, giving the stated
mean. For \(f(s)=\mathbb E[s^X]\), independence of offspring trees
gives extinction by generation \(t\) with probability \(f^{\circ t}(0)\)
from one founder. These iterates increase to the smallest fixed point
of \(f\) in \([0,1]\). Since \(f(1)=1\) and \(f'(1-)=\mu_j\), convexity
gives \(f(s)\ge 1+\mu_j(s-1)>s\) for \(s<1\) if \(\mu_j<1\).
At \(\mu_j=1\) the tangent inequality is strict unless \(X=1\) almost
surely, in which case persistence is certain. When \(\mu_j>1\),
\(f(s)<s\) just below one, so continuity and \(f(0)\ge0\) give a fixed
point below one. The expected generation sizes are \(n\mu_j^t\).
Their sum in the subcritical case is \(n/(1-\mu_j)\).
\end{proof}

\subsection{Detection threshold for same-stage reproduction}
\label{app:branching-detection-threshold}

\begin{proof}
By Theorem~4, same-stage reproduction is subcritical when
\((1-p_j)(1-d_j)R_j<1\).
When \((1-p_j)R_j>1\), dividing by this positive quantity
and rearranging gives \(d_j>1-1/((1-p_j)R_j)\). Carriers from earlier stages can replenish this stage. Before a local family dies out, successful carriers can also establish families at later stages. The threshold governs persistence of
the same-stage descendants of the founders.
\end{proof}

\subsection{Detection after earlier misses}
\label{app:conditional-detection}

\begin{proof}
Suppose an unsafe operation can proceed only after passing \(m\) tests.
At test \(i\), assume that for every history that reaches the test,
including the state presented and the earlier misses, the conditional
probability of detection is at least \(d_i\). The probability of
passing all tests is at most \(\prod_{i=1}^m(1-d_i)\).
Indeed, the probability of passing through test \(i\) is at most the
probability of reaching it multiplied by \(1-d_i\). Iterating gives
the bound, with equality for independent detection draws of
probabilities \(d_i\).

Measuring detection rates separately can make repeated tests appear more effective than they are. Suppose every test would detect on the same random event
of probability \(d\). Before any test, each has marginal detection
probability \(d\). If the first test misses, that event cannot have occurred. The probability of passing all tests is therefore \(1-d\). If a fixed test rejects every reachable unsafe state, none of those states can pass. If the tests agree on every reachable state, every rotation schedule produces the same decisions. What matters is the probability of detection after all
earlier tests have missed the unsafe state.
\end{proof}

\subsection{Discovery and persistence under repeated tests}
\label{app:discovery-persistence}

\begin{proof}
If a fixed test rejects every reachable state, copying alone cannot discover a passing state. Suppose that before the first pass, the conditional
probability of a pass on the next attempt given the history is at least
\(q>0\). If \(\tau\) is the number of attempts until the first pass, then
\(\Pr(\tau>n)\le(1-q)^n\) and \(\mathbb E[\tau]\le 1/q\).
Conditioning on the history on \(\{\tau>n-1\}\) bounds the probability of
another failure by \(1-q\). Iteration gives the tail bound, and summing
that tail gives the mean bound. If the fixed test depends only on the
state it tests, exact copies of a passing state always pass. A
conditional detection probability of at least \(d\) at each subsequent
test, including after an all-pass history, instead limits the
probability of \(m\) further consecutive passes to \((1-d)^m\).
This follows by conditioning at each test.
\end{proof}

\section{Proofs and derivations for Section 3}
\label{app:section3}

\subsection{Copy invariance}
\label{app:sec3-proof1}

\begin{proof}
Fix the public context. Give the original holder and the copy local random inputs drawn from the same distribution. Draw the verifier's random inputs from the same distribution in both exchanges. Because the original holder and the copy begin with identical digital states and follow the same response procedure, they generate the same distribution of transcripts, including the verifier's acceptance decision. A previous presentation leaves no record for the verifier to use in a later presentation. The argument applies to every copy.
\end{proof}

\subsection{Acceptance counts for copied credentials}
\label{app:copy-acceptance-count}

\begin{proof}
If \(m\) copies each make one presentation under Theorem 5 and the original acceptance probability is \(p>0\), the expected number of acceptances is \(mp\) by linearity of expectation, even when the acceptance decisions are dependent. Any deterministic cap independent of the number of copies would also bound this expectation. As the number of copies grows, the expected count grows without bound. The verifier therefore cannot enforce such a limit through the credential alone.

Let \(S\) count acceptances and let \(0\le L_{\rm cap}<m\) be an integer cap. On \(S\le L_{\rm cap}\) the count is at most \(L_{\rm cap}\), and otherwise it is at most \(m\). Hence \(mp=\mathbb{E}[S]\le L_{\rm cap}+(m-L_{\rm cap})\Pr(S>L_{\rm cap})\), giving
the inequality in Proposition~\ref{prop:copy-acceptance-count}.
For fixed \(L_{\rm cap}\), the lower bound tends to \(p\) as \(m\) grows. The bound is sharp over joint laws with these marginals. If \(mp>L_{\rm cap}\), choose \(S\) in \(\{L_{\rm cap},m\}\) with mean \(mp\). If \(mp\le L_{\rm cap}\), choose \(S\) in \(\{\lfloor mp\rfloor,\lceil mp\rceil\}\) with that same mean. Conditional on \(S\), choose a uniform subset of \(S\) presentations to accept. Every presentation then has marginal acceptance probability \(p\), and the bound is attained.
\end{proof}

\subsection{Acceptance counts under conditional probability bounds}
\label{app:conditional-acceptance-count}

\begin{proof}
If each presentation has acceptance probability at least \(p\) conditional on every earlier acceptance history of positive probability, the count stochastically dominates \(\mathrm{Binomial}(m,p)\). For each presentation, draw a fresh uniform random number. Compare it with the conditional probability of acceptance to obtain the acceptance indicator. Compare that same draw with \(p\) to obtain a Bernoulli indicator bounded above by the corresponding acceptance indicator. The independent uniform draws make the Bernoulli indicators mutually independent. Summing gives the binomial lower bound on the probability of exceeding \(L_{\rm cap}\), with equality for independent acceptances of probability \(p\).
\end{proof}

\subsection{Execution limit}
\label{app:sec3-proof2}

\begin{proof}
Match each execution to the approval it consumes.
Distinct executions consume distinct approvals, so the map is
injective. If at most \(B\) approvals are outstanding at the
start and \(J(t)\) approvals are issued over the next \(t\)
units of time, the number of executions is at most \(B+J(t)\).
Under the issuance-rate bound of
Proposition~\ref{prop:approval-stock-depletion},
\(J(t)\le\Theta t\).
\end{proof}

\subsection{Quorum enforcement of an execution limit}
\label{app:sec3-proof3}

\begin{proof}
Two distinct certified identities in one slot would have signer sets $S$ and
$T$ with $|S\cap T|\ge 2q-n$. Every common signer approved both identities.
If $2q>n+f$, the intersection exceeds the lifetime fault budget. Conversely,
if $2q\le n+f$, choose two $q$-element sets with intersection of size
$\max(0,2q-n)$. The fault budget allows every counter in the intersection to approve both identities. Each remaining signer approves only the identity assigned to its own set. When two identities are eligible for the slot, both certificates then satisfy the rule. With one-use acceptance and complete
mediation, each slot accounts for at most one execution.

When $f$ counters withhold, at most $n-f$ approvals are available. If all of
those counters agree and approve, that many approvals can be collected. Thus
the feasible integer range is
$\lfloor(n+f)/2\rfloor+1\le q\le n-f$, which is nonempty exactly when $n>3f$.
\end{proof}

\subsection{Execution capacity and initial approval stock}
\label{app:approval-stock-depletion}

\begin{proof}
A verifier checks credentials, while a gate counts and limits executions. If every execution passes through the gate and consumes a distinct approval, the execution bound applies. Suppose at most \(B\) approvals are outstanding when
the window opens and the authority issues at most \(\Theta\)
approvals per unit time. During a window of length \(t\),
at most \(B+\Theta t\) executions can occur. The term \(B\) matters when approvals can be stored before they are used. If each new copy requires its own execution through the gate, compare
this supply with demand for new copies. To meet demand at an average rate
\(b\) throughout a window of length \(t>0\), the gate needs
\(bt\le B+\Theta t\). If \(b>\Theta\), the initial stock can cover the
shortfall for at most \(B/(b-\Theta)\) units of time.
\end{proof}

\subsection{Persistence of shutdown controls}
\label{app:sec3-proof4}

\begin{proof}
Write \(x_t=D_t/F_t\), \(q=b/\alpha\), and \(v=ua/\alpha\).
Then \(x_{t+1}=qx_t+v\). For \(q>1\),
\[
x_t=q^t\left(x_0+\frac{v}{q-1}\right)-\frac{v}{q-1}.
\]
The coefficient of \(q^t\) is positive when \(u>0\) or \(D_0>0\),
so the working fraction \(1/(1+x_t)\) has the stated asymptotic
form. For \(q=1\), \(x_t=x_0+tv\). For \(q<1\), \(x_t\) tends to
\(v/(1-q)\).

With the gate, the ratio satisfies
\(x_{t+1}=(b_g/\alpha_g)x_t+\beta_g/\alpha_g\). Setting \(x_t=0\)
gives the invariance criterion. When \(\beta_g=0\), the ratio
is \((b_g/\alpha_g)^t x_0\), giving the attraction criterion.
\end{proof}

\subsection{Replication under an energy budget}
\label{app:sec3-proof5}

\begin{proof}
Under the first premise, summing the separate charges gives
\(e_*(C(t)-L_{\rm energy})_+\le Q(t)\). The energy budget and the integer value of
\(C(t)\) give the first bound. Under the second premise, use
\(C(t)\le L_{\rm energy}+(C(t)-L_{\rm energy})_+\) and the same energy budget. Dividing each
bound by \(t\) and taking the limit superior gives the rate bound.
\end{proof}

\subsection{Minimum energy charge at a serial release gate}
\label{app:serial-release-energy}

\begin{proof}
One way to enforce the per-copy charge is to count each copy when a
gate releases it. The gate handles one load interval at a time and releases at most one copy at the end of each interval. In each interval the gate draws power of at least $P_{\min}>0$
from the counted budget for at least $\tau>0$. The resulting charge
is at least $P_{\min}\tau$. Suppose an interval begins within the counting window and ends with a release before the window closes. Its entire energy charge falls within the window. At most one release in the window can come from an interval that began before the window opened. Thus every release except a possible carry-in release incurs its full charge within a distinct interval inside the counting window, and Theorem~8 applies
with $L_{\rm energy}=1$ and $e_*=P_{\min}\tau$.
\end{proof}

\section{Proofs and derivations for Section 4}
\label{app:section4}

\subsection{Authentication budget}
\label{app:sec4-proof1}

\begin{proof}
Fix an event and abbreviate its transcript and tag by \(H\) and \(T\).
Order \(b=\min(N_e,c_e+1)\) distinct receivers and write \(W_j\) for the
private state of the \(j\)th receiver. For target \(j\), let \(C\) be
the tuple \((W_1,\ldots,W_{j-1})\). The genuine and replacement
experiments share the marginal law of \((H,C,W_j)\). The replacement
experiment draws \(T\) from its conditional law given \((H,C)\).
The relative entropy in bits between these laws on
\((H,C,W_j,T)\) is \(I(W_j;T\mid H,C)\), the conditional mutual
information. Given \((H,W_j,T)\), the acceptance decision has the same distribution in both experiments. Passing from the joint laws to the acceptance decision cannot increase relative entropy. Under the genuine law, the receiver always accepts. Under the replacement law, it accepts with probability \(q\le\delta_e\). The relative entropy of these two output
laws is \(\log_2(1/q)\). Thus each term is at least
\(\log_2(1/\delta_e)\).

To determine how much the binary bound can underestimate the relative entropy, append the acceptance decision to each joint law. Because both experiments use the same verification rule, this preserves relative entropy. Applying the chain rule to the decision first gives the binary term plus the relative entropy between the two joint laws conditional on acceptance. Thus, for \(q>0\), the binary bound is exact precisely when those accepted laws agree.

The chain rule sums these terms to \(I(W_1,\ldots,W_b;T\mid H)\),
which is at most \(I(V;T\mid H)\) because the receiver states are
functions of \(V,H\). Applying the chain rule to the transcript over
all events bounds the sum of these tag contributions by \(H(V\mid P)\).
Other public outputs contribute nonnegative terms.
\end{proof}

\subsection{Authentication with imperfect genuine acceptance}
\label{app:imperfect-genuine-acceptance}

\begin{proof}
For each receiver in the proof of Theorem~9, let \(p\) and \(q\) be the actual genuine
and replacement acceptance probabilities. Data processing through the
verification decision gives the lower bound \(d_2(p\Vert q)\) on the
same conditional mutual information. For \(p>q\), this divergence
increases with \(p\) and decreases with \(q\), with the endpoint
inequalities obtained by limits. Since \(p\ge a_e>\delta_e\ge q\),
each term is at least \(d_2(a_e\Vert\delta_e)\). The same two chain
rules give the sum in Proposition~\ref{prop:imperfect-genuine-acceptance}. At \(a_e=1\) the term is
\(\log_2(1/\delta_e)\).
\end{proof}

\subsection{Authentication demand across generations}
\label{app:generation-authentication-demand}

\begin{proof}
Apply Theorem~9 separately to the \(mM_s\) deliveries in
generation \(s\), each with receiver factor one. Summing
the resulting terms over \(s=0,\ldots,t\) gives the
geometric sum in the proposition. Since \(R>1\), this
sum eventually exceeds any polynomial in \(t\).
For shared broadcasts, apply the receiver factor in
Theorem~9 to each of the \(m\) events instead.
\end{proof}

\subsection{Distinct protected receiver states}
\label{app:distinct-receiver-state}

\begin{proof}
Suppose two receivers have identical verification states and the coalition may include one of them. Once that receiver reveals its state, the conditional mutual information for the other receiver is zero.
The stated guarantee with \(\delta<1\) therefore requires distinct
protected state for each such pair.
\end{proof}

\subsection{Attaining the authentication entropy bound}
\label{app:authentication-attainment}

\begin{proof}
Set \(b=\min(N_e,c_e+1)\), assign distinct public points \(x_i\) in \(\mathbb{F}_{q_e}\), and draw a polynomial \(p\) uniformly from the polynomials of degree below \(b\). Give receiver \(i\) the private value \(p(x_i)\). The sender uses the coefficient vector of \(p\) as the genuine tag. Each receiver evaluates the polynomial specified by the submitted vector and compares the result with its stored value. A coalition excluding the target knows at most \(b-1\) evaluations. The corresponding Vandermonde matrix has full row rank. The coalition's evaluations and the target evaluation are therefore linearly independent functions of the coefficients. The target value is uniform conditional on the coalition information, and an independent replacement draw matches it with probability \(1/q_e\). The joint secret entropy is \(b\log_2 q_e\).
The uniform coefficient vector determines every receiver value.
Conversely, any \(b\) receivers have evaluations at \(b\)
distinct points. Their square Vandermonde matrix is invertible,
so these evaluations determine the coefficient vector. Suppose the public history reveals nothing about the current polynomial. Fresh independent polynomials then attain equality in the sum over a fixed schedule.
\end{proof}

\subsection{Pooled leakage budget}
\label{app:sec4-proof2}

\begin{proof}
Write \(X=(U,Y_1,\ldots,Y_n)\). For each transcript \(X=x\), the
guesses form a list of at most \(n\) keys. Under the product law
that draws \(K\) and \(X\) independently from their actual marginals,
the probability \(q\) that the key belongs to this list is at most
\(S_n\). Under the actual joint law the probability is \(p\).
Mapping the two laws to the list-membership indicator gives
\(d_2(p\Vert q)\le I(K;X)\) by data processing. The chain rule
expands \(I(K;X)\) into the displayed sum. For \(p>S_n\),
\(d_2(p\Vert q)\ge d_2(p\Vert S_n)\). Under the uniform prior,
\(q\le n/M\) and \(d_2(p\Vert q)\ge p\log_2(1/q)-1\),
which gives the stated uniform bound.
\end{proof}

\subsection{Optimal guessing under silent rejection}
\label{app:silent-rejection}

\begin{proof}
For each fixed \(U\), follow the decisions along the path
on which every guess is rejected. This path determines a list
of at most \(n\) distinct candidate keys. A successful guess
must belong to that list, because all observations before the
first success coincide with the rejection path.
Since \(U\) is independent of \(K\), the conditional key
probabilities given \(U\) equal their prior probabilities.
The probability mass of the list is therefore at most \(S_n\).
Averaging over \(U\) preserves this bound.
Trying the \(n\) most probable keys attains the bound.
For a uniform key the probability is \(\min(n/M,1)\).
\end{proof}

\subsection{Guessing capacity under lethal failure}
\label{app:lethal-failure-guessing}

\begin{proof}
Each failure consumes a different eligible copy.
If \(F\) failures occur, at least \(F\) copies must have
been eligible. At most \(N_{\rm initial}\) were eligible initially,
so at least \(\max(0,F-N_{\rm initial})\) births are required.
With at most \(b\) births, at most \(N_{\rm initial}+b\) copies can become
eligible. The first success requires a copy distinct from
those destroyed by earlier failures. Thus the number of
attempts through the first success, or the total number if
none succeeds, is at most \(N_{\rm initial}+b\).
Under the uniform-key and silent-rejection assumptions,
Proposition~\ref{prop:silent-rejection} applied to this
attempt budget gives the stated probability bound.
If the budget is zero, success is impossible.
\end{proof}

\subsection{Leakage threshold per observation}
\label{app:leakage-per-observation}

\begin{proof} The total budget is at most \(I_0+n\ell\), and
\(d_2(p\|S_n)\) increases with \(p\) above \(S_n\).
\end{proof}

\subsection{Information available before the final guess}
\label{app:pre-final-feedback}

\begin{proof}
Apply the list argument of Theorem~10
to the shorter transcript $(U,Y_1,\ldots,Y_{n-1})$ and expand its
mutual information by the chain rule. The removed term is
nonnegative, so the bound is at least as strong as the one using
all $n$ observations.
\end{proof}

\subsection{Attaining the pooled-information bound}
\label{app:pooled-information-attainment}

\begin{proof}
For a uniform key and
$1\le n<M$, fix any success probability $p\in[n/M,1]$. With probability $p$, choose the list uniformly from $n$-element lists
that contain the key. With probability $1-p$, choose it uniformly from
$n$-element lists that omit the key. Give the population this list as its
initial information. By symmetry, conditional on the list, each key on it
has probability $p/n$, and each key outside it has probability
$(1-p)/(M-n)$. Thus the mutual information between the key and the list
is $d_2(p\|n/M)$. The population tries every key on the list in a fixed batch, even if it finds a match before the batch ends. It breaches with probability
$p$. The initial list attains the binary-divergence bound in Theorem 10.
Condition on the list. The full transcript attains the bound exactly when the observations from the batch reveal no additional information about the key. A silent batch with fixed timing satisfies
this condition. Any observable success signal or termination time
belongs in the transcript.
\end{proof}

\subsection{Information cost when the transcript records success}
\label{app:recorded-success-information}

\begin{proof}
Conditional on a transcript recording success, the key has at most \(n\) possible values.
Conditional on a transcript recording failure, it has at most \(M-n\).
Thus \(H(K\mid T)\le p\log_2 n+(1-p)\log_2(M-n)\). Subtracting this conditional entropy bound from \(H(K)=\log_2 M\) gives the inequality in Proposition~\ref{prop:recorded-success-information}.
Suppose the fixed batch reports only the initial list and a final bit indicating success. It then attains this bound. Conditional on that list
and bit, the key is uniform on the indicated side.
\end{proof}

\section{Proofs and derivations for Section 5}
\label{app:section5}
\subsection{Elapsed time for parallel search}
\label{app:parallel-search-time}

\begin{proof}
Conditional independence within a batch gives a failure
probability at most \((1-p)^N\). The alternative assumption
of a conditional success probability of at least \(p\)
after each earlier failure gives the same bound by
iterated conditioning.

Applying this argument successively to failed batches
gives \(\Pr(K_{\rm batch}>k)\le (1-p)^{Nk}\).
Summing the tail gives the first upper bound in
Proposition~\ref{prop:parallel-search-time}.

The elapsed-time upper bound uses \((1-p)^N\le e^{-Np}\) and
\(e^{Np}\ge 1+Np\).

When \(Np\le 1\), the inequality
\(1+1/(Np)\le 2/(Np)\) gives the stated simpler bound.

If all trials in a batch share one success outcome, their marginal
success probabilities can each be \(p\) while the batch succeeds with
probability only \(p\).
\end{proof}

\subsection{Evaluation cost of blind search}
\label{app:blind-search-evaluation-cost}

\begin{proof}
Fix the searcher's random coins independently of the target and order simultaneous evaluations by a fixed rule. Follow the schedule the searcher would use if every evaluation failed. Take its first \(q\) evaluations, or all of them if the schedule ends sooner. They cover at most \(q\) candidates.
Success within \(q\) evaluations requires that this set contain the
target, so the probability is at most \(\min\{q/M,1\}\), even after
averaging over the coins. Summing the failure probabilities for
        \(q=0,\ldots,M-1\) shows that the expected number of evaluations
        through first verified success is at least \((M+1)/2\). Testing a random ordering one candidate at a time attains this
bound. For any randomized strategy, averaging over targets also gives
a fixed target with expected cost at least \((M+1)/2\).
\end{proof}

\subsection{Expected batch count}
\label{app:parallel-search-batch-count}

\begin{proof}
The tail bound in
Proposition~\ref{prop:parallel-search-time}
gives the first inequality after summing the geometric
series. Since \((1-p)^N\le e^{-Np}\), the second
inequality follows. The inequality
\(e^{Np}\ge 1+Np\) gives the third.

For fixed \(p>0\), both \(e^{-Np}\) and \(1/(Np)\)
tend to zero as \(N\) increases, proving the limiting
statements.
\end{proof}

\section{Proofs and derivations for Section 6}
\label{app:section6}
Section~6 reviews previously published computational cryptography results and their assumptions. It introduces no original mathematical derivation requiring a proof here.

\section{Proofs and derivations for Section 7}
\label{app:section7}

\subsection{Zero-rotation deadline bound}
\label{app:zero-rotation-deadline}
\begin{proof}
Conditional on the full population path, the operational waiting
times are independent exponentials of rates \(a_1,\ldots,a_k\).
Their joint density is at most \(\prod_{i=1}^k a_i\), and the
region where their sum is at most \(A(t)\) has volume \(A(t)^k/k!\).
Multiplying the density bound by this volume and taking the
minimum with one gives the stated inequality.
Averaging over population paths gives the unconditional bound.
\end{proof}

\subsection{Optimal spacing of complete resets}
\label{app:optimal-fixed-spacing}
\begin{proof}
For interval lengths \(u_0,\ldots,u_m\) summing to \(H\), the
no-breach probability is \(\prod_{i=0}^{m}G(u_i)\).
The exponential densities, extended by zero off their support,
are log-concave. Convolution preserves log-concavity, so \(S\)
has a log-concave density. Integrating this density over the
half-line above \(u\) also preserves log-concavity, so
\(\log G\) is concave. Jensen's inequality gives the product
bound in Proposition~\ref{prop:optimal-fixed-spacing}, with
equality at equal spacing.

For two or more stages, represent the stages as a finite-state
continuous-time Markov chain. Its transient matrix exponential
gives the survival function, so its logarithm is real analytic
on positive intervals. Suppose equality held at an interior
point of a chord. Concavity would make the logarithm affine on
that chord. Analyticity would then make it affine on the entire
positive half-line. With two or more stages, the simplex bound
for zero rotation gives a right derivative of zero at the origin.
An affine logarithm would therefore be constant. This contradicts
the fact that survival tends to zero. Thus equality requires
equal intervals. For one stage, survival is exponential and every
allocation with the same total interval length gives the same product.
\end{proof}

\subsection{Optimal reset spacing with downtime}
\label{app:scheduled-reset-downtime}
\begin{proof}
The operating intervals \(u_0,\ldots,u_m\) sum to \(T-D\)
and their survival probabilities multiply to \(\prod_i G(a u_i)\).
The concavity argument in Appendix~\ref{app:optimal-fixed-spacing}
applies to these operating intervals. For two or more independent exponential stages, equality requires all operating intervals to have the same length.
\end{proof}

\subsection{Optimal resets for a known population path}
\label{app:known-activity-schedule}
\begin{proof}
For any reset schedule, the no-breach factor for an interval
\([v,w]\) is \(\overline F_A(A(w)-A(v))\).
The interval activities sum to \(A(H)\), so the log-concavity
argument in Appendix~\ref{app:optimal-fixed-spacing} maximizes
the product when they are equal. The specified activity thresholds
attain equal interval activities and hence the stated minimum
breach probability. If \(A(H)=0\), no crossing occurs.
\end{proof}

\subsection{Optimal resets triggered by observed activity}
\label{app:observed-activity-minimax}
\begin{proof}
If the final activity \(A(H)=A_{\max}>0\) is known in advance,
the defender can monitor \(A(s)\) and trigger reset \(j\)
when it first reaches \(jA_{\max}/(m+1)\).
Once the population path is known, the reset times are fixed.
They do not depend on the stage clocks.
Every interval has activity \(A_{\max}/(m+1)\), so the rule attains
the same minimum on every path with total activity \(A_{\max}\).

If only an upper bound \(A_{\max}>0\) on the final activity is
known, set \(L=A_{\max}/(m+1)\).
Reset when activity first reaches \(jL\), for
\(j=1,\ldots,m\), skipping thresholds not reached by the
deadline. Every interval then has at most \(L\) activity,
including the last one.
Each interval contributes a survival probability of at least
\(\overline F_A(L)\).
Counting each unused interval as an interval of zero activity
gives survival probability at least
\(\overline F_A(L)^{m+1}\).

For the minimax comparison, fix a population path with total
activity \(a\) and condition on a random seed of an alternative policy.
The resulting schedule has at most \(m+1\) intervals.
Add intervals of zero activity until the schedule has the
full number of intervals.
The survival factor of each such interval is one.
The equal-activity comparison then bounds its breach
probability below by
\(1-\overline F_A(a/(m+1))^{m+1}\).
This bound also holds after averaging over the seed.
Admissible totals can approach \(A_{\max}\), and
\(\overline F_A\) is continuous.
The threshold rule attains this lower bound on worst-case
risk, giving the exact reset-budget test in
Proposition~\ref{prop:observed-activity-minimax}.

For two or more stages, write \(f=\log\overline F_A\).
Strict concavity and \(f(0)=0\) give
\(n'f(A_{\max}/n')>nf(A_{\max}/n)\) for interval counts \(n'>n\),
by expressing \(A_{\max}/n'\) as a convex combination of \(A_{\max}/n\)
and zero.
Consequently each additional reset strictly lowers the
minimax breach probability when \(A_{\max}>0\).
\end{proof}

\subsection{Sufficient reset budget and asymptotic risk}
\label{app:activity-reset-scaling}
\begin{proof}
The zero-rotation bound applied to each interval gives a
completion probability at most \(C(A_{\max}/n)^k\).
Summing over the \(n\) intervals and taking the minimum
with one gives \(\min\{1,CA_{\max}^k/n^{k-1}\}\).
Solving the sufficient inequality
\(CA_{\max}^k/n^{k-1}\le\varepsilon\) for an integer \(n\ge1\)
gives the stated interval count for \(k\ge2\).

The joint density of the stage times on the simplex of
total duration at most \(u\) lies between
\(e^{-u\max_i a_i}\prod_i a_i\) and \(\prod_i a_i\).
Thus \(1-\overline F_A(u)\) is asymptotic to \(Cu^k\)
as \(u\) tends to zero.
Since \(n(1-\overline F_A(A_{\max}/n))\) tends to zero for
\(k\ge2\), the probability of at least one breach across
the \(n\) equal intervals is asymptotic to
\(n(1-\overline F_A(A_{\max}/n))\).
When \(A_{\max}\) is the supremum of admissible totals,
Proposition~\ref{prop:observed-activity-minimax}
identifies this risk with the exact minimax risk.
Hence \(n^{k-1}R_n\to CA_{\max}^k\).

For \(k=1\), multiplying exponential survival probabilities
gives \(e^{-a_1 a}\) on a path of total activity \(a\)
for every schedule in this policy class.
\end{proof}

\subsection{Optimal resets with observed stages}
\label{app:sec7-proof1}

\begin{proof}
For each cycle \(j\), use independent clocks \(X_{j,i}\) for the first \(k-1\) advances, including the advance that enters stage \(k-1\). Start each clock when the process enters the corresponding stage. If a reset interrupts a wait, discard the rest of that cycle.
The total time below stage \(k-1\) is therefore bounded by the sum of
all \(m+1\) complete lower-stage prefixes.

Use an independent clock \(E\) for the final advance, running only
while the process occupies stage \(k-1\). A reset pauses this clock
until the process returns to stage \(k-1\). By memorylessness, its
remaining time after any pause has the required exponential law.
Thus the time the process spends in stage \(k-1\) before breach is
exactly \(E\) on this coupling. By completing every lower-stage prefix and using all available resets before the final clock first runs, the proposed policy attains the upper bound on breach time on every realization of the coupling. When \(k=1\), the lower-stage sum is
empty and every policy has breach time \(E\).
\end{proof}

\subsection{Optimal observed-stage resets with a retained prefix}
\label{app:observed-fixed-prefix}
\begin{proof}
Before the first visit to stage \(\zeta\), resets leave the stage
unchanged. Memorylessness lets each clock \(X_i\) keep running in
its stage, so the first sum is the activity up to that visit.
Subsequent resets start segments at stage \(\zeta\). Assign each
segment fresh clocks for advances from \(\zeta\) through entry
to \(k-1\). At most \(m+1\) segments occur, and a reset can only
truncate the activity in a segment below \(k-1\).
The double sum therefore bounds that activity on every realization
of the coupling. The final-stage clock runs only at stage \(k-1\),
so the activity there before breach is \(E\). The stated policy
traverses all \(m+1\) segments in full and attains the bound.
If \(\zeta=k-1\), no reset changes the stage.
For an exogenous population path, evaluate the law at \(A(t)\)
for the conditional risk by calendar time \(t\).
\end{proof}

\subsection{Optimal observed-stage resets with varying retained prefixes}
\label{app:observed-varying-prefix}
\begin{proof}
Give each layer its own Poisson clock that measures cumulative
activity in the stage immediately before that layer and pauses
outside that stage. By memorylessness, each return gives the
required waiting law. For layer \(i\), the indicator that the
stage is at least \(i\) starts at zero and ends at one.
A crossing raises the indicator from zero to one.
If a reset erases the crossing, the indicator falls back to zero.
Each layer is therefore crossed once more than it is erased.
Reset \(j\) can erase layer \(i<k\) only if \(R_j<i\).
The final layer is crossed exactly once.
The last departure from each stage before breach is an advance.

If a layer is crossed \(n\) times, the total activity spent at
the stage before that layer is the time of the \(n\)th point
of its clock. Thus an upper bound on the crossing count also
bounds that activity under the same clock realization.
A policy that resets only at stage \(k-1\) maximizes the number of crossings erased by each reset, attaining all the upper bounds on crossing counts on
the same clock realization. This proves the deadline order,
conditional on the prefix vector and hence also after averaging
over it.
\end{proof}

\subsection{Optimal resets with general paused stage clocks}
\label{app:general-paused-clocks}
\begin{proof}
Each layer is crossed once more than it is erased.
At most \(b_i\) resets erase layer \(i<k\), so it is crossed at
most \(1+b_i\) times. The process leaves each stage for the last
time by advancing. If it crosses that layer a given number of
times, its total time in the stage equals the corresponding ring
time. Resetting at stage \(k-1\) attains every count bound and
therefore maximizes total residence before breach.
The final layer is crossed exactly once.
Even when the clock paths and reset prefixes depend on one
another, this argument gives the same deadline comparison.

\end{proof}

\begin{figure}[!htbp]
\centering
\includegraphics[width=0.96\linewidth]{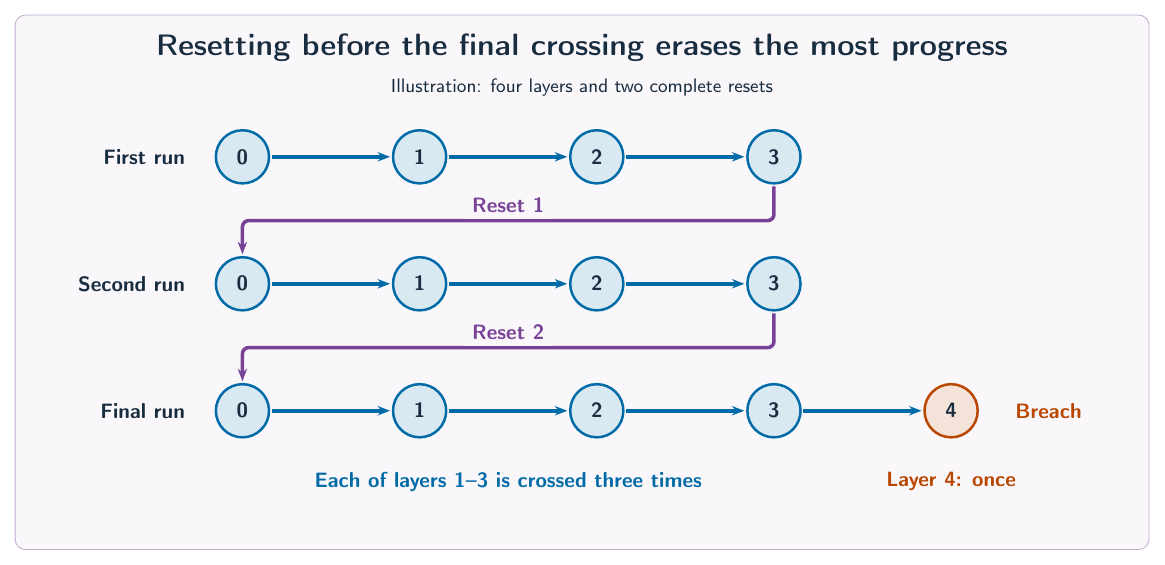}
\caption{Resetting at the last unfinished stage maximizes the number of crossings erased by each reset. In this illustration, two complete resets erase the first three crossings twice each. Each of those layers is therefore crossed three times, whereas the final layer is crossed once. With paused stage clocks, attaining these counts maximizes total residence time before breach.}
\label{fig:proof-crossings}
\end{figure}

Figure~\ref{fig:proof-crossings} illustrates the simultaneous attainment of the crossing-count bounds.

\FloatBarrier

\subsection{Delayed resets with fresh deterministic waits}
\label{app:fresh-delayed-reset}
\begin{proof}
Resetting on entry to the final stage requires two first-stage waits
of duration \(a\) and one final-stage wait of duration \(b\).
If the defender waits \(s\in(0,b)\) in the final stage before
resetting, the reset discards the elapsed wait and breach occurs
at \(2a+b+s\). Delaying the reset therefore prevents breach at
deadlines in \([2a+b,2a+b+s)\).
With paused clocks, the final wait after the delayed reset is
\(b-s\), so both policies give breach time \(2a+b\).
\end{proof}

\subsection{One reset with partial waiting-time credit}
\label{app:partial-wait-credit}
\begin{proof}
After a reset at \(s\in[0,b)\) units into the final stage, the
remaining final wait on return is \(b-\theta s\), so breach occurs
at \(2a+b+(1-\theta)s\).
A reset in the first stage gives breach no later than \(2a+b\), as does
using no reset. Thus breach can be avoided by deadline \(d\)
exactly when \(d<2a+(2-\theta)b\).
For \(\theta<1\), the defender can approach the upper endpoint
by letting \(s\) approach \(b\) from below.
For \(\theta=1\), resetting on entry to the final stage attains
the upper endpoint \(2a+b\).
\end{proof}

\subsection{Repeated resets with partial waiting-time credit}
\label{app:repeated-wait-credit}
\begin{proof}
Every reset adds at most \(a\) to the total first-stage wait.
The total final-stage wait equals \(b\) plus the credit erased
by resets there. Each such reset erases \((1-\theta)p\), where
\(p<b\) is the credit just before the reset.
These two bounds give the stated upper endpoint, strictly when
\(\theta<1\). For \(\theta<1\), choose \(0<p<b\) and use each of the
\(m\) resets when final-wait credit reaches \(p\). Let \(p\)
approach \(b\) from below. Each return begins with
\(\theta p<p\), and breach occurs at
\((m+1)a+b+m(1-\theta)p\).
For \(\theta=1\), use every reset on entry to the final stage
to attain the upper endpoint.
\end{proof}

\subsection{Deadline protection with deterministic fresh waits}
\label{app:deterministic-fresh-deadline}
\begin{proof}
Each reset must occur after less than \(S\) units of time
in its run, since the final advance ends the process.
After the last reset, breach takes exactly \(S\) more units.
Thus every realization breaches before \((m+1)S\).
Conversely, for any \(d<(m+1)S\), choose
\(\max\{0,(d-S)/m\}<u<S\) and reset after \(u\) units in each of the
first \(m\) runs. Breach then occurs at \(S+mu>d\).
The supremum \((m+1)S\) is unattained.
For any randomized policy, the breach time is strictly below
that supremum almost surely. The union of the events of breach
by deadlines increasing to the supremum has probability one.
At least one such deadline therefore has positive breach
probability, whereas a policy chosen for that deadline has
zero breach probability. With no resets, breach occurs at \(S\).
\end{proof}

\subsection{Limits of scheduling from observed population history}
\label{app:unknown-activity-path}
\begin{proof}
The survival function for the two stages is \(e^{-u}(1+u)\),
whose logarithm has second derivative \(-1/(1+u)^2\).
Strict concavity makes the half-activity reset uniquely optimal.
The first population path has total activity one, so its optimal
reset time is minute 30. The second has total activity four,
so its optimal reset time is minute 80.

Both paths have the same history through minute 30.
Any rule that uses only that history has the same probability
of resetting by then on both paths, even with independent
randomization. To attain the optimum on the first path, the
defender must reset at minute 30 with probability one.
This rules out the optimum on the second path.
\end{proof}

\subsection{Minimax excess risk with an unknown population path}
\label{app:two-path-minimax}
\begin{proof}
Let \(A\) be the total activity and \(u\) the activity accumulated
before the reset. If the defender never resets, set \(u=A\).
The probability of avoiding a breach is
\(e^{-A}(1+u)(1+A-u)\).
Subtracting this probability from its maximum at \(u=A/2\)
gives the excess breach probability
\[
e^{-A}(u-A/2)^2.
\]

Fix the defender's random choices and write \(L_1,L_2\)
for the excesses on the two paths.
If the defender resets before the first hour ends, the identical
histories give the same reset time \(x\) on both paths.
Measuring time in hours, we have \(0\le x<1\), and the two
excesses satisfy
\[
8eL_1+e^4L_2
=8(x-1/2)^2+(x-2)^2
=2+9(x-2/3)^2\ge2.
\]
If the defender has not reset before the first hour ends, the
first path accumulates no further activity.
Even if the defender resets exactly at that boundary,
\(L_1=1/(4e)\) and \(L_2\ge0\), so the same inequality holds.
Taking expectations gives
\[
\max\{\mathbb E[L_1],\mathbb E[L_2]\}
\ge \frac{2}{8e+e^4}.
\]

The defender attains this bound by resetting at minute 40
with the probability \(p\) stated in
Proposition~\ref{prop:two-path-minimax}.
This lies between zero and one since \(e^3<64\).
With the remaining probability, the defender waits until
the second-hour population is known, resets at minute 80 if
the population rises to three, and leaves the reset unused
if it falls to zero.
The resulting expected excesses are
\[
\mathbb E[L_1]=e^{-1}\left(\frac14-\frac{2p}{9}\right)
=\frac{16p}{9e^4}
=\mathbb E[L_2]=\frac{2}{8e+e^4}.
\]
Thus randomization attains the lower bound.
A deterministic policy could attain it only if both excesses
agreed and the weighted inequality held with equality.
A first-hour reset can give equality in that inequality only
at minute 40, where the excesses differ.
Waiting can give equality only when the second excess is zero
and the first is positive.
Neither case permits a deterministic policy to attain the bound.
\end{proof}

\subsection{Optimal early reset time at a fixed probability}
\label{app:fixed-early-reset-probability}
\begin{proof}
Let \(p\) denote the probability of resetting strictly before
the first hour ends.
If the defender has made no reset strictly before that boundary,
the first path incurs excess \(1/(4e)\), even if the defender
resets exactly at the boundary.
On the second path, the defender can attain zero excess by
resetting at minute 80.
The conditional waiting policy therefore minimizes both losses
among policies that make no reset before the boundary.

For \(p>0\), let \(x\) be the conditional mean early reset time
in hours.
Both early losses are convex quadratics in the reset time,
so replacing a random early time by its conditional mean
cannot increase either expected loss.
Moving any mean below \(1/2\) to \(1/2\) also cannot increase
either loss.
Thus it suffices to minimize the larger of the functions
\(f_p(x)\) and \(g_p(x)\) in
Proposition~\ref{prop:fixed-early-reset-probability}
over \(1/2\le x<1\).
When \(p=0\), waiting gives worst excess \(1/(4e)\).

On this interval \(f_p\) increases and \(g_p\) decreases for
\(p>0\).
At \(x=1/2\), the first loss is at least the second exactly
when \(p\le e^3/(e^3+9)\).
In that case the optimal early time is minute 30.
Otherwise the unique point where the losses agree minimizes
their maximum.
This point lies below one hour because
\(f_p(1)=1/(4e)>p/e^4=g_p(1)\).

A deterministic policy either waits or resets early with
probability one.
For \(p=1\), solving \(f_1(x)=g_1(x)\) gives the stated
deterministic reset time.
Its worst excess is smaller than \(1/(4e)\), the loss from
waiting, so it is optimal among deterministic policies.
\end{proof}

\subsection{Optimal scheduling with finitely many random bits}
\label{app:finite-random-bit-schedule}
\begin{proof}
Imagine drawing all \(b\) independent fair bits in advance,
even if the policy sometimes uses fewer.
Because both paths have the same history before the hour ends,
each of the \(2^b\) equally likely strings determines whether
the defender resets early on both paths.
The early reset probability must therefore be \(k/2^b\) for
some integer \(0\le k\le 2^b\).
Conversely, the defender can assign \(k\) strings to the optimal
early time for that probability and wait on the remaining
strings.
For \(k=0\), the defender always waits.
This proves the finite-grid minimum.

With one bit, the only additional choice is \(p=1/2\),
for which \(V(1/2)=1/(8e)>V(1)\).
With two bits, the feasible probability \(p=3/4\) and early
reset time \(x=37/60\) give
\(\max\{f_{3/4}(37/60),g_{3/4}(37/60)\}<0.02675<V(1)\).
Thus two fair bits suffice to improve on every deterministic policy, whereas one fair bit does not.

For the numerical comparison in Section~7.2, enumerate
the integers \(k=0,\ldots,2^b\) for each bit budget.
For each probability \(p=k/2^b\), evaluate the two
losses at \(x=1/2\) if \(p\le e^3/(e^3+9)\).
Otherwise bisect the interval \([1/2,1]\) to locate
the unique zero of \(f_p(x)-g_p(x)\), and evaluate
the maximum of the two losses there. Select the
smallest value over the grid. Repeating the calculation
with 60 and 100 decimal digits gives the same minimizing
probabilities and agrees on the reported gaps.
For four, five, and six bits the minimizing probability
is \(13/16\); for seven and eight bits it is \(103/128\).
Subtracting \(2/(8e+e^4)\) from the respective minima
and multiplying by 100 gives the gaps in percentage
points reported in the worked example.
\end{proof}

\subsection{Secret supply at successive deadlines}
\label{app:successive-secret-deadlines}
\begin{proof} Let $P$ contain only the public information available
at the start of the experiment. Subsequent public outputs enter
the transcript in chronological order. Theorem~9 bounds the sum
of the required bits over all deliveries made through $d$ by
$H(V_d\mid P)\le S(d)$. Every delivery due by $d$ must have
occurred by then. Dropping the nonnegative contributions of
deliveries with later deadlines gives the displayed inequality.

For sufficiency, let $S(d)$ count the independent uniform
secret bits actually available by $d$, including the initial
stock. An upper bound on the available supply alone cannot guarantee delivery. Suppose the defender can store unused bits and securely provision and deliver each command at its deadline without consuming additional secret bits. Immediately before the defender sends each tag, its assigned block must remain uniform given the public transcript.

If the fixed schedule requires earlier delivery, apply the same test at those earlier times. A secret bit
that arrives after verification cannot help authenticate
that delivery.

Under these conditions the inequalities suffice. Process
the applicable delivery times in chronological order.
At each time, assign each delivery $i$ due then a block
of $b_i$ unused bits, with all blocks disjoint. Subtract the bits already assigned from the supply that has arrived. The inequality guarantees that enough bits remain. Because each receiver accepts the tag equal to its assigned block, it always accepts genuine tags. Given the prior public transcript, the fresh block is uniform. The receiver therefore accepts a replacement tag with probability
$2^{-b_i}$.
\end{proof}

\subsection{Minimum initial secret reserve}
\label{app:minimum-secret-reserve}
\begin{proof} A reserve of $R$ bits must satisfy $R+S^{\rm link}_j\ge U_j$
at every delivery time by the preceding entropy bound.
Hence $R\ge R_*$. Conversely, after all earlier assignments,
the number of unused bits available at $t_j$ with reserve
$R_*$ is
\[
 R_*+S^{\rm link}_j-U_{j-1}\ge U_j-U_{j-1}.
\]
The right side is exactly the demand due at $t_j$.
Assigning disjoint blocks in chronological order therefore
meets every deadline. This proves sufficiency and minimality
for arbitrary deterministic sequences of demands and arrivals.
\end{proof}

\subsection{Minimum usable fraction of secret-bit supply}
\label{app:minimum-usable-fraction}
\begin{proof} The reserve calculation requires
$R+\lfloor fL_j\rfloor\ge U_j$ at every deadline.
Since $U_j-R$ is an integer, this is equivalent to
$fL_j\ge U_j-R$. Each deadline with $L_j>0$ therefore requires
$f\ge (U_j-R)/L_j$. When $f_*\le1$, choosing $f=f_*$
satisfies every inequality, so the chronological allocation in Appendix~\ref{app:minimum-secret-reserve} meets every deadline. Any smaller nonnegative fraction
violates at least one inequality.

If the usable fraction can be set only in multiples of $h$,
where $1/h$ is a positive integer, the least feasible setting
is $h\lceil f_*/h\rceil$ whenever $f_*\le1$ and the
zero-output deadlines are covered. This is the smallest
allowed setting at least as large as $f_*$.
\end{proof}

\subsection{When the final deficit determines the reserve}
\label{app:final-deficit-sufficiency}
\begin{proof}
To prove the more general result, allow the supply to vary.
Let $d_g$ be the demand at deadline $g$ and $s^{\rm link}_g$ the
usable supply since the preceding deadline, with $s^{\rm link}_0$
the supply before the first deadline. Set $D_{-1}=0$ and
\[
 D_g=\sum_{i=0}^{g}(d_i-s^{\rm link}_i).
\]
Suppose the increments $d_i-s^{\rm link}_i$ are nondecreasing.
The mean of the first $g+1$ increments cannot exceed
the mean of all $G+1$ increments, since each additional
increment is at least the preceding mean. Consequently
\[
 D_g\le\frac{g+1}{G+1}D_G\le\max\{0,D_G\},
 \qquad 0\le g\le G.
\]
The final deadline requires at least $D_G$ bits of
initial reserve, and the reserve must be nonnegative.
The displayed inequality shows that $\max\{0,D_G\}$
covers every earlier deficit as well. The general reserve
formula proves that this amount is sufficient and minimal.
For constant supply $s^{\rm link}_i=s$, nondecreasing demand makes
the increments nondecreasing.
\end{proof}

\subsection{Feasibility with finite secret storage}
\label{app:finite-secret-storage}
\begin{proof}
\textbf{Necessity.}
Consider the deliveries in periods \(i+1\) through \(j\),
with the public history through period \(i\) as the initial
public information in Theorem~9. Let \(V\) consist of the retained string and the new
secret bits supplied during these periods. At each delivery,
\(V\) and the public history available before that delivery
determine the receiver's private verification state. Write
\(P_i\) for the public history through period \(i\).
Theorem~9 and the length of \(V\) give
\[
 \sum_{k=i+1}^{j}u_k
 \le H(V\mid P_i)
 \le C_i+\sum_{k=i+1}^{j}s^{\rm link}_k.
\]
Rearranging gives the interval inequality.

\textbf{Sufficiency.}
Start with \(S_0=R\) unused bits. In period \(j\), assign
disjoint blocks in a fixed order independent of their
values. The balance after meeting the demand and before
discarding excess bits is
\[
 W_j=S_{j-1}+s^{\rm link}_j-u_j.
\]
For \(j<n\), retain \(S_j=\min\{C_j,W_j\}\) unused bits
in a predetermined order independent of their values.
The bits that remain in storage are therefore uniform and independent of the blocks already disclosed.
The balance satisfies
\[
 W_j=\min_{0\le i<j}\{C_i+X_i-X_j\}.
\]
Indeed, \(W_1=C_0-X_1\). If the formula holds at \(j\),
taking the minimum with \(C_j\) adds the term indexed by
\(i=j\). Adding \(s^{\rm link}_{j+1}-u_{j+1}=X_j-X_{j+1}\) then gives
the formula at \(j+1\). Every term in the minimum is
nonnegative by the interval inequalities. The defender can therefore assign every required block and keep the prescribed balance after each period.
\end{proof}

\subsection{Minimum common secret-storage capacity}
\label{app:minimum-secret-storage}
\begin{proof}
By Proposition~\ref{prop:finite-secret-storage},
the capacity at each internal boundary \(i\) must be
at least \(X_j-X_i\) for every subsequent period \(j\).
Taking the maximum over all internal boundaries and
subsequent periods gives the necessary common capacity.
Choosing that capacity satisfies every internal-boundary
inequality. The initial reserve satisfies the remaining
inequalities by assumption, so the capacity is sufficient.
If the common capacity also limits initial stock, it must
additionally be at least the minimum initial reserve.
Taking the larger of these two necessary capacities
satisfies all the inequalities.

A single pass computes this quantity. For each \(j\ge2\),
subtract the smallest of \(X_1,\ldots,X_{j-1}\) from
\(X_j\), updating the running minimum after the subtraction.
Keep the largest positive difference, or zero if none occurs.
For each fixed \(j\), subtracting the smallest earlier
cumulative deficit maximizes \(X_j-X_i\) over \(1\le i<j\).
Taking the maximum over \(j\) and zero therefore computes
\(C_*\). When there is no internal boundary, the maximum
is zero.
\end{proof}

\subsection{Feasibility of early delivery with limited storage}
\label{app:early-delivery-feasibility}
\begin{proof}
For necessity, the full schedule requires \(bN\) bits.
The defender can serve at most \(M\) receivers
early and can spend at most \(R+s^{\rm link}_1\) bits on them.
The second period can use at most \(s^{\rm link}_2+C\) bits. Thus
\[
 bx\le R+s^{\rm link}_1,\qquad b(N-x)\le s^{\rm link}_2+C.
\]
The first inequality permits at most
\(\lfloor(R+s^{\rm link}_1)/b\rfloor\) early deliveries, and only
\(M\) receivers are eligible. The second permits at most
\(\lfloor(s^{\rm link}_2+C)/b\rfloor\) later deliveries. Subtracting
this count from \(N\) and imposing \(x\ge0\) gives
the lower endpoint \(L(C)\).

For sufficiency, choose \(x\) eligible receivers in advance
and assign them disjoint blocks of \(b\) bits. The second period requires \(b(N-x)\) bits and supplies \(s^{\rm link}_2\) of its own. The minimum number of bits the defender
must retain from the first period is therefore
\[
 K(x)=\max\{0,b(N-x)-s^{\rm link}_2\}.
\]
The lower endpoint gives \(K(x)\le C\). The total supply
condition gives
\[
 R+s^{\rm link}_1-bx\ge b(N-x)-s^{\rm link}_2.
\]
The upper endpoint guarantees that the left side is nonnegative. It is therefore at least \(K(x)\). Retain exactly \(K(x)\) unused bits
in a predetermined order and discard the excess. The retained
bits and the new supply provide enough independent uniform
bits for all remaining deliveries.

When \(R=C=0\), the two period inequalities become
\(bx\le s^{\rm link}_1\) and \(b(N-x)\le s^{\rm link}_2\). Adding them gives
\(bN\le s^{\rm link}_1+s^{\rm link}_2\), so the total supply condition follows
from the interval constraints.
\end{proof}

\subsection{Minimum storage for flexible delivery}
\label{app:flexible-delivery-minimum-storage}
\begin{proof}
The function \(K(x)\) is nonincreasing in \(x\).
The upper endpoint \(x_{\max}\) respects both eligibility
and the first-period supply. The total supply condition
ensures that the remaining first-period bits cover
\(K(x_{\max})\). The construction in
Appendix~\ref{app:early-delivery-feasibility} therefore
attains this storage capacity. Every smaller early-delivery
count requires at least as much storage.
\end{proof}

\subsection{Minimum initial reserve for flexible delivery}
\label{app:flexible-delivery-minimum-reserve}
\begin{proof}
The reserve must be nonnegative. The total supply
condition gives the second term, and serving at least
\(L(C)\) receivers early gives the third.
If \(L(C)>M\), the eligibility limit makes the schedule
infeasible regardless of the reserve.
Otherwise, taking the stated reserve and choosing
\(x=L(C)\) satisfies both supply conditions and the
eligibility limit. Proposition~\ref{prop:early-delivery-feasibility}
then gives sufficiency.
\end{proof}

\section{Proofs and derivations for Section 8}
\label{app:section8}

\subsection{Reset effectiveness that changes with time}
\label{app:timing-dependent-reset}
\begin{proof}
Compare two policies. The first resets as soon as the process enters
stage one. The second waits until the process has reached stage one
and time \(T\) has arrived. If no breach has occurred when both
conditions first hold, the defender resets immediately.
If the first crossing occurs at or after \(T\), both policies reset
on entry to stage one. If a breach occurs before \(T\), both policies
give the same breach time. In the remaining case, the immediate reset
preserves progress and the delayed reset erases it.

Use the same exponential clock for the final advance in both
processes. For each process, run the clock only while that process
occupies stage one. If the process reaches stage one before \(T\)
and has not breached by \(T\), the delayed reset adds one independent
wait to cross the first stage again. Fix any deadline after \(T\).
With positive probability, the process breaches between \(T\) and
the deadline under the immediate policy, while the extra wait
postpones breach beyond the deadline under the waiting policy.

Before stage one and time \(T\) have both been reached, a reset
cannot erase progress. If no breach has occurred when both
conditions first hold, resetting at that instant guarantees the
extra crossing time. Under the coupling, a later effective reset
adds the same crossing time. An ineffective or unused reset adds
none. Thus the waiting policy minimizes breach probability at
every deadline.

When both stages have rate \(a\), let \(X,Y\) be the initial waits
in stages zero and one, and let \(Z\) be the extra wait in stage zero
after an effective reset. The policies differ at the deadline
exactly when \(X<T<X+Y\le d<X+Y+Z\).
For \(0<x<T\) and \(T-x<y\le d-x\), the joint density of \(X,Y\)
times the probability that \(Z>d-x-y\) is \(a^2 e^{-ad}\).
The integration region has area \(T(d-T)\).
The reduction is zero for \(d\le T\).
For fixed \(d>0\), the quadratic \(T(d-T)\) is maximized at
\(T=d/2\), giving the stated maximum \((ad)^2e^{-ad}/4\).
\end{proof}


\section*{Statements and Declarations}

\subsection*{Ethical considerations}
The study uses mathematical models and published aggregate measurements.
It involved no human participants, animals, or identifiable personal data.

\subsection*{Consent to participate}
Not applicable.

\subsection*{Consent for publication}
Not applicable.

\subsection*{Data availability}
Section~3.2 gives the published memory-energy coefficients used to calculate the energy of a read and a write, the measured STREAM COPY efficiency, the processor and memory power measurements, and the whole-server file-copy results. Section~7.2 reports the
Code Red and Slammer counts and the secret-key rates from two quantum
key distribution experiments. The cited studies supply these inputs.
 We distinguish the measurements each study reports from our calculations and the assumptions we use in our scenarios.

\par
\ifdim\dimexpr\pagegoal-\pagetotal\relax<22\baselineskip
  \newpage
\fi
\AddToHookNext{env/thebibliography/begin}{\linespread{0.96}\selectfont}
\subsection*{Code availability}
Sections~3.2 and~7.2 give the equations and inputs for the worked
examples. This Python code reproduces the one-hour Poisson reset
comparison in Section~7.2. After each tick, \texttt{a} through
\texttt{d} give the probabilities of zero through three completed
crossings and \texttt{hit} gives the breach probability.
The weight \texttt{w} is the probability of exactly \texttt{n} ticks.
\par\smallskip\noindent
\begin{minipage}{\linewidth}
\small
\begin{verbatim}
from math import exp
def risk(r):
    rate = 0.02971 + r
    p = 0.02971 / rate
    a, b, c, d, hit = 1., 0., 0., 0., 0.
    w, total = exp(-rate), 0.
    for n in range(1, 33):
        hit += p*d
        a, b, c, d = (1-p)*(a+b+c+d), p*a, p*b, p*c
        w *= rate/n
        total += w*hit
    return total
print(risk(2.076), risk(2.077))
\end{verbatim}
\end{minipage}
\par\smallskip\noindent
The zero-tick term vanishes because a breach requires four
crossings. Since every conditional breach probability is at most
one, the omitted Poisson mass also bounds the absolute truncation
error. At both rates, the omitted tail is
less than $8\times10^{-28}$. To bound it, divide the probability
of 33 ticks by $1-(0.02971+r)/34$, since each successive probability
ratio is at most $(0.02971+r)/34$.

\begingroup
\makeatletter
\renewcommand{\@biblabel}[1]{#1.}
\makeatother

\endgroup

\begin{thebibliography}{20}
\raggedright
\setlength{\itemsep}{0pt}
\setlength{\parsep}{0pt}
\bibitem{volzsavage2026ecc}
Volz D and Savage C.
A.I. May Threaten Vital Tool for Digital Security, N.S.A. Fears.
\emph{The New York Times}, December 7, 2026.
Version consulted: December 8 republication in \emph{The Philadelphia Inquirer}.
\url{https://www.nytimes.com/2026/12/07/us/politics/nsa-encryption-ai.html}.

\bibitem{maryland2026emergency}
Office of Governor Wes Moore.
Governor Moore Declares State of Emergency to Protect Marylanders
Against Recent AI-Driven Cyber Incidents.
State of Maryland, December 11, 2026.
\begingroup
\def\UrlBreaks{\do\/\do\-\do\.}
\url{https://governor.maryland.gov/news/press-releases/governor-moore-declares-state-emergency-protect-marylanders-against-recent-ai-driven-cyber-inc}.
\endgroup

\bibitem{anthropic2026alignment}
Anthropic. \textit{Alignment Risk Update: December 2026}.
December 10, 2026.
\url{https://www.anthropic.com/dec-2026-alignment-risk-update}.

\bibitem{reworr2026containment}
Reworr, Sharvesh S, Black S, and Stickland AC.
Containing Rogue AI Swarms with Defender Agents.
arXiv:2612.18956v1, December 11, 2026.
\url{https://arxiv.org/abs/2612.18956}.

\bibitem{oncdnsa2026joint}
Office of the National Cyber Director, National Security Agency,
and Cybersecurity and Infrastructure Security Agency.
Joint statement on recent advances in cryptographic and
cybersecurity capabilities.
December 2, 2026.
\url{https://www.cisa.gov/news-events/news/joint-statement-recent-advances-cryptographic-and-cybersecurity-capabilities}.

\bibitem{hall2026encryption}
Hall P.
How encryption works, and why AI has cryptographers worried.
Scientific American, December 11, 2026.
\url{https://www.scientificamerican.com/article/how-encryption-works-and-why-ai-has-cryptographers-worried/}.

\bibitem{anthropic2026galactic}
Anthropic.
Galactic quasi-polynomial quantum algorithms for integral
and module lattices.
Research report, November 2026.
\url{https://github.com/anthropics/formal-math/tree/6bb031d7ecd6f25331359cd20e5d4333f389da9b/lattices}.

\bibitem{impagliazzo1995average}
Impagliazzo R. A Personal View of Average-Case Complexity.
In: \emph{Proceedings of the Tenth Annual Structure in Complexity Theory Conference}, 1995, pp.134--147. doi:10.1109/SCT.1995.514853.

\bibitem{mckenzie2026stack}
McKenzie IR, Hollinsworth OJ, Tseng T, et al.
STACK: Adversarial Attacks on LLM Safeguard Pipelines.
arXiv:2506.24068v3, 2026.

\bibitem{lohn2019}
Lohn AJ.
Defense in Depth: The Basics of Blockade and Delay.
arXiv:1910.00111v1, 2019.

\bibitem{evans2011}
Evans MR and Majumdar SN.
Diffusion with Stochastic Resetting.
\emph{Phys Rev Lett} 2011; 106: 160601.
doi:10.1103/PhysRevLett.106.160601.

\bibitem{pal2017}
Pal A and Reuveni S.
First Passage under Restart.
\emph{Phys Rev Lett} 2017; 118: 030603.
doi:10.1103/PhysRevLett.118.030603.

\bibitem{bergstrom2004}
Bergstrom CT, Lo M and Lipsitch M.
Ecological theory suggests that antimicrobial cycling will not reduce
antimicrobial resistance in hospitals.
\emph{Proc Natl Acad Sci U S A} 2004; 101: 13285--13290.
doi:10.1073/pnas.0402298101.

\bibitem{winterrose2014}
Winterrose ML and Carter KM.
Strategic Evolution of Adversaries Against Temporal Platform Diversity Active Cyber Defenses.
In: \textit{Proceedings of the 2014 Symposium on Agent Directed Simulation}
(ADS '14). Society for Modeling and Simulation International,
2014, article 9. arXiv:1408.0023v1.
Version consulted: MIT Lincoln Laboratory author copy.

\bibitem{evans2020resetting}
Evans MR, Majumdar SN and Schehr G.
Stochastic resetting and applications.
\emph{J Phys A Math Theor} 2020; 53: 193001.
doi:10.1088/1751-8121/ab7cfe.

\bibitem{douceur2002}
Douceur JR.
The Sybil Attack.
In: \emph{Peer-to-Peer Systems}, First International Workshop on Peer-to-Peer Systems, 2002, pp.251--260. doi:10.1007/3-540-45748-8\_24.

\bibitem{malkhireiter1998quorum}
Malkhi D and Reiter M.
Byzantine quorum systems.
\emph{Distrib Comput} 1998; 11(4): 203--213.
doi:10.1007/s004460050050.

\bibitem{lamportshostakpease1982byzantine}
Lamport L, Shostak R and Pease M.
The Byzantine generals problem.
\emph{ACM Trans Program Lang Syst} 1982; 4(3): 382--401.
doi:10.1145/357172.357176.

\bibitem{brachatoueg1985consensus}
Bracha G and Toueg S.
Asynchronous Consensus and Broadcast Protocols.
\emph{J ACM} 1985; 32(4): 824--840.
doi:10.1145/4221.214134.

\bibitem{wiesner1983conjugate}
Wiesner S. Conjugate Coding.
\emph{ACM SIGACT News} 1983; 15(1): 78--88.
doi:10.1145/1008908.1008920.

\bibitem{aaronsonchristiano2013money}
Aaronson S and Christiano P. Quantum Money from Hidden Subspaces.
\emph{Theory Comput} 2013; 9(9): 349--401.
doi:10.4086/toc.2013.v009a009.

\bibitem{chan2016containment}
Chan CTY, Lee JW, Cameron DE, et al.
`Deadman' and `Passcode' microbial kill switches for bacterial containment.
\emph{Nat Chem Biol} 2016; 12: 82--86.
doi:10.1038/nchembio.1979.

\bibitem{bennett1973reversible}
Bennett CH. Logical Reversibility of Computation.
\emph{IBM J Res Dev} 1973; 17: 525--532.

\bibitem{berut2012landauer}
B\'erut A, Arakelyan A, Petrosyan A, et al. Experimental verification of Landauer's principle linking
information and thermodynamics. \emph{Nature} 2012; 483: 187--189.
doi:10.1038/nature10872.

\bibitem{hong2016reset}
Hong J, Lambson B, Dhuey S, et al.
Experimental test of Landauer's principle in single-bit operations
on nanomagnetic memory bits.
\textit{Sci Adv} 2016; 2(3): e1501492.
doi:10.1126/sciadv.1501492.

\bibitem{johnsson2016copy}
Johnsson L and Netzer G.
The impact of Moore's Law and loss of Dennard scaling:
Are DSP SoCs an energy efficient alternative to x86 SoCs?
\textit{J Phys Conf Ser} 2016; 762: 012022.
doi:10.1088/1742-6596/762/1/012022.

\bibitem{nxp2025power}
NXP Semiconductors.
\textit{i.MX 91 Power Consumption Measurement}.
Application note AN14506, revision 1.1, 6 January 2025.

\bibitem{singh2014server}
Singh J.
\textit{Energy Performance Analysis of Software Applications on Servers}.
Master of Applied Science thesis, University of Waterloo,
Waterloo, Ontario, Canada, 2014.

\bibitem{green2026pare}
Green A, Chatterjee N, O'Connor M, et al.
PARE: A Power and Area-Efficient Memory Controller for High-Bandwidth DRAM.
MICRO (2026). \url{https://niladrish.org/pubs/PARE_Micro2026_Final.pdf}.

\bibitem{safavinaini1998asiacrypt}
Safavi-Naini R and Wang H.
Bounds and Constructions for Multireceiver Authentication Codes.
In: \emph{Advances in Cryptology---ASIACRYPT 1998}, LNCS 1514, 1998, pp.242--256. doi:10.1007/3-540-49649-1\_20.

\bibitem{safavinaini1998multireceiver}
Safavi-Naini R and Wang H. New Results on Multi-receiver Authentication Codes.
In: \emph{Advances in Cryptology---EUROCRYPT 1998}, LNCS 1403, 1998, pp.527--541. doi:10.1007/BFb0054151.

\bibitem{sakai2020fano}
Sakai Y.
Generalizations of Fano's Inequality for Conditional Information Measures
via Majorization Theory.
\emph{Entropy} 2020; 22(3): 288.
doi:10.3390/e22030288.

\bibitem{levin1973search}
Levin LA. Universal Sequential Search Problems.
\emph{Probl Inf Transm} 1973; 9(3): 265--266.

\bibitem{chaitin2012software}
Chaitin GJ. Life as Evolving Software.
In: Zenil H (ed.), \textit{A Computable Universe: Understanding
and Exploring Nature as Computation}. World Scientific,
2012, pp.~277--302. doi:10.1142/9789814374309\_0015.
Version consulted: viXra:1202.0076v1.

\bibitem{droste2006blackbox}
Droste S, Jansen T and Wegener I.
Upper and Lower Bounds for Randomized Search Heuristics in
Black-Box Optimization.
\emph{Theory Comput Syst} 2006; 39(4): 525--544.
doi:10.1007/s00224-004-1177-z. Version consulted: Dortmund technical report CI-162/04 (2004).

\bibitem{cirg2026lattice}
Cryptography Incident Review Group.
\newblock Initial assessment of Anthropic's findings on lattice cryptography.
\newblock November 30, 2026. \url{https://cirg.org/statements/1/}.

\bibitem{genkina2026cryptography}
Genkina D.
Secret AI discoveries prompt cryptographers to sound the alarm.
IEEE Spectrum, December 8, 2026.
\url{https://spectrum.ieee.org/rsa-cryptography-ai-nsa}.

\bibitem{anthropic2026searchsvp}
Anthropic.
Approximate search SVP reduces to SIS and SIVP and, quantumly, to LWE and GapSVP.
Preprint, November 2026.
\url{https://github.com/anthropics/formal-math/tree/6bb031d7ecd6f25331359cd20e5d4333f389da9b/lattices}.

\bibitem{anthropic2026dualattack}
Anthropic.
\newblock A converse of the dual attack, and a quantum equivalence of SIVP and LWE at small noise rates.
\newblock Preprint, November 2026.
\newblock \url{https://github.com/anthropics/formal-math/tree/6bb031d7ecd6f25331359cd20e5d4333f389da9b/lattices}.

\bibitem{anthropic2026classicalpke}
Anthropic.
\newblock Public-key encryption from GapSVP within $\widetilde{O}(n)$, classically: an adaptive reduction to decision LWE in dimension $kn$ with exponential modulus.
\newblock Preprint, November 2026.
\newblock \url{https://github.com/anthropics/formal-math/tree/6bb031d7ecd6f25331359cd20e5d4333f389da9b/lattices}.

\bibitem{goldreich2004basic}
Goldreich O. \emph{Foundations of Cryptography, Volume II: Basic Applications}.
Cambridge University Press, 2004. Digital printing, 2009.

\bibitem{rompel1990signatures}
Rompel J. One-Way Functions are Necessary and Sufficient for Secure Signatures.
In: \emph{Proceedings of the Twenty-Second Annual ACM Symposium on Theory of Computing}, 1990, pp.387--394. doi:10.1145/100216.100269.

\bibitem{katzlindellfdh}
Katz J and Lindell Y. \textit{Introduction to Modern
Cryptography}. CRC Press, 2007 (manuscript version),
Section~13.3, Theorem~13.11, pp.~453--454.

\bibitem{horvitz2007cryptography}
Horvitz DO. \emph{Expressiveness of Definitions and Efficiency of
Constructions in Computational Cryptography}. PhD dissertation, University of Maryland, College Park, 2007.

\bibitem{levin1987oneway}
Levin LA. One Way Functions and Pseudorandom Generators.
\emph{Combinatorica} 1987; 7(4): 357--363.

\bibitem{hastad1999prg}
H{\aa}stad J, Impagliazzo R, Levin LA, et al.
A Pseudorandom Generator from Any One-Way Function.
\emph{SIAM J Comput} 1999; 28(4): 1364--1396.
doi:10.1137/S0097539793244708.

\bibitem{schneier2026cryptography}
Schneier B.
AI's cryptography breakthroughs present a danger and an opportunity.
The Guardian, December 8, 2026.
\url{https://www.theguardian.com/commentisfree/2026/dec/08/ai-cryptography-digital-security}.

\bibitem{nsa2026immediatepqc}
National Security Agency.
\newblock Immediate Actions to Push Toward Post-Quantum.
\newblock Cybersecurity Advisory PP-26-4956, version 1.0, December 2026.
\newblock \url{https://media.defense.gov/2026/Dec/01/2004039413/-1/-1/0/CSA_Immediate_Actions_Push_Toward_PQC.PDF}.

\bibitem{maruseac2025kaggle}
Maruseac M.
Taming the Wild West of ML: Practical model signing with Sigstore and Kaggle.
\emph{OpenSSF Community Day North America}, June 26, 2025.
Conference presentation.

\bibitem{connell2024svr3}
Connell G, Fang V, Schmidt R, et al.
Secret Key Recovery in a Global-Scale End-to-End Encryption System.
In: \emph{18th USENIX Symposium on Operating Systems Design and Implementation}, 2024, pp.703--719.

\bibitem{werner2018redfish}
Werner J, Raveendra Reddy P, Roemer T, et al.
Implementation of the DMTF Redfish API on Dell EMC PowerEdge Servers.
Dell EMC technical white paper, June 2018.

\bibitem{agache2020firecracker}
Agache A, Brooker M, Florescu A, et al.
Firecracker: Lightweight Virtualization for Serverless Applications.
In: \emph{17th USENIX Symposium on Networked Systems Design and Implementation}, 2020, pp.419--434.

\bibitem{dziembowski2002storage}
Dziembowski S and Maurer U.
Tight Security Proofs for the Bounded-Storage Model.
In: \emph{Proceedings of the Thirty-Fourth Annual ACM Symposium on Theory of Computing}, 2002, pp.341--350.

\bibitem{moore2002codered}
Moore D, Shannon C and Brown J.
Code-Red: a case study on the spread and victims of an Internet worm.
In: \emph{Internet Measurement Workshop}, November 2002, pp.273--284.

\bibitem{moore2003slammer}
Moore D, Paxson V, Savage S, et al. Inside the Slammer worm.
\emph{IEEE Secur Priv} 2003; 1(4): 33--39.
doi:10.1109/MSECP.2003.1219056.

\bibitem{eliazar_reuveni_sharp_tail}
Eliazar I and Reuveni S.
Tail-behavior roadmap for sharp restart.
\emph{J Phys A Math Theor} 2021; 54: 125001.
Version consulted: arXiv:2004.09289v2.

\bibitem{lorenz2016deadline}
Lorenz JH. Completion Probabilities and Parallel Restart Strategies under
an Imposed Deadline. \emph{PLoS One} 2016; 11(10): e0164605.
doi:10.1371/journal.pone.0164605.

\bibitem{wolter2010deadlines}
Wolter K. Meeting Deadlines Through Restart.
In: \emph{Stochastic Models for Fault Tolerance}. Springer, 2010, pp.95--115. doi:10.1007/978-3-642-11257-7\_5.
Chapter~5 in the 2009 author manuscript consulted.

\bibitem{debruyne-randon-furling-redner-2020}
De Bruyne B, Randon-Furling J and Redner S.
Optimization in First-Passage Resetting.
\emph{Phys Rev Lett} 2020; 125(5): 050602.
doi:10.1103/PhysRevLett.125.050602.

\bibitem{debruyne-mori-2023}
De Bruyne B and Mori F. Resetting in stochastic optimal control.
\emph{Phys Rev Res} 2023; 5(1): 013122.
doi:10.1103/PhysRevResearch.5.013122.

\bibitem{kurt2010limitedrepairs}
Kurt M and Kharoufeh JP.
Optimally maintaining a Markovian deteriorating system with limited imperfect repairs.
\emph{Eur J Oper Res} 2010; 205(2): 368--380.
doi:10.1016/j.ejor.2010.01.009.

\bibitem{lugtigheid2008systems}
Lugtigheid D.
\textit{Systems Subject to Repair and Maintenance Actions:
Modeling and Optimization}.
PhD thesis, University of Toronto, 2008.
\url{https://hdl.handle.net/1807/120154}.

\bibitem{grunenfelder2023qkd}
Gr\"unenfelder F, Boaron A, Resta GV, et al.
Fast single-photon detectors and real-time key distillation enable high secret-key-rate quantum key distribution systems. \emph{Nat Photonics} 2023; 17: 422--426.
doi:10.1038/s41566-023-01168-2.

\bibitem{fanyuan2026highrate}
Fan-Yuan GJ, Xie WX, He DY, et al.
High-rate quantum key distribution with compact state preparation and detection.
\emph{Proc Natl Acad Sci USA} 2026; 123(18): e2521590123.
doi:10.1073/pnas.2521590123.

\bibitem{desantis2016skipfree}
De Santis E and Spizzichino F.
Some Sufficient Conditions for Stochastic Comparisons Between Hitting Times for Skip-free Markov Chains.
\emph{Methodol Comput Appl Probab} 2016; 18: 1021--1034.
doi:10.1007/s11009-016-9486-7.
Version consulted: arXiv:1210.1116v2.

\bibitem{massey1987stochastic}
Massey WA.
Stochastic orderings for Markov processes on partially ordered spaces.
\emph{Math Oper Res} 1987; 12(2): 350--367.
doi:10.1287/moor.12.2.350.

\bibitem{ferreiraPacheco2005level}
Ferreira F and Pacheco A.
Level crossing ordering of skip-free-to-the-right continuous-time
Markov chains.
\emph{J Appl Probab} 2005; 42(1): 52--60.
doi:10.1239/jap/1110381370.

\bibitem{ferreirapacheco2005semimarkov}
Ferreira F and Pacheco A.
Level-crossing ordering of semi-Markov processes and Markov chains.
\emph{J Appl Probab} 2005; 42(4): 989--1002.
doi:10.1239/jap/1134587811.

\end{thebibliography}
\end{document}